\documentclass[twocolumn]{aastex701}
\usepackage{amsmath}
\usepackage{comment}

\newcommand{\msun}{M_{\odot}}

\shorttitle{Combining Roman and Gaia in Orion}
\shortauthors{Robberto}

\usepackage{xcolor}
\newcommand{\draftcomment}[1]{%
    \textcolor{red}{\textbf{[Comment: #1]}}}

\begin{document}

\title{Combining Roman and Gaia DR4: A Statistical Investigation of the Stellar--Substellar Boundary in the Orion Nebula Cluster}


\author{Massimo Robberto}
\affiliation{Space Telescope Science Institute,
3700 San Martin Drive, Baltimore, MD 21218, USA}
\email{robberto@stsci.edu}
\affiliation{William H. Miller III Department of Physics and Astronomy,
Johns Hopkins University,
3400 N. Charles Street, Baltimore, MD 21218, USA}

\begin{abstract}
The wide-field near-infrared imaging capabilities of the Nancy Grace Roman Space Telescope
combined with Gaia Data Release 4 astrometry and optical photometry open new opportunities
to study young populations over large spatial scales.
We develop statistical methods for combining these data and investigate whether
mass segregation in the Orion Nebula Cluster (ONC) extends across the
hydrogen-burning limit. Using Roman commissioning observations, we infer
Bayesian distributions of mass, age, and extinction for 811 optically
accessible sources beyond 1.5 pc from the ONC core, accounting for overlapping populations
and observational selection. The abundance of brown dwarfs relative to
very-low-mass stars increases between 1.5--3 pc and beyond 5 pc by factors of
1.65 [1.20, 2.27] and 1.55 [1.12, 2.15] (95\% bootstrap intervals)
for two atmosphere models, reaching 2.55 and 2.04 toward the south.
The enhancement grows when more massive stars are used for comparison,
suggesting that it partly reflects stellar mass segregation.
It persists under alternative membership prescriptions and, in the south,
within a physical domain of near-complete optical magnitude accessibility,
although radial age assumptions, Gaia recovery restrictions,
and possible radial accretion variations can reduce its significance.
In forward simulations, spatially invariant mass functions rarely reproduce
the southern enhancement. Our observations are consistent with continuous
mass segregation across the hydrogen-burning limit, although mass uncertainties
do not allow us to exclude segregation confined to stars.
We find no compelling corresponding differences in tangential kinematics.
These results demonstrate the potential of combining Roman and Gaia observations
to investigate the spatial structure and evolution of young populations.
\end{abstract}


\section{Introduction}
\label{sec:introduction}

Understanding the physical processes that establish the characteristic mass of stars remains one of the fundamental problems in star formation. The stellar initial mass function (IMF), expressed as the number of objects per logarithmic mass interval, typically exhibits a broad maximum at a few tenths of a solar mass and declines toward the lowest substellar masses \citep{Chabrier2003,Bastian2010}. Several mechanisms have been proposed to explain this characteristic mass, including the thermal physics of molecular clouds, gravitational fragmentation, the interplay between accretion and dynamical interactions, and protostellar radiative feedback \citep{Larson2005,BateBonnell2005,Krumholz2011}. Recent theoretical developments further emphasize the role of the thermodynamics of gravitational collapse and the formation of the first hydrostatic core \citep[see][for a review]{HennebelleGrudic2024}.

The hydrogen-burning limit, in contrast, is determined by the physics of stellar interiors and does not necessarily identify a characteristic scale of the formation process itself. Because this boundary lies on the low-mass side of the IMF peak, the physical processes that regulate the characteristic stellar mass may also regulate the relative abundance of brown dwarfs. Variations in the position or width of the IMF peak could therefore affect the relative numbers of stellar and substellar objects without requiring a distinct formation mechanism for brown dwarfs.

An important question is whether brown dwarfs represent the low-mass continuation of the stellar population or whether additional physical mechanisms contribute significantly to their formation. Proposed mechanisms include the dynamical ejection of protostellar embryos before they can accrete sufficient mass to reach the hydrogen-burning limit \citep{ReipurthClarke2001}, turbulent fragmentation of molecular clouds \citep{PadoanNordlund2004}, and fragmentation of circumstellar disks \citep{StamatellosWhitworth2009}. Numerical simulations of star cluster formation suggest that multiple processes may contribute to the substellar population \citep{Bate2012}. Observational studies of pre- and proto-brown dwarfs and numerical investigations of gravitational collapse continue to refine our understanding of these processes \citep{BDFormationReview2024,BDCollapse2025}.

The relative abundance of stars and brown dwarfs is therefore best regarded as a first measure of the shape of the low-mass IMF: by itself, it cannot distinguish a continuous extension of the stellar population from a distinct substellar formation channel. Additional constraints can be obtained from the spatial and kinematic distributions of young objects, which may retain information about their formation environments and subsequent dynamical evolution. In a young cluster exhibiting mass segregation, where more massive stars are more centrally concentrated, one may ask whether this dependence of the spatial distribution on mass continues smoothly across the hydrogen-burning limit, as expected if the limit plays no special role in formation, and whether it reflects the conditions of formation or later dynamical evolution. A comparison of the kinematic properties of stars and brown dwarfs may help to distinguish between these possibilities.

The Orion Nebula Cluster (ONC) is particularly well suited to this investigation because of its proximity, youth, richness, and large range of stellar masses. Following the comprehensive characterization of its stellar population by \citet{Hillenbrand1997}, \citet{HillenbrandHartmann1998} found clear evidence of mass segregation among stars more massive than $5\,\msun$, with indications that the effect extends down to approximately $1$--$2\,\msun$. Subsequent deep optical and near-infrared surveys progressively extended the census toward the brown dwarf and planetary-mass regimes \citep{HillenbrandCarpenter2000,LucasRoche2000,Muench2002,Slesnick2004,DaRio2012,Drass2016}. Extensive imaging with the Hubble Space Telescope (HST) provided a detailed characterization of the stellar population and its environment \citep{Robberto2013}. Subsequent HST observations exploiting the atmospheric water absorption band at $1.4\,\mu$m enabled the photometric identification of cool substellar candidates, investigations of the IMF down to planetary masses \citep{Robberto2020,GennaroRobberto2020}, and studies of substellar binary companions \citep{Strampelli2020}.

These investigations have also raised questions about the spatial distribution of the low-mass population. \citet{KumarSchmeja2007} found that substellar objects in the Trapezium and IC~348 are more uniformly distributed than their stellar counterparts. Using HST/NICMOS imaging, \citet{Andersen2011} found that the ratio of low-mass stars to brown dwarfs decreases with projected distance from the Trapezium out to 1.5~pc. Their non-contiguous spatial coverage and use of the 2.0--2.6~pc radial interval as a control region for estimating field contamination leave open whether the observed trend continues at larger distances and whether the control region itself contains a substantial young stellar and substellar population.

The interpretation of such spatial differences requires some care. Numerical experiments have demonstrated that dynamical evolution can produce different spatial distributions of stars and brown dwarfs even when their initial distributions are statistically similar \citep{ParkerAndersen2014}. Recent Bayesian modeling of HST photometry suggests that mass segregation in the ONC may extend down to approximately $0.2\,\msun$ \citep{Strampelli2024}. Complementary investigations of the central cluster kinematics \citep{Kim2019,Theissen2022} have identified evidence for mass-dependent stellar motions within approximately $4\arcmin$ of the cluster center \citep{Wei2024}. It is therefore natural to ask whether these spatial and kinematic trends extend to still lower masses and substantially larger distances. The intrinsic luminosity spread of the ONC population and evidence for spatial variations in stellar ages \citep{Reggiani2011,Getman2014} must also be considered, since differences in age can affect the masses inferred from photometric observations.

In this paper, we investigate whether the mass segregation previously identified among ONC stars extends across the hydrogen-burning limit. We focus on projected distances greater than 1.5~pc from the Trapezium, extending the radial domain previously investigated by \citet{Andersen2011}. 

Beyond the central ONC, however, membership becomes an additional complication because of the superposition of young stellar populations along the line of sight. \citet{AlvesBouy2012,Bouy2014}
identified a substantial population of relatively unobscured young stars projected against Orion~A, particularly in the vicinity of NGC~1980. Its interpretation as an older, physically distinct foreground cluster has subsequently been questioned on the basis of spectroscopic observations \citep{Fang2017}. Other large-scale spectroscopic and astrometric studies have revealed complex spatial and dynamical structures throughout Orion \citep{DaRio2016,Kounkel2018,Swiggum2021,Smith2023}. \citet{Hernandez2026} combined optical spectroscopy with Gaia DR3 astrometry to investigate the kinematically selected ONC population. The sensitivity of the inferred relative abundance of stars and brown dwarfs to the adopted membership criteria \citep{Robberto2020} further emphasizes the importance of distinguishing these overlapping populations. Without reliable membership information, an apparent spatial variation in substellar abundance could reflect a changing mixture of young populations rather than an intrinsic variation within the ONC itself.

The nearly contemporaneous availability of commissioning
observations from the Nancy Grace Roman Space Telescope and
the fourth data release of Gaia (Gaia DR4;
\citealt{GaiaDR4}) provides a new opportunity to address this
question. Roman's Wide Field Instrument (WFI) combines
wide-field coverage, near-infrared sensitivity, and high
angular resolution \citep{Schlieder2024}. Its commissioning
observations of Orion \citep{RomanCommissioning2026} extend
well beyond the central cluster, encompassing the radial
interval previously used to estimate field contamination.
These observations were obtained before the final telescope
focus adjustment. Moreover, the available broadband filters
do not include a dedicated water-band measurement, and Roman
photometry alone provides only partial constraints on the
effective temperatures and extinctions of individual sources.
Gaia \citep{Gaia2016}, in turn, provides complementary optical
photometry and astrometry. The astrometry available in DR4
\citep{GaiaDR4Astrometry,GaiaDR4Validation} allows us to
constrain membership in the overlapping stellar populations
and investigate their tangential motions.

We develop and apply statistical methods that exploit the
complementarity of Roman and Gaia measurements to constrain
the physical properties, population membership, and tangential
motions of young stellar and substellar objects.
The requirement for reliable Gaia astrometry and optical
photometry, however, preferentially selects intrinsically
brighter and less extinguished substellar objects.
We therefore study the optically accessible fraction of the
extended Roman population rather than attempt a complete
census extending to the lowest-mass and most heavily obscured
brown dwarfs.

Establishing whether mass segregation extends below the
hydrogen-burning limit requires more than measuring a radial
variation in the inferred abundance ratio of brown dwarfs
to very-low-mass stars. We must also determine whether
observational selection, population superposition, age
differences, and uncertainties in photometric mass inference
can produce a similar result. To distinguish these effects,
we examine empirical reference populations, investigate the
sensitivity of our measurements to alternative assumptions,
and perform controlled forward simulations.
\section{Observations and Catalogs}
\label{sec:observations}

\subsection{Roman Observations}
\label{sec:roman_observations}

The Orion observations were obtained with the Wide Field Instrument of the Nancy Grace Roman Space Telescope \citep{Schlieder2024} on 2026 October 8, during commissioning program 1083 (CAR-916.5, dataset C; \citealt{RomanCommissioning2026}) and before the final telescope focus adjustment. Dataset C comprises 40 visits and 120 exposures of 294 s, distributed over five broadband filters: F062, F106, F146, F158, and F213. The survey spans approximately $82.71^\circ\leq\alpha\leq84.99^\circ$ and $-6.47^\circ\leq\delta\leq-4.26^\circ$, extending to projected distances of approximately 8.6 pc from the Trapezium at 400 pc.

\begin{figure*}[t]
    \centering
    \includegraphics[width=\textwidth]
        {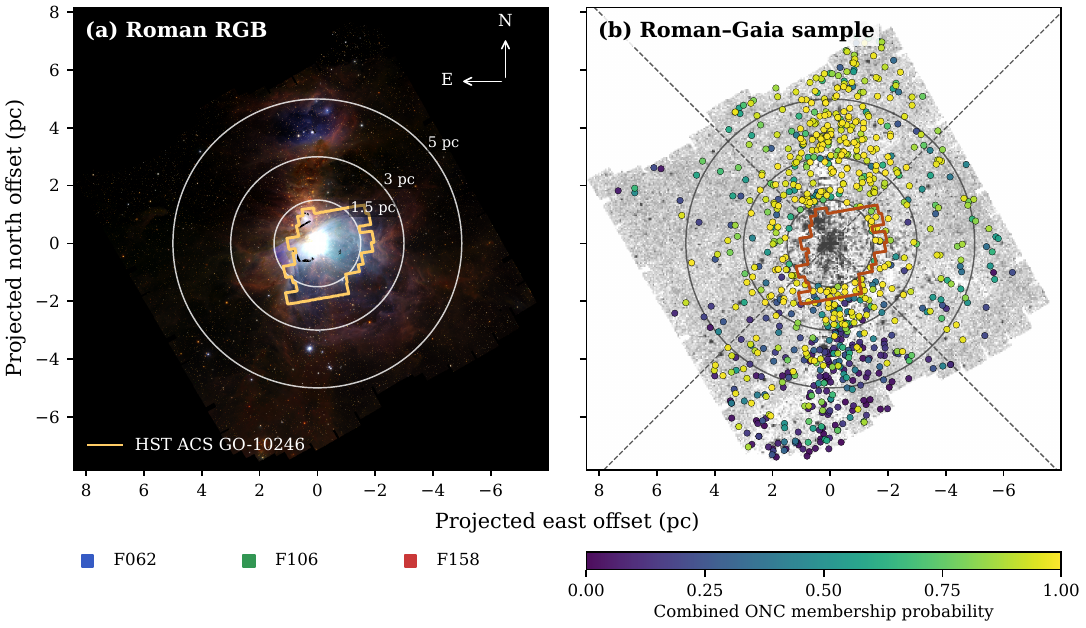}
    \caption{
    Spatial coverage of the Roman Orion observations
    and distribution of the master sample.
    (a) Three-color composite of the Roman commissioning
    observations, with F062, F106, and F158 assigned
    to the blue, green, and red channels, respectively.
    The mosaic combines 2649 Level~3 products distributed
    over 606 skycells with positive exposure times,
    resampled to $2.2$~arcsec pixel$^{-1}$.
    Additive background matching between overlapping
    products has been applied for visualization only.
    Localized residual image artifacts and regions
    without valid three-band coverage remain visible.
    (b) Projected surface density of the 474,726 Roman
    sources with accepted F158 photometry, shown on
    a logarithmic grayscale with a spatial bin size
    of $0.05$~pc.
    The 811 sources comprising the Roman--Gaia
    master sample are superimposed and color-coded
    according to their combined ONC membership
    probability (Section~\ref{sec:populations}).
    Both panels adopt a nominal distance of 400~pc.
    The crosses indicate the adopted Trapezium position,
    and the concentric circles mark projected radii
    of 1.5, 3, and 5~pc.
    The dashed diagonal lines in panel~(b) define
    the directional sectors used in the subsequent
    analysis.
    The solid colored outline in both panels indicates
    the approximate footprint of the HST ACS Treasury
    Program GO-10246, digitized from Figure~2 of
    \citet{Robberto2013}.
    }
    \label{fig:survey_overview}
\end{figure*}

Figure~\ref{fig:survey_overview}(a) shows a three-color composite of the observations together with the footprint of the earlier HST Treasury program \citep{Robberto2013}. The survey reaches well beyond the central cluster and includes the regions previously used to estimate field contamination in studies of the ONC. Panel~(b) shows the distribution of our master sample (Section~\ref{sec:science_sample}).

We use the publicly released Level~3 imaging products and Level~4 source catalogs released on
2026 December 8. We accessed them through the Roman Research Nexus \citep{RomanDataAccess2026}, adopting the delivered photometry, uncertainties, quality flags, and astrometry without independent recalibration. The archive product inventories saved on December 9 identify \texttt{romancal} version 1.2.0 for all
five filters. The corresponding calibration reference-file
context reported by the Roman Science Operations Center
for this release is \texttt{roman\_0104.pmap}
\citep{RomanNewsHub2026}.

The observations were affected by the 0.1\,Hz attitude
oscillation present during early commissioning, which can
lead to spurious jump detections during exposure processing.
The commissioning products are subject to residual
photometric calibration uncertainties associated with ice
accumulation on the detectors and the normalization of the
flat fields. The supplied throughput curves have not yet
been renormalized to the measured in-flight photometric
zero points, and the simulated effective PSFs used for
catalog photometry do not incorporate pointing jitter
\citep{RomanCommissioningConsiderations2026,
RomanKnownIssues2026}.
Although the calibration reference files partially mitigate
the effects of ice accumulation, the documented residual
temporal variations in measured fluxes can reach approximately
15\% at short wavelengths and 5\% at longer wavelengths.
These values do not establish the actual calibration errors
of the Orion observations.
We examine the sensitivity of our principal scientific
results to coherent photometric offsets in
Appendix~\ref{app:photometric_systematics}.

We do not apply an independent correction for saturation or detector
nonlinearity. We rely on the delivered catalog photometry and the quality
requirements described below, which do not constitute an independent
assessment of residual saturation-related effects.

\subsection{Construction of the Roman Photometric Census}
\label{sec:roman_catalog}

The Roman catalogs contain multiple detections of individual sources, in repeated observations and in different filters. Within each filter, we associate detections using a matching radius of $0\farcs10$. We then associate sources between filters within $0\farcs30$, requiring every constituent single-filter source to lie within $0\farcs15$ of the common position and allowing at most one source per filter. This procedure yields a positional catalog of 3,027,642 source associations, prior to imposing photometric quality requirements.

Accepted photometric measurements require valid PSF photometry, reported magnitude uncertainties smaller than 0.05 mag, PSF and warning flags of zero or one, and both image flags equal to zero. When several accepted measurements are available in the same filter, we do not average them. We retain the one with the smallest reported uncertainty, giving preference to those with zero PSF and warning flags.

The resulting Roman photometric census contains 1,106,825 sources with at least one accepted measurement, including 474,726 with accepted F158 photometry. It includes both potential members of the young Orion populations and unrelated sources, and does not require a Gaia counterpart. Morphological classifications based on the \texttt{is\_extended} parameter are retained as diagnostics, but are not used to select sources. The electronic catalog is described in Appendix~\ref{app:catalog}.

\subsection{Gaia Data Release 4}
\label{sec:gaia_data}

Gaia provides optical photometry, parallaxes, and proper motions of individual sources, and the astrometric basis for investigating the young stellar populations of the region. We retrieved 80,707 Gaia DR4 sources \citep{Gaia2016,GaiaDR4,GaiaDR4Archive} over the ranges $82.5^\circ\leq\alpha\leq85.2^\circ$ and $-6.7^\circ\leq\delta\leq-4.0^\circ$, slightly larger than the Roman survey footprint.

To select sources with reliable astrometry, we require a renormalized unit weight error (RUWE), a goodness-of-fit indicator for the astrometric solution, smaller than 1.4, parallax uncertainties below 0.5 mas, finite parallaxes and proper motions with positive uncertainties, and no unreliable-astrometry flag \citep{GaiaDR4Validation}. For the analysis of the regional populations, we additionally require valid covariance matrices, which describe the uncertainties in parallax and proper motion and their correlations. The resulting sample of 42,699 sources is used in Section~\ref{sec:populations}.

\subsubsection{Parallax Systematics}
\label{sec:parallax_systematics}

The Gaia DR4 documentation provides a tentative source-specific estimate of the parallax bias (\texttt{tentative\_parallax\_bias}), which depends on magnitude, color, and celestial position \citep{GaiaDR4Astrometry,GaiaDR4Documentation}. We adopt the published parallaxes and formal uncertainties without applying this correction, but we examine its effect on the inferred masses and population statistics in Appendix~\ref{app:parallax_mass_sensitivity}.

\subsection{Roman--Gaia Associations}
\label{sec:roman_gaia_associations}

To associate the Gaia sources with the Roman census, we propagate the Gaia coordinates from their reference epoch J2017.5 to the Roman observing epoch J2026.7666 using the reported proper motions. Sources without valid proper motions retain their original coordinates. Reciprocal nearest neighbors within $0\farcs50$ yield 26,680 associations (Appendix~\ref{app:catalog}), of which 24,573 are separated by less than $0\farcs30$ and form our positionally selected Roman--Gaia sample. Of these, 12,263 satisfy the astrometric quality requirements of Section~\ref{sec:gaia_data}. The additional photometric requirements are discussed in Section~\ref{sec:science_sample}.

\subsection{Ancillary Observational Catalogs}
\label{sec:reference_catalogs}

Several published surveys provide reference samples for our investigation. Near the hydrogen-burning limit, we use the HST survey of \citet{Robberto2020} and the associated Bayesian estimates of stellar parameters \citep{GennaroRobberto2020}. From these data we construct a Roman--HST comparison sample of 783 sources with estimated masses $0.03\leq M/M_\odot<1.0$, comprising 113 brown dwarfs and 670 stars. Since a Gaia counterpart is not required, we can use this sample to investigate the recovery of previously classified objects in our Roman--Gaia selection. The Gaia astrometry of its stars also provides an astrometric reference for the ONC.

The spectroscopic survey of Orion~A by \citet{Fang2017} provides spectral classifications, extinctions, luminosities, and evolutionary masses against which we assess our photometric inference. Requiring reciprocal nearest neighbors within $1\arcsec$ of the positionally selected Roman--Gaia sources, after propagating the Gaia coordinates to epoch J2000, we obtain a Fang--Roman--Gaia comparison sample of 493 sources. The masses and ages of both reference samples, like our own, depend on the adopted evolutionary models.

Finally, to characterize the overlapping stellar populations in Orion, we use the population studies of \citet{Bouy2014,DaRio2016,Kounkel2018,Swiggum2021,Smith2023}. We associate their members with Gaia sources using reciprocal nearest neighbors within $1\arcsec$, after propagating the Gaia coordinates to the approximate epochs of the respective catalogs. Roman photometry is not required for this purpose.

\subsection{Photometric System}
\label{sec:photometric_system}

We express all magnitudes in the AB system. The Roman flux densities, provided in nJy, are converted using $m_{\rm AB}=31.4-2.5\log_{10}(f_\nu/{\rm nJy})$. For Gaia we adopt the DR4 version 3.5 photometric system \citep{GaiaDR4Photometry}, with AB zero points of 25.7189, 25.3230, and 25.1277 mag for the broad-band $G$, Blue Photometer ($G_{\rm BP}$), and Red Photometer ($G_{\rm RP}$) passbands, respectively.

\subsection{Spatial Coordinates}
\label{sec:spatial_coordinates}

We describe the spatial distribution of the young populations relative to the Trapezium, at $(\alpha_0,\delta_0)=(83.8186^\circ,-5.3897^\circ)$. Adopting a nominal distance of 400 pc, we transform the celestial coordinates into a spherical offset frame centered on this position, with projected offsets $X$ and $Y$ in parsecs increasing eastward and northward. The projected distance $R$ is obtained from the angular separation from the Trapezium and is approximately equal to $(X^2+Y^2)^{1/2}$. The nominal distance defines only this common projected scale; the distances used to infer physical parameters are constrained by the individual Gaia parallaxes.

As illustrated in Figure~\ref{fig:survey_overview}, we divide the survey into radial intervals bounded at 1.5, 3, and 5 pc and into four $90^\circ$ sectors centered on the cardinal directions. The boundary at 1.5 pc connects our investigation to earlier studies of the central ONC. The sectors allow us to distinguish radial trends common to different regions from those associated with particular directions.

\subsection{Organization and Contents of the Catalog Data}
\label{sec:catalog_contents}

The electronic catalogs accompanying this paper combine the Roman and Gaia measurements, association diagnostics, and quality indicators with the quantities derived in the following sections: physical parameters and their posterior distributions (Section~\ref{sec:mass}), population membership probabilities (Section~\ref{sec:populations}), and selection probabilities (Section~\ref{sec:science_sample}). Their contents and organization are described in Appendix~\ref{app:catalog}. They provide a resource for investigating the young populations of Orion beyond the specific objectives of this paper.

\section{Stellar and Substellar Mass Inference}
\label{sec:mass}

We estimate the masses, ages, and extinctions of the Roman--Gaia sources through Bayesian fitting of their spectral energy distributions (SEDs), combining optical and near-infrared photometry with Gaia parallaxes. The synthetic photometry is calculated from pre-main-sequence evolutionary models and stellar atmosphere spectra. Rather than assigning a unique mass to each source, we derive posterior probability distributions that account for uncertainties and degeneracies among the physical parameters. This is particularly important near the hydrogen-burning limit, where the uncertainty in mass may prevent an unambiguous classification of an object as a star or a brown dwarf. We assess the reliability of the procedure using sources with previously published parameters (Section~\ref{sec:reference_catalogs}).

\subsection{Evolutionary Models}

We adopt the BHAC15 pre-main-sequence evolutionary tracks \citep{Baraffe2015}, covering masses of $0.01$--$1.4\,M_\odot$. They provide the effective temperature and bolometric luminosity as functions of mass and age, from which we derive the stellar radius and surface gravity. The tracks are interpolated in logarithmic mass and age without extrapolation. We investigate the sensitivity to the adopted atmosphere spectra, but do not explore alternative evolutionary tracks.

\subsection{Atmosphere Models and Synthetic Photometry}

We use two families of BT-Settl atmosphere spectra \citep{Allard2012}, adopting the solar abundances of \citet{Caffau2011} and \citet{Asplund2009}, hereafter CIFIST and AGSS2009. CIFIST adopts abundances closer to those used for the atmospheric boundary conditions of BHAC15. We nevertheless retain both families throughout our analysis, to investigate the sensitivity of the results to the atmosphere spectra while keeping the evolutionary tracks fixed.

Neither of our reference samples is fully independent of these assumptions. \citet{Fang2017} found that AGSS2009 better reproduced the optical colors of young stars, and used this family to calculate intrinsic colors and $J$-band bolometric corrections. The HST masses of \citet{Robberto2020,GennaroRobberto2020} are also based on the Baraffe and BT-Settl framework, with empirical corrections to the near-infrared photometry to reproduce the observed locus of the young ONC population.

The common atmosphere domain covers effective temperatures of 2200--4500 K and surface gravities $\log g=2.5$--5.0 in cgs units. Model spectra are scaled using the evolutionary radii and source distances, reddened using the extinction law of \citet{Cardelli1989} with $R_V=3.1$, and integrated over the Roman and Gaia system throughput curves to obtain synthetic AB magnitudes. The integration accounts for the photon-counting response of the detectors by weighting the spectral energy flux per unit wavelength by $\lambda/(hc)$. The sensitivity to an alternative extinction law with $R_V=5.5$ is examined in Appendix~\ref{app:extinction_law_sensitivity}.

\subsection{Temperature Recovery and Choice of Passbands}

For late spectral types, one of the principal difficulties is the degeneracy between effective temperature and extinction, already discussed by \citet{Hillenbrand1997} for the ONC: a relatively warm, reddened photosphere can have colors similar to those of a cooler, less extinguished object. We therefore test how much the Roman optical photometry contributes to the temperature determination, using the Fang--Roman--Gaia comparison sample and the spectral type--temperature scale adopted by \citet{Fang2017}.

We compare two configurations: the near-infrared passbands F106, F158, and F213 alone, and the same passbands supplemented by the optical F062. Of the 493 sources in the sample, 258 satisfy our photometric quality requirements and allow temperature estimates with both atmosphere families and both configurations. We fix the extinction of each source to the value published by Fang et al., to isolate the temperature sensitivity of the photometry.

With near-infrared photometry alone, 70 of the 258 solutions (27\%) reach the temperature boundaries of the atmosphere grid for either family (Figure~\ref{fig:benchmark_validation}(a)). Thus, even when the extinction is known, the near-infrared colors do not constrain the temperature of a substantial fraction of the sample. When F062 is included, no solutions reach the boundaries, and the recovered temperatures follow the spectroscopic sequence much more closely (Figure~\ref{fig:benchmark_validation}(b)). The median residuals are $+136$ and $-25$ K for CIFIST and AGSS2009, respectively, with similar RMS scatters of 145 and 141 K, corresponding approximately to one M spectral subclass over much of the relevant range. The absolute temperature scale thus depends on the atmosphere models, and this test does not show that the degeneracy is removed when both temperature and extinction are unknown.

On the basis of these results, we adopt six passbands: Roman F062, F106, F158, and F213, together with Gaia $G$ and $G_{\rm RP}$, which strengthen the optical constraints. We omit Roman F146, whose commissioning measurements show substantially larger discrepancies with the predictions for the spectroscopic sample than the other Roman passbands, and Gaia $G_{\rm BP}$, because of its lower signal-to-noise ratio for faint sources. We require accepted measurements with magnitude uncertainties below 0.05 mag in all four Roman passbands, and signal-to-noise ratios of at least 10 in both Gaia passbands. The differential recovery associated with these requirements is investigated in Section~\ref{subsec:photometric_selection}.

\subsection{Bayesian Inference of Physical Parameters}

For each atmosphere family, we compare the observed magnitudes in the six passbands with synthetic magnitudes predicted as functions of stellar mass $M$, age $t$, visual extinction $A_V$, and distance $d$. The mathematical formulation is given in Appendix~\ref{app:bayes}.

Even when the photometry is accurate, the SEDs of young stars may deviate from purely photospheric predictions because of limitations in the atmosphere spectra, stellar activity, accretion, circumstellar emission, unresolved multiplicity, and variability between the Roman and Gaia epochs. To account phenomenologically for these effects, we impose a minimum magnitude uncertainty of 0.15 mag and introduce a correlated model-discrepancy term of amplitude 0.35 mag affecting F106, F158, and F213. The correlated term allows coherent departures of the near-infrared magnitudes from the photospheric predictions. The sensitivity of the inferred spatial mass distribution to coherent photometric offsets is examined in Appendix~\ref{app:photometric_systematics}.

Accretion-related excess emission is not modeled explicitly,
and the present passbands lack the ultraviolet and narrowband
accretion diagnostics used in earlier ONC investigations
\citep{Manara2012,Strampelli2024}.
An empirical comparison with published HST accretion
luminosities indicates that the adopted uncertainty
prescription accommodates part, but not all, of these
effects (Appendix~\ref{app:accretion_sensitivity}).

Our numerical library spans masses of $0.01$--$1.4\,M_\odot$, ages of 0.5--40 Myr, and visual extinctions of 0--10 mag. We retain only grid points whose effective temperatures and surface gravities are covered by both atmosphere libraries, so that the two families are compared over the same physical domain.

We adopt priors uniform in logarithmic mass, logarithmic age, and visual extinction, restricted to ages of 0.5--10 Myr and extinctions of $0\leq A_V\leq10$ mag. The mass prior is not
based on a previously measured IMF of the ONC. The distance of each source is constrained by its Gaia
parallax, adopting a broad prior uniform in physical distance
between 100 and 2000 pc. Marginalizing over distance yields the
joint posterior in mass, age, and extinction
(Appendix~\ref{app:bayes}).
These choices define our reference inference. The sensitivity of the inferred spatial mass distribution to alternative age priors, including the possibility of systematic radial age variations, is examined in Section~\ref{sec:substellar_robustness} and
Appendix~\ref{app:age_prior_sensitivity}.
Restrictions in age and extinction are investigated through the
physical-domain comparisons of Section~\ref{subsec:physical_accessibility}.
The consequences of recovering an intrinsic mass distribution with
the adopted mass prior are investigated through the forward
simulations described in Appendix~\ref{app:forward_simulation_methodology}.

For our population analysis, we adopt the probability that a source belongs to a specified mass interval. Integrating the joint posterior over age and extinction yields the mass probability density $p_i(M)$, normalized to unit integral. The probability that source $i$ has a mass within an interval $\mathcal{M}$ is then

\begin{equation}
P_{i,\mathcal{M}}=
\int_{\mathcal{M}}p_i(M)\,dM,
\end{equation}

and the expected number of sources in that interval is the sum $\left\langle N_{\mathcal{M}}\right\rangle=\sum_i P_{i,\mathcal{M}}$. For example, an object with 70\% of its posterior probability in the brown dwarf interval and 30\% in the stellar interval contributes 0.7 and 0.3 to the respective counts. For our principal comparison of brown dwarfs and very-low-mass (VLM) stars, we adopt mass intervals of $0.03\leq M/M_\odot<0.08$ and $0.08\leq M/M_\odot<0.20$, respectively. The substellar interval is the same as that of \citet{Andersen2011}, but we restrict the stellar comparison population, which in \citet{Andersen2011} extends to $1.00\,M_\odot$, to the vicinity of the hydrogen-burning limit. This choice provides a more homogeneous sample in terms of physical properties and observational selection, allowing a more direct comparison of the spatial distributions on either side of the
hydrogen-burning limit. The sensitivity to alternative mass intervals
and uncertainties near the hydrogen-burning limit is examined in
Section~\ref{subsec:comparison_mass} and
Appendix~\ref{app:mass_boundary_sensitivity}.

While our approach of estimating the posterior probability that a source belongs to a specified mass interval avoids assigning every source exclusively to either population, it does not guarantee an unbiased recovery of population abundances, as we show with the Fang comparison sample.
The consequences of posterior mass migration for the inferred
spatial distributions are investigated in
Section~\ref{sec:substellar_mass_migration}.

\subsection{Assessment of the Mass Inference}

We now assess the recovery of masses when extinction and the other parameters are allowed to vary. We use the 248 objects of the Fang temperature comparison sample with six-band mass estimates for both atmosphere families. The masses published by \citet{Fang2017} were derived from spectroscopically informed temperatures and luminosities using the same BHAC15 tracks. For the benchmark illustrated here, the extinction varies within
$0\leq A_V\leq5$ mag. Repeating the calculation over $0\leq A_V\leq10$
mag, as adopted in the main analysis and the HST comparison
(Section~\ref{sec:substellar_mass_migration}), leaves the mass residuals,
credible-interval coverage, and inferred population counts unchanged
at the precision reported here.

\begin{figure*}[t]
\centering
\includegraphics[width=\textwidth]{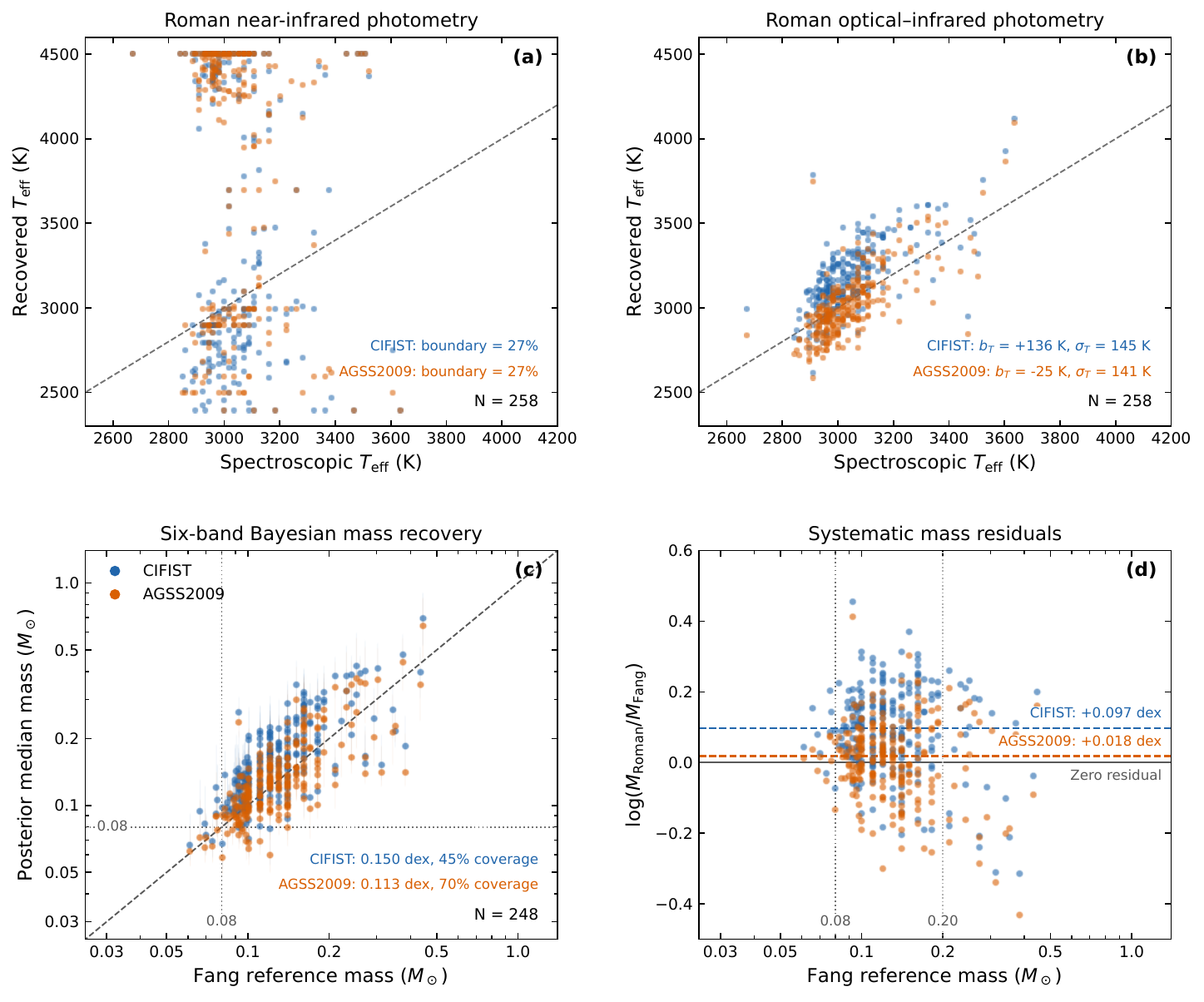}
\caption{
Empirical assessment of the photometric inference
against the spectroscopic comparison sample of
\citet{Fang2017}.
Blue and orange symbols represent the CIFIST and
AGSS2009 atmosphere families, respectively.
(a,b) Effective temperatures recovered using three
near-infrared Roman passbands and four
optical--infrared Roman passbands, respectively,
for the same 258 sources and adopting the
extinctions published by Fang et al.
The annotations in panel (a) indicate the fraction
of solutions reaching the atmospheric
temperature-grid boundaries.
In panel (b), $b_T$ denotes the median temperature
residual and $\sigma_T$ the RMS scatter about
this median.
(c) Posterior median masses and central 68\%
credible intervals obtained from the six-band
Roman--Gaia Bayesian inference for 248 sources,
using the $A_V=0$--5 mag grid, compared with
the evolutionary masses published by Fang et al.
The annotations indicate the logarithmic mass
RMS residuals and the fraction of published
Fang masses contained within the credible intervals.
(d) Logarithmic mass residuals as a function
of the Fang mass, with colored dashed horizontal
lines indicating the median residuals for the
two atmosphere families.
Gray diagonal dashed lines indicate equality
in panels (a)--(c).
Dotted lines in panels (c) and (d) identify the
mass boundaries adopted in the population analysis.
}
\label{fig:benchmark_validation}
\end{figure*}

Figure~\ref{fig:benchmark_validation}(c) compares the medians of our mass posteriors, and their central 68\% credible intervals, with the Fang masses. The RMS logarithmic residuals are 0.150 and 0.113 dex for CIFIST and AGSS2009, respectively, and the published mass falls within our credible interval for 45.2\% and 70.2\% of the sources. The median residuals, $\log_{10}(M_{\rm inferred}/M_{\rm Fang})$, are $+0.097$ and $+0.018$ dex (Figure~\ref{fig:benchmark_validation}(d)), so that CIFIST tends to yield higher masses. The better agreement of AGSS2009 is not entirely surprising, since Fang et al. used the same atmosphere family.

Does the recovery of individual masses translate into a reliable recovery of the relative numbers of stars and brown dwarfs? According to the Fang masses, the sample contains eight brown dwarfs, 216 VLM stars, and 24 stars of at least $0.20\,M_\odot$. For the eight brown dwarfs, our mean probability of belonging to the brown dwarf interval is 45.1\% for CIFIST and 59.8\% for AGSS2009, corresponding to expected counts of 3.61 and 4.78. For the 216 VLM stars, it is only 4.2\% and 8.6\%. Because stars are much more numerous, however, even these small probabilities make a substantial contribution: all 240 stars together add 9.05 and 18.71 to the expected number of brown dwarfs. The total counts are thus 12.66 and 23.50, compared with eight in the Fang sample, and approximately 72\% and 80\% of them originate from stars.

We refer to this redistribution of inferred counts across mass boundaries, arising from the spread and possible systematic displacement of the individual mass posteriors, as \emph{posterior migration}. Its effect on a population depends on both the uncertainties in the individual masses and the relative numbers of objects on either side of the boundary. Consequently, the atmosphere family that agrees better with individual masses need not provide a better estimate of population abundances. In this sample, AGSS2009 recovers the brown dwarfs more successfully than CIFIST, but also yields a larger excess relative to the Fang reference count.

This result raises a question central to our investigation. If the stellar mass distribution of the ONC changes with projected radius because of mass segregation, the contribution of stars to the inferred brown dwarf population may also change with radius. Can posterior migration therefore produce an apparent spatial variation in the brown dwarf abundance, even without an intrinsic mass dependence among the brown dwarfs? We return to this question in Section~\ref{sec:substellar_mass_migration}, using the Roman--HST comparison sample and controlled synthetic populations.

\section{Astrometric Population Structure}
\label{sec:populations}

Several young stellar populations overlap along the line of sight toward Orion. In particular, NGC~1980 is projected against the extended ONC toward the south, so that a spatial variation in the relative abundance of brown dwarfs might reflect a changing mixture of populations rather than a variation within the ONC itself. We therefore characterize the Gaia DR4 parallaxes and proper motions of previously identified populations, and use them as templates to assign membership probabilities to the 42,699 sources of our Gaia astrometric sample (Section~\ref{sec:gaia_data}).

Neither the photometry nor the inferred masses and ages enter this analysis, so that membership does not depend explicitly on mass. The earlier studies from which we identify the populations may, however, have used photometric or spectroscopic criteria, and the availability of Gaia astrometry depends on source brightness.

\subsection{Previously Identified Stellar Populations}

Photometric, spectroscopic, and astrometric studies have identified several overlapping young populations in Orion \citep{Bouy2014,DaRio2016,Kounkel2018,Swiggum2021,Smith2023}. We consider six components, using the members identified in the catalogs of Section~\ref{sec:reference_catalogs}: the central ONC, represented by the stars of the HST sample; the extended ONC, represented by the previously identified outer members; NGC~1980; L1641N; and two components of NGC~1981. The latter correspond to subclusters 1--4 and 5--7 of \citet{Smith2023} (with the catalog prefix \texttt{ngc1981-}), which we refer to as near and far according to their characteristic parallaxes. We treat the central and extended ONC separately to allow for variations in mean astrometry and velocity dispersion. This choice of components relies on earlier investigations, not on a blind search for distinct populations in DR4.

The published classifications are not mutually exclusive: 270 of the 902 sources (29.9\%) in the original outer ONC sample are also identified in the literature as NGC~1980 candidates. We therefore investigate whether excluding them alters the astrometric characterization of the extended ONC. This exclusion concerns only the construction of the template. The sources remain eligible for the regional analysis, where their membership probabilities are determined without reference to their earlier classifications.

\subsection{Astrometric Characterization of the Orion Populations}

We characterize each population by a three-dimensional Gaussian distribution in parallax and the two components of proper motion. Its centroid describes the characteristic astrometry of the population, and its covariance matrix the intrinsic dispersions and correlations. By including the Gaia covariance matrix of each source, we separate the intrinsic dispersion from the contribution of measurement errors. Each fit also includes a broad contaminant component, which reduces the influence of objects with discrepant astrometry without imposing a fixed threshold. The formulation of the fits is described in Appendix~\ref{app:regional_mixture_details}.

Figure~\ref{fig:astrometric_structure} and Table~\ref{tab:astrometric_templates} show that the six populations occupy different, but overlapping, regions of astrometric space. The near NGC~1981 component lies closest to us, at a nominal distance of 362 pc, and the central ONC is the most distant, at 409 pc. The extended ONC, NGC~1980, and the far NGC~1981 component lie at 398, 391, and 390 pc, respectively. Their intrinsic parallax dispersions correspond, to first order, to distance dispersions of approximately 12.5 pc for the central ONC, 9.0 pc for the extended ONC, and 5.8 pc for NGC~1980. These values should not be interpreted as measurements of physical depth, but they illustrate the substantial overlap in distance between the populations.

The proper motions provide additional discrimination. The intrinsic eastward and northward dispersions of NGC~1980 correspond to only 0.37 and 0.39 km\,s$^{-1}$, compared with 1.55 and 2.19 km\,s$^{-1}$ for the central ONC and 1.10 and 1.51 km\,s$^{-1}$ for the extended ONC. NGC~1980 also has a different mean northward proper motion. It can therefore be distinguished statistically from the ONC, although simple cuts in parallax or proper motion cannot reliably separate all individual members. The two NGC~1981 components differ in mean northward proper motion by 1.11 mas\,yr$^{-1}$. The near component is relatively distinct in parallax, whereas the far component overlaps the other templates extensively, which limits our ability to identify its members.

\begin{figure*}[t]
\centering
\includegraphics[width=\textwidth]{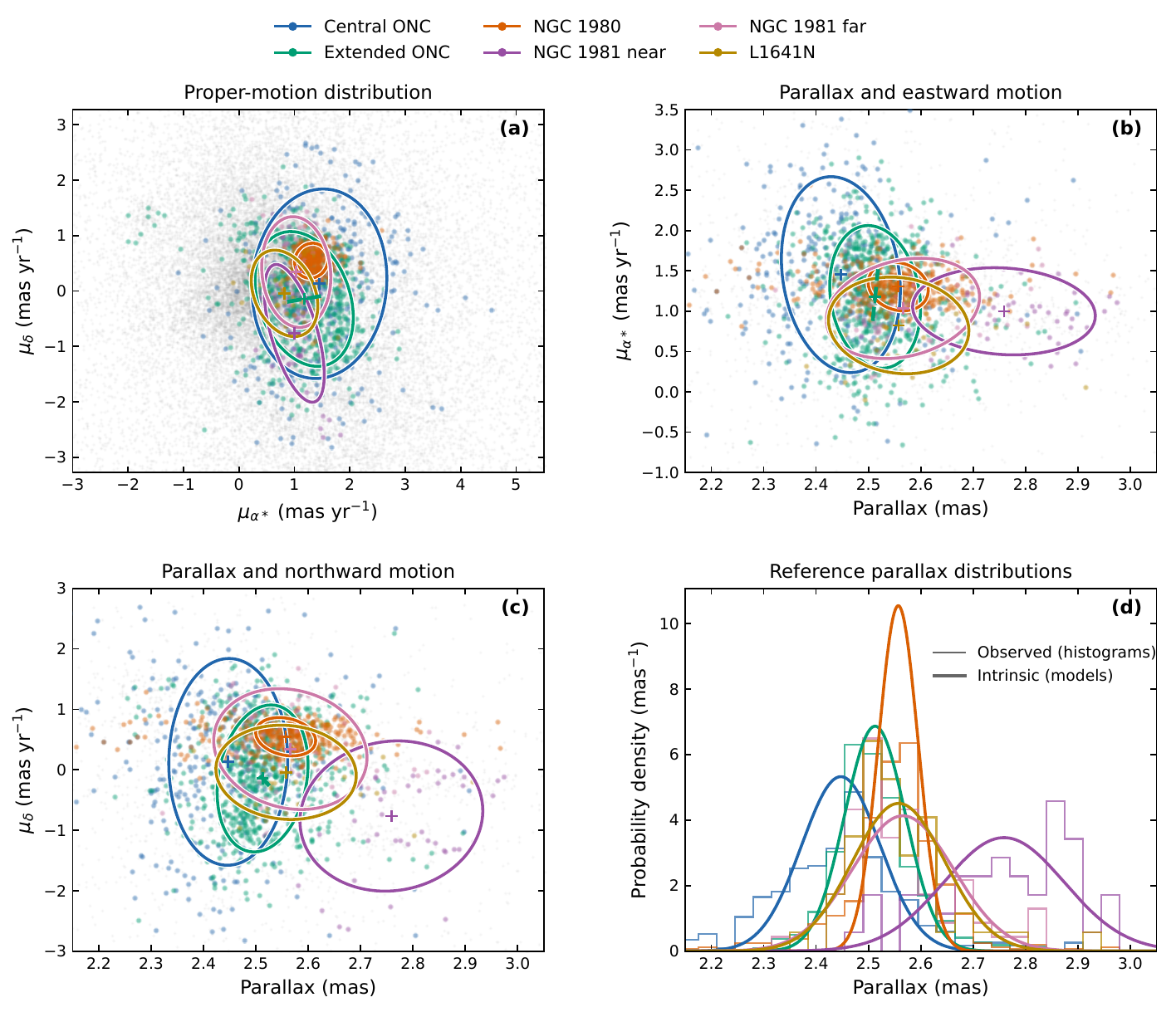}
\caption{
Astrometric structure of the stellar populations
in the Orion region.
(a) Proper-motion vector-point diagram.
(b,c) Parallax versus the eastward and northward
components of proper motion, respectively.
Gray symbols represent the Gaia sources entering
the astrometric mixture analysis, while colored
symbols identify the six population samples used
to construct the Orion population templates.
The crosses indicate the fitted astrometric
centroids, and the ellipses enclose 68.3\%
of the probability of the corresponding
two-dimensional intrinsic Gaussian distributions.
For the extended ONC, the ellipse is evaluated
at the adopted spatial center, and the dashed
green segment illustrates the dominant direction
of spatial variation of the fitted astrometric
centroid.
(d) Distributions of measured parallaxes,
weighted by the population core
probabilities and normalized over the full
population samples, compared with the intrinsic
model distributions.
For the extended ONC, the intrinsic distribution
incorporates the spatial variation of the
centroid across the population sample.
}
\label{fig:astrometric_structure}
\end{figure*}

\begin{deluxetable*}{lrrrrrrr}
\tablecaption{
Intrinsic Astrometric Parameters of the Orion
Populations
\label{tab:astrometric_templates}
}
\tablehead{
\colhead{Population} &
\colhead{$N$} &
\colhead{$\bar{\varpi}$} &
\colhead{$\bar{\mu}_{\alpha*}$} &
\colhead{$\bar{\mu}_{\delta}$} &
\colhead{$\sigma_{\varpi}$} &
\colhead{$\sigma_{\mu_{\alpha*}}$} &
\colhead{$\sigma_{\mu_\delta}$} \\
\colhead{} &
\colhead{} &
\colhead{(mas)} &
\colhead{(mas yr$^{-1}$)} &
\colhead{(mas yr$^{-1}$)} &
\colhead{(mas)} &
\colhead{(mas yr$^{-1}$)} &
\colhead{(mas yr$^{-1}$)}
}
\startdata
Central ONC & 335 & 2.447 & 1.453 & 0.131 & 0.075 & 0.802 & 1.128 \\
Extended ONC & 632 & 2.513 & 1.177 & -0.143 & 0.057 & 0.584 & 0.802 \\
NGC 1980 & 451 & 2.557 & 1.306 & 0.547 & 0.038 & 0.199 & 0.209 \\
NGC 1981 (near) & 50 & 2.759 & 0.998 & -0.764 & 0.115 & 0.357 & 0.820 \\
NGC 1981 (far) & 66 & 2.566 & 1.034 & 0.342 & 0.097 & 0.411 & 0.659 \\
L1641N & 49 & 2.558 & 0.823 & -0.042 & 0.088 & 0.396 & 0.514 \\
\enddata
\tablecomments{
The parameters describe the intrinsic Gaussian
population distributions after accounting for
individual astrometric measurement covariances.
$N$ is the number of sources entering each
population fit.
The extended ONC centroid is evaluated at
the adopted spatial center.
The full model additionally incorporates
the intrinsic covariance terms and, for the
extended ONC, spatial gradients of the centroid.
}
\end{deluxetable*}

\subsubsection{Spatial Variations of the Extended ONC Astrometry}

Because the extended ONC covers a large projected region, a single centroid may conceal systematic variations in distance and tangential motion. We therefore compare a model with constant mean astrometry with one in which the mean parallax and proper motions vary linearly with projected position (Appendix~\ref{app:regional_mixture_details}), using the Bayesian information criterion (BIC; \citealt{Schwarz1978}) to balance the improvement in likelihood against the additional parameters.

The difference in BIC between the gradient and constant-mean models is $-125.1$ for the original 902 sources and $-14.2$ for the 632 sources remaining after excluding the NGC~1980 candidates. Removing the sources with competing classifications thus weakens the preference for a gradient, but both values favor it according to the conventional interpretation \citep{KassRaftery1995}. For the other populations, the BIC favors a constant centroid.

In the 632-source sample, the characteristic parallax decreases toward the north, corresponding to increasing distance. The mean eastward proper motion increases toward the east, corresponding at 398 pc to a tangential velocity gradient of approximately $0.17$ km\,s$^{-1}$\,pc$^{-1}$, and the mean northward proper motion increases toward both the east and the north. Even after subtracting the position-dependent mean, the intrinsic dispersions differ along the two directions, at 0.584 and 0.802 mas\,yr$^{-1}$, with a correlation coefficient of approximately $-0.27$. These results do not establish a particular three-dimensional geometry or demonstrate physical expansion, since perspective effects and residual population superposition can also contribute. We return to the kinematics of the ONC in Section~\ref{sec:kinematics}.

We adopt the gradient fit to the 632-source sample for the extended ONC, and constant-centroid fits for the other five components.

\subsection{Probabilistic Population Membership}

We describe the regional Gaia sample as a mixture of the six Orion components and eight additional Gaussian components representing the Galactic field. The latter provide a flexible description of the field astrometry and are not intended to identify physically distinct populations. The Orion templates, including the spatial gradients of the extended ONC, are held fixed. We fit the astrometric distributions of the field components and the relative contribution of all fourteen components at each position.

The probability that source $i$ belongs to component $k$ depends on how closely its astrometry resembles that of the component, and on how abundant the component is at its position on the sky:

\begin{equation}
P_{ik} =
\frac{\pi_{ik}\mathcal{L}_{ik}}
{\sum_j\pi_{ij}\mathcal{L}_{ij}},
\label{eq:membership}
\end{equation}

where $\mathcal L_{ik}$ is the astrometric likelihood, which accounts for the Gaia measurement covariance, $\pi_{ik}$ is the position-dependent prior probability, and the sum extends over all fourteen components. The less precise the astrometry of a source, the more its membership probability depends on the spatial prior.

We model the spatial prior with a multinomial logistic parametrization \citep{Agresti2013}, in which the relative odds between components vary smoothly with the projected coordinates $X$ and $Y$ (Section~\ref{sec:spatial_coordinates}). This allows the populations to have different spatial distributions without imposing circularly symmetric profiles. The resulting fractions describe the observed Gaia sample and are not corrected for completeness.

We fit the mixture using the expectation--maximization procedure \citep{Dempster1977}, which alternates between calculating the membership probabilities and updating the field components and spatial coefficients, with a penalty that discourages unnecessarily strong spatial variations. The details are given in Appendix~\ref{app:regional_mixture_details}.

\subsection{Regional Population Census and Model Limitations}

As in our treatment of mass probabilities in Section~\ref{sec:mass}, the expected number of members of a population is the sum of the corresponding probabilities, $N_{\mathrm{eff},k}=\sum_i P_{ik}$. The effective counts are 1,053.3 for the central ONC, 1,273.8 for the extended ONC, 699.4 for NGC~1980, 328.9 and 4.5 for the near and far NGC~1981 components, and 174.5 for L1641N. Together, the six Orion components account for approximately 3,534 effective members, or 8.3\% of the sample. The very low count of the far NGC~1981 component illustrates the difficulty of distinguishing populations with extensively overlapping astrometry. These counts characterize the selected Gaia sample and are not a complete census of the populations.

In the following sections we consider the ONC as a whole by combining its two components,

\begin{equation}
P_{i,\mathrm{ONC}}=
P_{i,\mathrm{central}}+P_{i,\mathrm{extended}},
\end{equation}

which gives 2,327.1 effective members, approximately 55\% of them associated with the extended component. The separate probabilities are retained in the electronic catalog.

Several limitations should be considered when interpreting these results. First, our reference solution was obtained after 200 iterations, before the formal stopping criterion was satisfied. Continuing the optimization to iteration 521 satisfies the adopted convergence criteria and has a negligible effect on the principal abundance measurements (Appendix~\ref{app:mixture_convergence_sensitivity}). We retain the original solution for consistency. Convergence does not guarantee that the solution is a global optimum.

Second, the inferred contributions depend on the number and properties of the adopted components. Because the Orion templates were constructed from previously identified members, agreement with the earlier classifications is not an independent validation of our memberships.

Third, our model does not include line-of-sight velocities, and therefore cannot establish the six-dimensional phase-space structure or the dynamical distinctness of the populations.

Finally, the sampling uncertainties of the observed population statistics are estimated by source bootstrapping: we repeatedly draw sources, with replacement, from the master sample and recalculate the quantity of interest using their previously determined probabilities (Appendix~\ref{app:section7_statistical_framework}). The population model is not refitted in each realization, so that the resulting intervals are conditional on the adopted membership model. We examine alternative membership weights in Section~\ref{sec:substellar_robustness} and Appendix~\ref{app:membership_prescriptions}.

\renewcommand{\draftcomment}[1]{}
\section{Construction of the Master Sample}
\label{sec:sample_selection}
\label{sec:science_sample}

\subsection{Analysis Strategy}
\label{subsec:analysis_quantities}

We construct our master sample in three steps, starting from the 12,263 Roman--Gaia associations with reliable astrometry (Section~\ref{sec:roman_gaia_associations}). First, we identify sources whose parallaxes and proper motions are broadly consistent with those of the ONC, without imposing a minimum membership probability. Second, we restrict the sample to the spatial and optical magnitude ranges of interest. Finally, we retain the sources with usable photometry in all six passbands required for physical-parameter inference, and estimate the probability of satisfying this last requirement to correct for the sources that do not. Each source in the resulting sample has a mass posterior, a population membership probability (Section~\ref{sec:populations}), and a photometric selection probability.

\subsection{Astrometric Compatibility with the ONC}
\label{subsec:astrometric_compatibility}

One could be tempted to select sources exceeding a specified ONC membership probability. These probabilities, however, depend not only on the astrometry of a source but also on the relative contributions of the different populations at its position. Of two sources with identical astrometry, the one located where NGC~1980 is prominent would receive a lower ONC probability, and genuine ONC members could be preferentially rejected there. This effect may be particularly important for brown dwarfs, whose larger astrometric uncertainties make their membership probabilities more dependent on the spatial prior. We therefore first identify the sources whose astrometry is compatible with the ONC without using their positions, and use the full membership probabilities only later, to weight their contributions to the different populations.

For this selection, we represent the astrometry of the ONC by a trivariate Gaussian in parallax and proper motion, derived from the stars of the HST sample (Section~\ref{sec:reference_catalogs}) and distinct from the population templates of Table~\ref{tab:astrometric_templates}. We quantify the discrepancy between each source and this reference distribution using the squared Mahalanobis distance \citep{Mahalanobis1936}, which accounts for both the intrinsic covariance of the ONC and the measurement uncertainties of the source (Appendix~\ref{app:kinematic_selection}). Larger deviations are therefore tolerated for sources with larger uncertainties.

We define two compatibility criteria, K95 and K99, by requiring that the squared Mahalanobis distance does not exceed 7.81473 and 11.34487, the 95th and 99th percentiles of a chi-squared distribution with three degrees of freedom. They are expected to retain approximately 95\% and 99\% of a population following the reference distribution. These percentages are not membership probabilities, since members of other populations with similar astrometry may also satisfy the criteria. We adopt K95 for our main analysis, which selects 2,556 of the 12,263 sources, and use K99 to investigate the sensitivity of our results (Section~\ref{sec:substellar_robustness}; Appendix~\ref{app:kinematic_threshold_sensitivity}).

As shown in Figure~\ref{fig:observational_selection}(d), K95 retains approximately 95\% of the modeled ONC membership probability in each of the three radial intervals of interest (Section~\ref{sec:kinematic_selection}). Within these intervals, the classification does not change when the correlations between the Gaia measurement errors are included (Appendix~\ref{app:kinematic_selection}).

\subsection{Spatial and Magnitude Restrictions}

The central ONC has been extensively investigated with HST and presents particular challenges for catalog photometry because of crowding and structured nebulosity. We therefore concentrate on the outskirts of the cluster. Restricting the analysis to projected distances $R\geq1.5$ pc leaves 1,809 sources, which we divide into the radial intervals $1.5\leq R<3$ pc, $3\leq R<5$ pc, and $R\geq5$ pc and the directional sectors of Section~\ref{sec:spatial_coordinates}.

To concentrate on very-low-mass stars and brown dwarfs, we also adopt the optical magnitude interval $17<G_{\rm AB}\leq21$. The bright boundary excludes 807 sources (44.6\%), and none are fainter than $G_{\rm AB}=21$, leaving 1,002. This interval does not correspond to a fixed mass interval, because the magnitude of an object of a given mass depends on its age and extinction. We quantify this dependence in Section~\ref{subsec:mass_accessibility}. The sensitivity to more restrictive observational selections is examined in Appendix~\ref{app:common_recovery_selection}.

Finally, we require a finite $G-G_{\rm RP}$ color, which is needed for the Bayesian inference and for modeling the photometric selection. This reduces the sample to 993 sources, hereafter the K95 optical parent sample (Figure~\ref{fig:observational_selection}(a)).

\subsection{Availability of Six-band Mass Posteriors}

Of the 993 sources in the K95 optical parent sample, 813 (81.9\%) satisfy the photometric requirements of the six-band inference (Section~\ref{sec:mass}) and have mass posteriors. Figure~\ref{fig:observational_selection}(b) shows that these requirements would be much more restrictive at faint magnitudes if they included $G_{\rm BP}$. Applying the master-sample radial, magnitude, and photometric requirements to the broader K99 inference catalog leaves 882 eligible sources. Of these, 880 satisfy
the minimum selection-probability requirements, adding 69 sources to the
811-source K95 master sample
(Appendix~\ref{app:kinematic_threshold_sensitivity}).

The fraction of sources with mass posteriors increases from 77.4\% at 1.5--3 pc to 82.4\% at 3--5 pc and 86.4\% beyond 5 pc. Differences in crowding, nebulosity, or photometric coverage may contribute to this variation. More importantly, the availability of the photometry may depend on brightness and color, and hence on mass, age, and extinction. If the relative probability of obtaining a mass posterior for brown dwarfs and VLM stars varied across the field, it could produce an apparent spatial variation in their abundance ratio.

\subsection{Correction for Incomplete Photometric Information}
\label{subsec:photometric_selection}

To account for the 180 sources without mass posteriors, we estimate the probability $S$ of obtaining a posterior as a function of quantities known for the entire optical parent sample: Gaia magnitude, optical color, and projected position. Each source with a posterior is then weighted by $1/S$, so that it also represents similar sources without one. This correction assumes that sources with and without posteriors, having similar observable properties, have statistically comparable physical properties. It addresses only the incomplete availability of mass estimates within the optical parent sample. Sources excluded by the astrometric, radial, or magnitude requirements cannot be recovered.

\begin{figure*}[t]
\centering
\includegraphics[width=\textwidth,height=0.87\textheight,keepaspectratio]
    {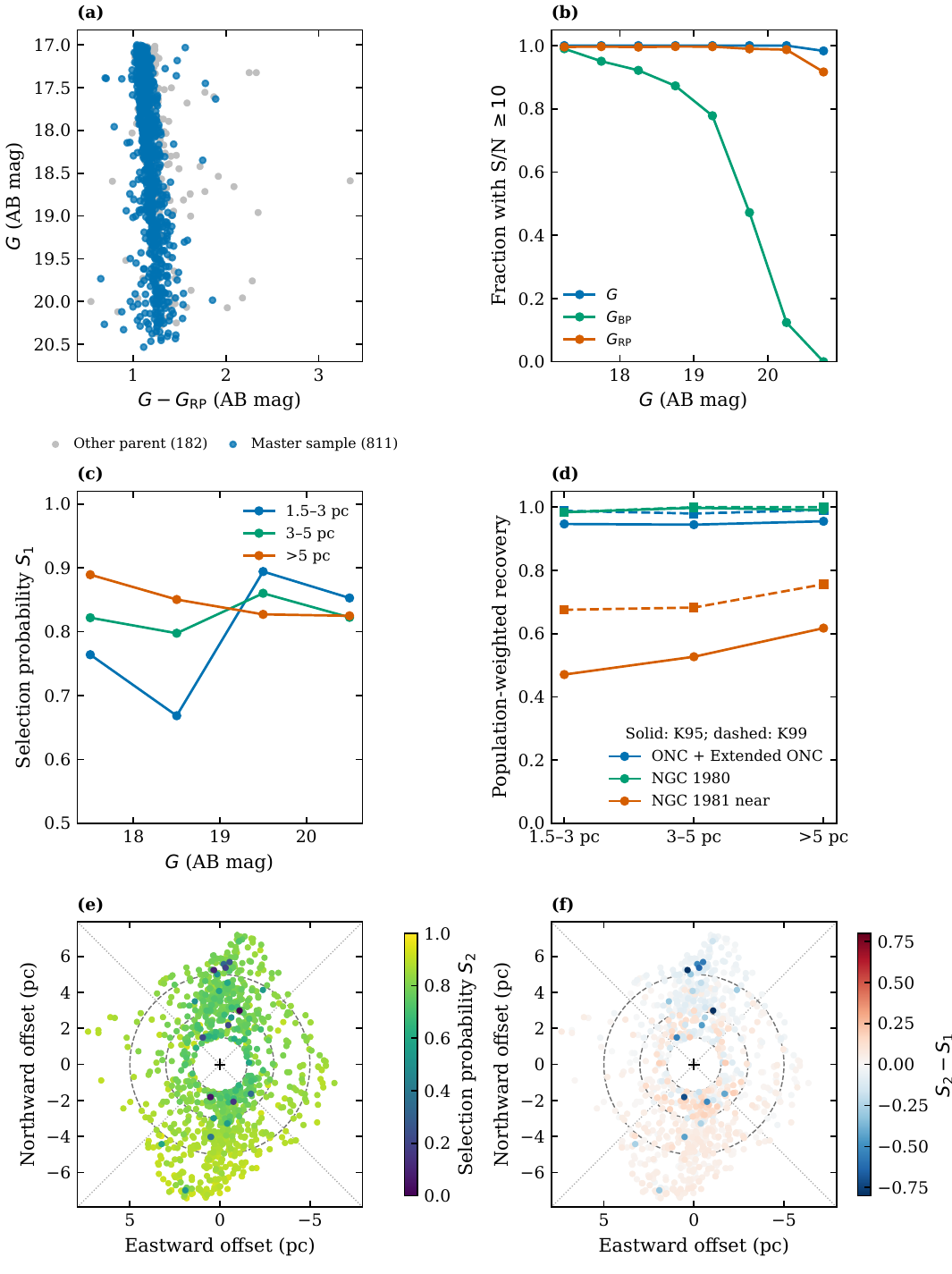}
\caption{
Observational selection of the Roman--Gaia master sample.
(a) Gaia color--magnitude diagram of the 993-source K95 optical parent sample. Blue symbols identify the 811 master-sample sources, and gray symbols identify the remaining 182 optical parent sources.
(b) Fraction of sources in the expanded optical comparison sample with Gaia photometric signal-to-noise ratios of at least 10 in each of the three Gaia passbands.
(c) Empirical probability $S_1$ of obtaining a six-band mass posterior as a function of Gaia $G$ magnitude and projected cluster-centric radius, conditional on the K95 selection.
(d) Population-weighted recovery fractions for the K95 (solid lines) and K99 (dashed lines) astrometric compatibility criteria, evaluated using the astrometric population model described in Section~\ref{sec:populations}.
(e) Probability $S_2$ of obtaining a six-band mass posterior, estimated from the logistic model and displayed at the projected positions of all 993 optical parent sources.
(f) Differences $S_2-S_1$ between the two probability estimates for the same sources. Positive values indicate that the logistic model predicts a higher probability of obtaining a mass posterior than the binned empirical model.
The dashed circles in panels (e) and (f) indicate projected distances of 1.5, 3, and 5 pc from the Trapezium, whose position is marked by a cross. The dotted lines separate the four directional sectors.
All recovery and selection probabilities are conditional on their respective observational parent samples and should not be interpreted as absolute population completeness.
}
\label{fig:observational_selection}
\end{figure*}

We consider two estimates of this probability. In the simpler model, $S_1$, we divide the optical parent sample into twelve groups, defined by the three radial intervals and four one-magnitude intervals in Gaia $G$. For a group $b$ containing $N_b$ sources, of which $n_b$ have mass posteriors, we adopt

\begin{equation}
S_{1,b}=\frac{n_b+0.5}{N_b+1},
\label{eq:selection_s1}
\end{equation}

where the half-count correction stabilizes the fraction in sparsely populated groups. The resulting probabilities range from approximately 0.67 to 0.89 (Figure~\ref{fig:observational_selection}(c)). The increase with projected distance is particularly apparent for $18<G_{\rm AB}\leq19$, from 0.67 in the innermost interval to 0.85 in the outermost, while the dependence on magnitude is not simply monotonic.

The more flexible model, $S_2$, is a logistic regression in which the probability depends on magnitude, color, and projected position (Appendix~\ref{app:photometric_selection}). It is fitted to the individual observables of all 993 sources and assigns a probability to each of them (Figure~\ref{fig:observational_selection}(e)). Averaged over the optical parent sample, the two models are very similar, at 0.815 for $S_1$ and 0.819 for $S_2$, compared with the observed fraction of 0.819. For individual sources, however, they differ by at least 0.05 in 43.6\% of the cases and by at least 0.10 in 11.4\% (Figure~\ref{fig:observational_selection}(f)).

Part of this difference reflects a directional variation that $S_1$ does not represent. Between 3 and 5 pc, mass posteriors are available for 74.0\% of the northern sources but for 87.3\% of the southern ones; beyond 5 pc, the corresponding fractions are 81.9\% and 88.6\%. We therefore adopt $S_2$ for the main analysis, and use $S_1$ to assess the sensitivity of our results (Appendix~\ref{app:photometric_weight_sensitivity}).

To limit the weight of individual sources to a maximum of five, we require $S_2\geq0.2$. Five of the 993 sources, with relatively red colors ($G-G_{\rm RP}$ between approximately 2.25 and 3.33 mag), do not satisfy this requirement. Three of them lack mass posteriors. The other two have valid posteriors, and are excluded because of their large weights rather than the quality of their mass estimates. All values of $S_1$ exceed 0.2.

The final sample comprises 811 sources, which represent the 988 retained sources of the optical parent sample. Each receives the weight

\[
w_i=\frac{1}{S_{2,i}},
\]

with a median of 1.19 and a maximum of 4.51. The corresponding values for $S_1$ are 1.22 and 1.50. In the following sections, the contribution of a source to a given population and mass interval is the product of its membership probability, its mass probability, and this weight.

\subsection{The Master Sample}
\label{subsec:primary_science_sample}

\begin{figure*}[t]
    \centering
    \includegraphics[width=0.95\textwidth]
        {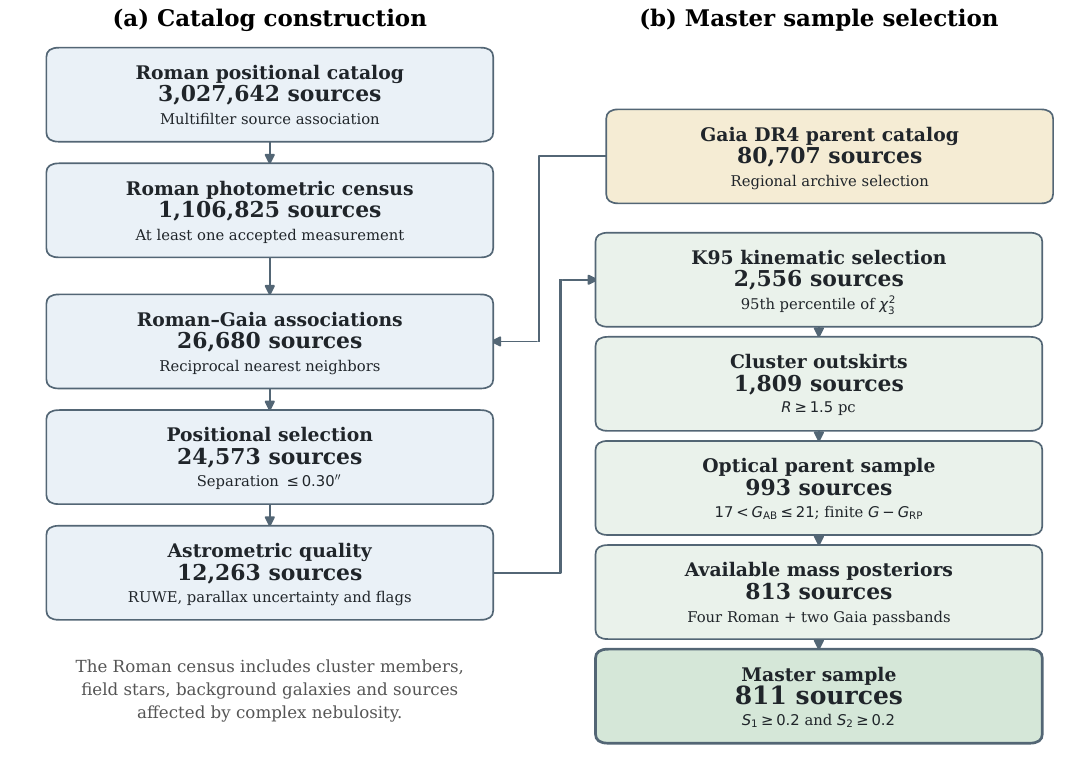}
    \caption{
    Construction of the Roman--Gaia master sample.
    (a) Consolidation of the Roman multifilter detections,
    association with Gaia DR4, and application of the
    astrometric quality requirements.
    (b) Application of the astrometric compatibility
    criterion, spatial and photometric restrictions,
    six-band inference requirements, and minimum
    selection-probability thresholds.
    Numbers indicate the sources remaining at
    each selection stage.
    }
    \label{fig:sample_construction}
\end{figure*}

The 811 sources satisfying the astrometric, spatial, magnitude, photometric, and minimum selection-probability requirements constitute the master sample used throughout this investigation (Science811 in the electronic catalogs). Figure~\ref{fig:sample_construction} summarizes its construction, from the Roman detections and their association with Gaia (panel~a) to the successive selections introduced in this section (panel~b). Its spatial distribution is shown in Figure~\ref{fig:survey_overview}(b), superimposed on the surface density of Roman sources with accepted F158 photometry. The latter should not be interpreted as the surface density of ONC members.

\section{Characterization of the Master Sample}
\label{sec:sample_characterization}

We characterize the 811 sources of the master sample, examining
the effects of the astrometric and optical magnitude requirements,
the inferred physical parameters, and the composition and ages of
the overlapping Orion populations. These results provide the basis
for our investigation of the spatial mass distribution.

\subsection{Potential Astrometric Selection Biases}
\label{sec:kinematic_selection}

Although K95 does not explicitly use positions or photometry, spatial
variations in the mean astrometry of the extended ONC and the magnitude
dependence of the Gaia uncertainties could still introduce
position-dependent or mass-dependent biases. To test for the former, we
return to the 12,263 astrometrically qualified Roman--Gaia associations
and apply the positional and optical magnitude restrictions of
Section~\ref{sec:science_sample} without imposing K95. The requirement
$R\geq1.5$ pc leaves 11,332 sources, and $17<G_{\rm AB}\leq21$ reduces
them to 9,245, of which 1,002 satisfy K95. Using the membership
probabilities $P_{ik}$, which are derived independently of K95, we
estimate the fraction of population $k$ retained by the criterion as

\begin{equation}
f_{{\rm K95},k}=
\frac{\sum_{i\in{\rm K95}}P_{ik}}
{\sum_{i\in{\rm parent}}P_{ik}},
\end{equation}

where the denominator includes all 9,245 sources of this optical
comparison sample.

For the combined ONC, the recovery fractions are 94.7\%, 94.5\%, and
95.5\% in the three radial intervals
(Figure~\ref{fig:observational_selection}(d)). Within this membership model, K95 introduces no
appreciable radial dependence in the estimated recovery of ONC members. It does not,
however, exclude other populations with overlapping astrometry: it retains
99.2\% of the inferred NGC~1980 population and approximately 55\% of the
near NGC~1981 population. Their contributions must be accounted for
statistically through the individual membership probabilities.

To test whether K95 preferentially rejects brown dwarfs, we use the
Roman--HST comparison sample of 113 brown dwarfs and 670 stars
(Section~\ref{sec:reference_catalogs}). Of these, 56 brown dwarfs and 335
stars, or 49.6\% and 50.0\%, have Gaia counterparts within $0\farcs30$
that satisfy our astrometric quality requirements. K95 retains 53 of these
brown dwarfs and 314 of the stars, or 94.6\% and 93.7\%. The stellar
fraction is not an independent test, because the same stars define the
reference distribution of the criterion. The brown dwarfs were not used in
that definition, and their recovery is close to the nominal 95\%. We
therefore find no evidence that K95 introduces an appreciable
mass-dependent rejection. For both populations, most of the losses occur
earlier, through the requirement for a suitable Gaia counterpart and
astrometric solution.

\subsection{Accessibility in Mass, Age, and Extinction}
\label{subsec:mass_accessibility}

The optical magnitude interval $17<G_{\rm AB}\leq21$ does not correspond
to a unique mass interval. We quantify this limitation using the
evolutionary and synthetic photometry grids of Section~\ref{sec:mass}
(Appendix~\ref{app:model_accessibility}).

Increasing extinction shifts the accessible interval toward higher masses:
more luminous stars enter the sample through the bright boundary, while
lower-mass objects are lost at the faint boundary.
Table~\ref{tab:optical_mass_accessibility} illustrates this effect for a
2 Myr population at 400 pc. The upper accessible mass increases from
$0.14$--$0.15\,M_\odot$ at $A_V=0$ to $0.29$--$0.30\,M_\odot$ at $A_V=2$
mag, beyond our very-low-mass stellar comparison interval, while the
minimum accessible mass reaches $0.068\,M_\odot$ at $A_V=5$ mag. The two
atmosphere families give very similar results.

\begin{deluxetable}{lcc}
\tablecaption{
Mass Intervals Accessible within the Gaia Magnitude Boundaries
\label{tab:optical_mass_accessibility}
}
\tablehead{
\colhead{$A_V$} &
\colhead{AGSS2009} &
\colhead{CIFIST} \\
\colhead{(mag)} &
\colhead{($M_\odot$)} &
\colhead{($M_\odot$)}
}
\startdata
0 & 0.030--0.142 & 0.030--0.152 \\
1 & 0.030--0.210 & 0.030--0.219 \\
2 & 0.033--0.293 & 0.032--0.305 \\
3 & 0.042--0.409 & 0.041--0.419 \\
5 & 0.068--0.762 & 0.068--0.770 \\
\enddata
\tablecomments{
Predictions for an age of 2 Myr, a distance of 400 pc,
and $17<G_{\rm AB}\leq21$.
Where the lower mass boundary is
$0.030\,M_\odot$, it corresponds to the lower
boundary of the diagnostic model grid, not
a measured detection limit.
The intervals describe accessibility under the
Gaia magnitude requirements alone.
}
\end{deluxetable}

Age has a comparable influence, since young low-mass objects generally
become less luminous as they evolve. At 400 pc and zero extinction, the
upper mass boundary increases from approximately $0.12\,M_\odot$ at 1 Myr
to $0.21$--$0.22\,M_\odot$ at 5 Myr and $0.28$--$0.29\,M_\odot$ at 10 Myr.
At young ages and low extinctions, the bright boundary may thus exclude a
substantial fraction of our stellar comparison interval.

Spatial variations in age or extinction can therefore produce an apparent
variation in the brown dwarf-to-star abundance ratio, even if the
underlying mass distribution is spatially invariant. The photometric
selection weights of Section~\ref{sec:science_sample} cannot compensate
for this effect, because they do not recover objects that never entered
the optical parent sample. In Section~\ref{sec:distribution} we instead
restrict the analysis to domains in mass, age, and extinction with more
comparable accessibility. These calculations describe model accessibility,
not observational completeness, which is also affected by crowding,
nebulosity, photometric coverage, and the availability of precise Gaia
astrometry.

\subsection{Posterior Mass, Age, and Extinction Distributions}
\label{subsec:source_posteriors}

\begin{figure*}[t]
\centering
\includegraphics[width=\textwidth]{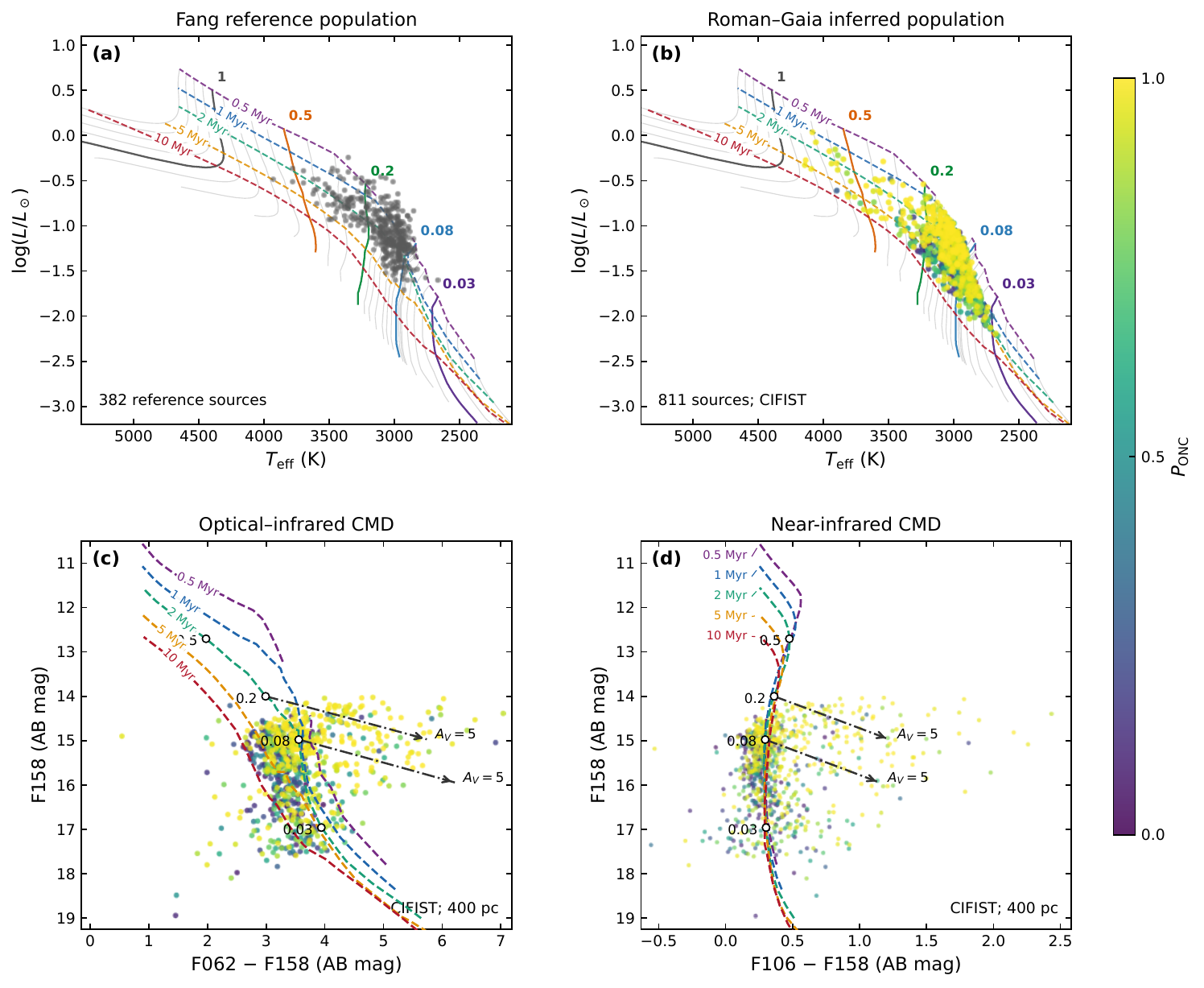}
\caption{
Evolutionary models and Roman photometry of the
young Orion population.
(a) Hertzsprung--Russell diagram of 382 sources
associated with the \citet{Fang2017}
spectroscopic catalog.
(b) Posterior mean effective temperatures and
logarithms of the posterior mean bolometric
luminosities of the 811 sources in the primary
Roman--Gaia master sample, inferred using the
CIFIST atmosphere library and the adopted
priors of $0\leq A_V\leq10$ mag and
$0.5\leq t\leq10$ Myr.
Solid curves in panels (a) and (b) identify
selected BHAC15 evolutionary tracks, labeled
in solar masses, and dashed curves represent
isochrones between 0.5 and 10 Myr.
(c,d) Observed Roman optical--infrared and
near-infrared color--magnitude diagrams of the
primary master sample, compared with unreddened
CIFIST isochrones at 400 pc.
Open circles identify selected masses along
the 2 Myr isochrone.
The arrows illustrate the displacement produced
by extinction of $A_V=5$ mag.
Sources in panels (b)--(d) are colored according
to their combined ONC membership probability.
}
\label{fig:evolutionary_models}
\end{figure*}

Figure~\ref{fig:evolutionary_models} compares the master sample with the
evolutionary models. Panel~(a) shows, for reference, the
Hertzsprung--Russell diagram of 382 sources associated with the Fang
spectroscopic catalog, a broader set than those used in
Section~\ref{sec:mass}. In panel~(b), each source of the master sample is
represented by its posterior mean effective temperature and luminosity.
These quantities follow from the evolutionary models and the joint
mass--age posterior; they are not independent measurements, and a single
point does not convey the extent of the individual posterior. The observed
color--magnitude diagrams in panels~(c) and (d) illustrate how both age and
extinction change the magnitude at a given mass.

\begin{deluxetable*}{llrrr}
\tablecaption{Distribution of Individual-Source Posterior Median Estimates\label{tab:science_sample_posteriors}}
\tablehead{
\colhead{Atmosphere} & \colhead{Quantity} &
\colhead{16th percentile} & \colhead{Median} & \colhead{84th percentile}
}
\startdata
AGSS2009 & Mass ($M_\odot$) & 0.053 & 0.091 & 0.147 \\
         & Age (Myr) & 1.05 & 1.67 & 3.24 \\
         & $A_V$ (mag) & 0.32 & 0.55 & 1.96 \\
\hline
CIFIST   & Mass ($M_\odot$) & 0.060 & 0.108 & 0.180 \\
         & Age (Myr) & 1.39 & 2.66 & 5.10 \\
         & $A_V$ (mag) & 0.29 & 0.51 & 1.93 \\
\enddata
\tablecomments{Percentiles evaluated across the 811 individual-source posterior median estimates, without population membership or inverse photometric selection weighting. These intervals describe the distribution of the individual estimates, not the uncertainty of an individual source or of the sample median.}
\end{deluxetable*}

Table~\ref{tab:science_sample_posteriors} summarizes the distributions of
the individual posterior medians. The median masses, $0.091\,M_\odot$ for
AGSS2009 and $0.108\,M_\odot$ for CIFIST, are close to the hydrogen-burning
limit, and the median extinctions are low. As expected from the magnitude
boundaries, the sample probes the low-mass, optically accessible population
rather than the full range of masses and extinctions present in Orion. The
two atmosphere families yield similar extinctions but different masses and
ages, with median ages of 1.67 and 2.66 Myr, respectively.

The parameters of individual sources remain uncertain. The median
logarithmic posterior widths are 0.237 and 0.275 dex in mass,
$\log_{10}(M_{84}/M_{16})$, and 0.651 and 0.605 dex in age,
$\log_{10}(t_{84}/t_{16})$, for AGSS2009 and CIFIST, respectively. These
uncertainties, and the correlations between mass, age, and extinction,
motivate the use of the full posterior distributions in the population
analysis.

\subsection{Population Composition of the Master Sample}
\label{subsec:sample_population_composition}

Because K95 also admits members of other Orion populations, the master
sample is not a catalog of individual ONC members. We determine its
statistical composition by summing the membership probabilities derived in
Section~\ref{sec:populations} (Table~\ref{tab:populations}). Using the reference membership solution, the combined
ONC accounts for 531.6 effective members, or 65.6\% of the sample, and
NGC~1980 for 214.4 (26.4\%). Most of the remainder is associated with
NGC~1981 and L1641N, and the Galactic field contributes less than 1\%.
These counts describe the observed sample, before photometric selection
weighting, and are not estimates of the intrinsic population sizes.

\begin{deluxetable*}{lrrr}
\tablecaption{Astrometric Population Census\label{tab:populations}}
\tablehead{
\colhead{Population} &
\colhead{Gaia mixture sample} &
\multicolumn{2}{c}{Master sample} \\
\colhead{} &
\colhead{$N_{\rm eff}$} &
\colhead{$N_{\rm eff}$} &
\colhead{(\%)}
}
\startdata
Central ONC     & 1053.3  & 204.7 & 25.25 \\
Extended ONC    & 1273.8  & 326.9 & 40.30 \\
NGC 1980        &  699.4  & 214.4 & 26.44 \\
NGC 1981 (near) &  328.9  &  30.0 &  3.70 \\
NGC 1981 (far)  &    4.5  &   0.8 &  0.10 \\
L1641N          &  174.5  &  26.8 &  3.30 \\
Galactic field  & 39164.7 &   7.4 &  0.92 \\
\hline
Total           & 42699   & 811   & 100.00 \\
\enddata
\tablecomments{Effective population counts are sums of the astrometric membership probabilities. The percentages give the fractional contribution of each population to the 811-source master sample. No inverse photometric selection correction is applied. All counts are conditional on the adopted astrometric mixture model.}
\end{deluxetable*}

\begin{figure*}[t]
\centering
\includegraphics[width=\textwidth]{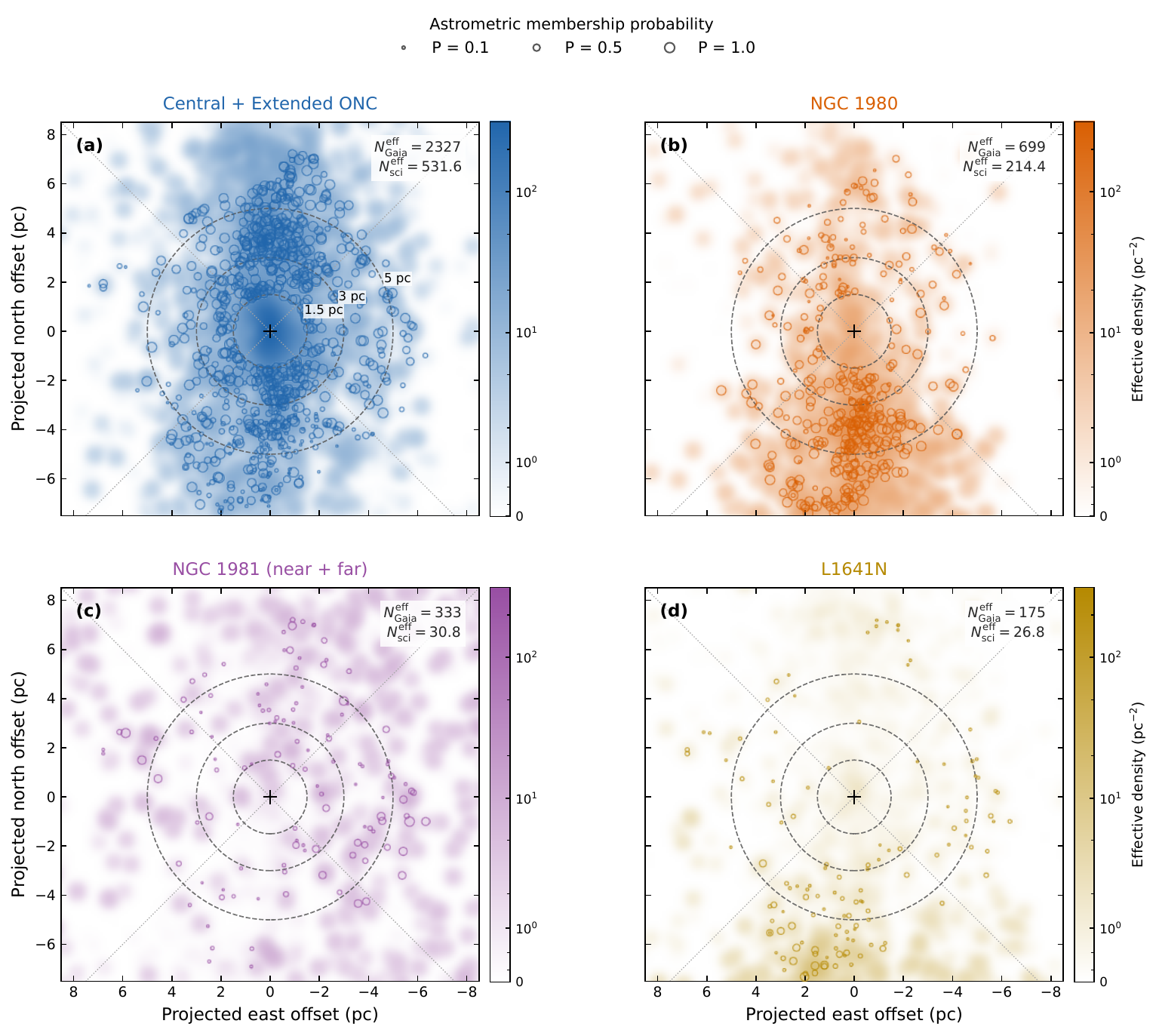}
\caption{
Spatial decomposition of the Orion populations
inferred from Gaia astrometry.
The panels show the combined central and extended
ONC, NGC 1980, the combined near and far NGC 1981
components, and L1641N.
The backgrounds represent membership-weighted
surface densities of the 42,699 Gaia sources
entering the astrometric mixture analysis, evaluated
on a grid with a sampling of 0.10 pc and smoothed
with a Gaussian kernel of standard deviation
0.25 pc.
All panels adopt the same absolute density
normalization and intensity stretch.
Open circles identify sources in the primary
Roman--Gaia master sample, with symbol areas
proportional to their membership probabilities.
For clarity, sources with membership probabilities
below 0.05 are omitted from the symbol overlays,
but contribute to the density maps and population
census.
Crosses mark the Trapezium, concentric circles
indicate projected radii of 1.5, 3, and 5 pc,
and dotted diagonal lines delimit the directional
sectors.
The annotated effective counts refer to the full
Gaia mixture sample and the primary master sample,
not only to the displayed spatial domain.
The density maps characterize the observed Gaia
population rather than intrinsic surface densities
corrected for observational completeness.
}
\label{fig:spatial_populations}
\end{figure*}

Figure~\ref{fig:spatial_populations} shows how this mixture changes across
the surveyed region. The effective ONC fraction decreases with projected
distance, from 78.5\% to 65.3\% and 52.3\% in the three radial intervals.
This trend is driven by the south, where the fraction falls from
approximately 71\% to 39\% and 34\%. In the north it remains high, at
approximately 87\%, 90\%, and 82\%. Beyond 3 pc toward the south, NGC~1980
accounts for more than half of the summed membership probability. A radial
variation in the relative abundance of brown dwarfs could consequently
reflect the changing mixture of populations rather than a variation within
the ONC.

Since our membership model incorporates spatial information, we also verify
that the membership probabilities are not determined primarily by the
spatial priors. The median ONC membership probability of the master sample
increases from 0.232 for the spatial prior alone to 0.828 after including
the individual astrometry, and the posterior exceeds the prior for
approximately 82.5\% of the sources (see also
Equation~\ref{eq:onc_information}). The astrometric measurements therefore
substantially modify the spatial priors. This is not an independent
validation of the memberships, because the sample was itself selected for
astrometric compatibility with the ONC. We examine alternative membership
prescriptions in Section~\ref{sec:substellar_robustness} and Appendix~\ref{app:membership_prescriptions}.

\subsection{Isochronal Age Distributions of the Orion Populations}
\label{subsec:population_ages}

Because age affects the accessible mass interval
(Section~\ref{subsec:mass_accessibility}), age differences between
populations, or within the ONC itself, could also introduce spatial
variations in the inferred abundance ratio. We first compare the
populations using all 811 sources, without restricting their masses.

For population $k$, we combine the joint posterior distributions of
effective temperature and luminosity of the individual sources
(Appendix~\ref{app:hr_posterior_transformation}), weighted by their
membership probabilities:

\begin{equation}
\mathcal{H}_k(T,\ell) =
\frac{
    \sum_i P_{ik}\,p_i(T,\ell)
}{
    \sum_i P_{ik}
},
\label{eq:population_hrd}
\end{equation}

where $\ell=\log_{10}(L/L_\odot)$ and $p_i(T,\ell)$ is the joint posterior
density of source $i$. The age distributions are constructed analogously
from the marginalized age posteriors. We do not apply photometric selection
weights here, as our objective is to characterize the observed sample.
Since the Gaia parallax contributes to both the membership probabilities
and the physical parameters, this combination is approximate rather than a
fully joint inference.

\begin{figure*}[t]
\centering
\includegraphics[width=\textwidth]{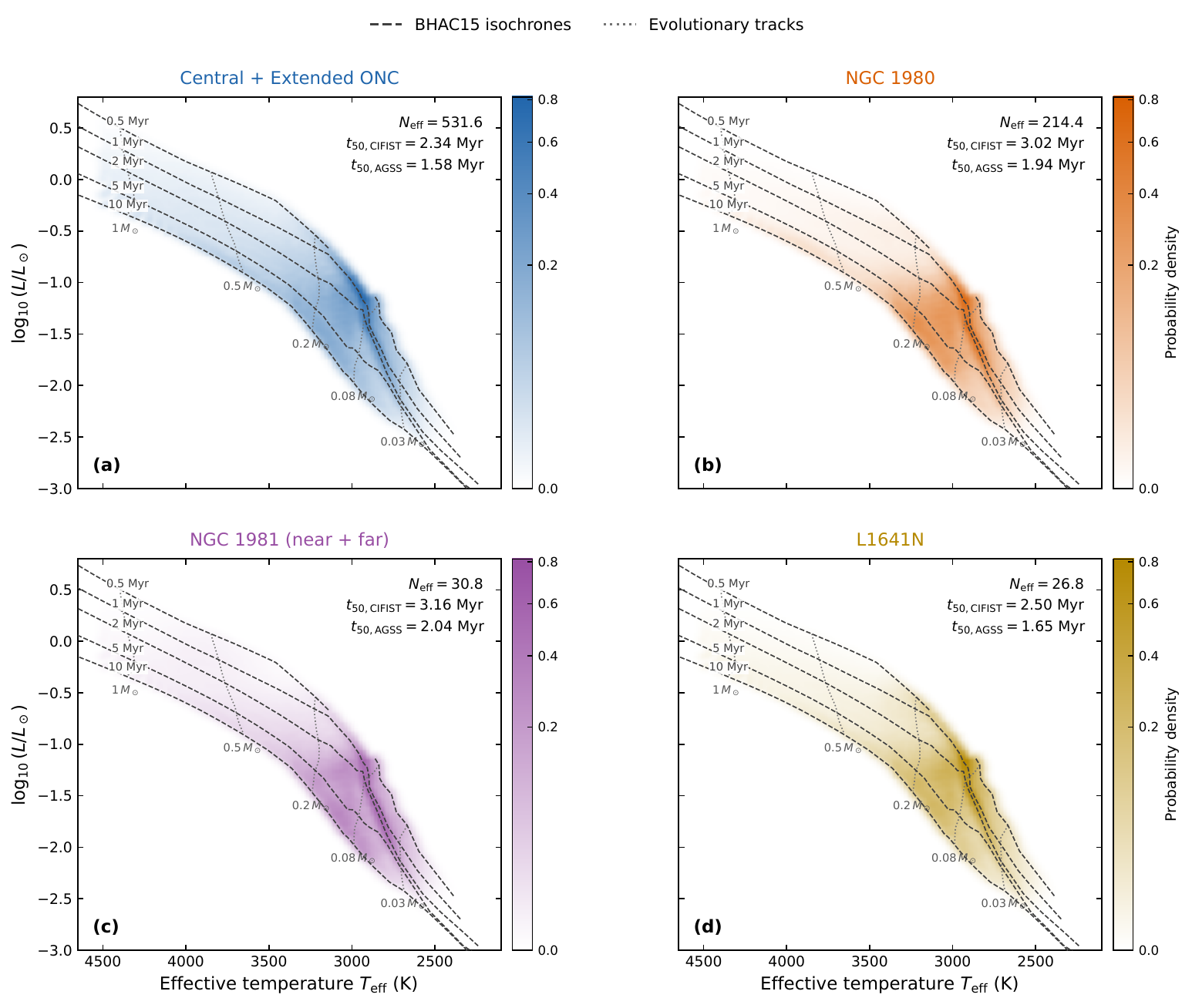}
\caption{
Membership-weighted posterior Hertzsprung--Russell
diagrams of the four principal astrometric
populations identified in the Orion region.
The color distributions represent the superposition
of the individual joint effective-temperature and
logarithmic-luminosity posterior distributions of
the Roman--Gaia master sample, weighted
by their respective astrometric membership
probabilities.
The stellar parameters are inferred using CIFIST
atmosphere models, BHAC15 evolutionary models,
and an extinction range of 0--10 mag.
Each population distribution is normalized to
unit integrated probability, and all panels
share the same probability density scale,
expressed per 100 K and per dex in luminosity.
A power-law intensity stretch with exponent 0.4 is used
to improve the visibility of low-density regions.
A Gaussian display kernel with standard deviations
of 20 K and 0.02 dex suppresses the discretization
of the evolutionary model grid.
Dashed lines indicate isochrones at 0.5, 1, 2, 5,
and 10 Myr, while dotted lines indicate evolutionary
tracks at the labeled masses.
The effective membership counts and median ages
derived from the membership-weighted age posterior
distributions are reported in each panel for both
atmosphere families.
}
\label{fig:population_hrd}
\end{figure*}

Figure~\ref{fig:population_hrd} shows the resulting Hertzsprung--Russell
diagrams, and Table~\ref{tab:population_ages} the corresponding ages. The
median ages of the combined ONC are 1.58 and 2.34 Myr for AGSS2009 and
CIFIST, respectively, compared with 1.94 and 3.02 Myr for NGC~1980. The
absolute age scale thus depends considerably on the adopted atmosphere
models, but both families yield a higher median age for NGC~1980, by
approximately 23\% and 29\%. The central and extended ONC components have
very similar ages. The distributions are broad and overlapping; their
percentiles describe the extent of the stacked posteriors, not the
uncertainties of the medians or the intrinsic age dispersions of the
populations.

\begin{deluxetable*}{lccc}
\tablecaption{
Isochronal Ages of the Orion Astrometric Populations
\label{tab:population_ages}
}
\tablehead{
\colhead{Population} &
\colhead{$N_{\rm eff}$} &
\colhead{AGSS2009} &
\colhead{CIFIST} \\
\colhead{} &
\colhead{} &
\colhead{Age (Myr)} &
\colhead{Age (Myr)}
}
\startdata
Combined ONC & 531.6 & 1.58 [0.70, 4.69] & 2.34 [0.86, 6.28] \\
\quad Central ONC & 204.7 & 1.58 [0.69, 4.84] & 2.30 [0.85, 6.37] \\
\quad Extended ONC & 326.9 & 1.59 [0.70, 4.60] & 2.37 [0.86, 6.22] \\
NGC 1980 & 214.4 & 1.94 [0.75, 5.01] & 3.02 [1.00, 6.69] \\
NGC 1981 & 30.8 & 2.04 [0.77, 5.55] & 3.16 [1.04, 7.07] \\
L1641N & 26.8 & 1.65 [0.69, 4.61] & 2.50 [0.86, 6.26] \\
\enddata
\tablecomments{
Effective population counts are sums of the
astrometric membership probabilities over the 811 sources of the master sample.
The ages are medians of the membership-weighted
marginalized age posterior distributions.
Intervals in brackets give the 16th and 84th
percentiles of these distributions, not confidence
intervals on their medians.
Both atmosphere families adopt an extinction
range of 0--10 mag and an age prior extending
from 0.5 to 10 Myr.
No inverse photometric selection correction is applied.
}
\end{deluxetable*}

\subsubsection{Dependence of the Inferred Ages on Mass}

The populations may be represented by different mass distributions, and the
systematic uncertainties of isochronal ages may themselves depend on mass.
We therefore repeat the comparison within the brown dwarf
($0.03$--$0.08\,M_\odot$) and very-low-mass stellar
($0.08$--$0.20\,M_\odot$) intervals. We restrict each joint mass--age
posterior to the selected interval without renormalizing it, so that a
source contributes in proportion to its probability of belonging to that
interval. Here we also apply the photometric selection weights
$S_{2,i}^{-1}$ (Appendix~\ref{app:restricted_age_posteriors}).

\begin{deluxetable*}{llcc}
\tablecaption{
Membership- and Selection-weighted Median Ages
\label{tab:mass_restricted_population_ages}
}
\tablehead{
\colhead{Atmosphere} &
\colhead{Mass interval ($M_\odot$)} &
\colhead{Combined ONC} &
\colhead{NGC 1980} \\
\colhead{} &
\colhead{} &
\colhead{Age (Myr)} &
\colhead{Age (Myr)}
}
\startdata
AGSS2009 & 0.03--0.08 & 1.41 & 1.50 \\
         & 0.08--0.20 & 1.38 & 2.16 \\
\hline
CIFIST   & 0.03--0.08 & 1.78 & 1.91 \\
         & 0.08--0.20 & 2.01 & 3.22 \\
\enddata
\tablecomments{
Median ages of stacked joint mass--age posteriors
restricted to the indicated mass intervals.
Individual source contributions are weighted by
the population membership probabilities and
$S_2^{-1}$.
The results are based on the 811 sources of the master sample.
}
\end{deluxetable*}

Table~\ref{tab:mass_restricted_population_ages} reveals an interesting
difference. The brown dwarfs of NGC~1980 and the ONC have similar median
ages, whereas the very-low-mass stars of NGC~1980 appear substantially
older than those of the ONC. We quantify this contrast through the ratio of
the NGC~1980 and ONC median ages, using a paired source bootstrap
(Appendix~\ref{app:age_bootstrap}). For brown dwarfs the ratio is
approximately 1.07 for both atmosphere families, with 95\% intervals of
$[0.997,1.143]$ for AGSS2009 and $[0.982,1.167]$ for CIFIST that include
unity. For very-low-mass stars the ratios are 1.56 $[1.39,1.77]$ and
1.60 $[1.41,1.80]$.

Dividing the stellar ratio by the substellar one gives 1.46 $[1.29,1.67]$
and 1.49 $[1.30,1.71]$. The age contrast between the two populations is
therefore significantly greater for very-low-mass stars than for brown
dwarfs, and the two atmosphere families agree on its size despite their
different absolute age scales. This does not establish that stars and brown
dwarfs have different formation histories. The intervals describe sampling
uncertainties only, and the result depends on the evolutionary and
atmosphere models, the age prior, and residual differences in accessibility
within each mass interval.

\subsubsection{Radial Dependence of the Inferred Ages}

We finally compare the median ages of ONC members in the inner
($1.5\leq R<3$ pc) and outer ($R\geq5$ pc) regions of the southern sector,
where the contribution of NGC~1980 increases, using the same mass intervals
and weights.

For very-low-mass stars, the outer-to-inner age ratios are
1.62 $[1.20,2.32]$ and 1.86 $[1.35,2.59]$ for AGSS2009 and CIFIST,
respectively, indicating an increase in the inferred stellar age toward the
outer southern ONC. For brown dwarfs, the ratios are 1.17 $[0.95,1.48]$ and
1.21 $[0.94,1.59]$, consistent with unity. A direct comparison of the
stellar and substellar ratios gives 1.38 $[0.946,2.057]$ and
1.54 $[1.018,2.273]$. The evidence for a mass-dependent radial age variation
is therefore suggestive, but significant only for CIFIST. It also depends on
the adopted membership model, particularly in the outer south, where the ONC
accounts for a minority of the observed population.

The changing population mixture and the possible radial age variation
motivate the membership-weighted analysis of the spatial mass
distribution in Section~\ref{sec:distribution}.

\section{Mass-Dependent Spatial Structure across the Hydrogen-Burning Limit}
\label{sec:distribution}

We now investigate whether the mass function of the ONC varies with
projected distance from the Trapezium and, in particular, whether
this variation extends into the substellar regime. Young objects on
either side of the hydrogen-burning limit are both contracting
gravitationally, and there is no a priori reason to expect a
discontinuity in their formation or dynamical evolution at this
boundary. The spatial distribution as a function of mass can therefore
show whether the mass segregation of stars continues among brown
dwarfs.

We first establish the radial trend, then investigate which
masses drive it, whether selection and inference effects can
produce it, and whether the intrinsic mass dependence extends
into the substellar regime. Unless otherwise specified, we use
the 811 sources of the master sample. The detailed statistical
experiments are presented in Appendix~\ref{app:population_sensitivity}.

\subsection{Radial Variation of the Brown Dwarf-to-VLM Star Number Ratio}
\label{subsec:population_estimator}
\label{sec:radial_substellar_abundance}

As a first measure of the relative spatial distributions of
brown dwarfs (BDs) and very-low-mass (VLM) stars, we consider
their number ratio in each projected radial interval,

\begin{equation}
{\cal R}_{\rm BD}=\frac{N_{\rm BD}}{N_{\rm VLM}},
\label{eq:substellar_abundance}
\end{equation}

where $N_{\rm BD}$ and $N_{\rm VLM}$ are the effective numbers
of ONC members in the mass intervals $0.03$--$0.08\,M_\odot$
and $0.08$--$0.20\,M_\odot$, respectively, as defined in
Section~\ref{sec:mass}.

We do not assign a single mass or a binary membership to each source.
Instead, we estimate the effective number of ONC members in a mass
interval $\mathcal M$ and a given spatial region as

\begin{equation}
N({\cal M})=\sum_i
\frac{P_{i,\rm ONC}}{S_{2,i}}
\int_{\cal M}p_i(M)\,dM,
\label{eq:effective_mass_population}
\end{equation}

where $P_{i,\rm ONC}$ is the combined central and extended ONC
membership probability, $S_{2,i}$ is the photometric selection
probability, and $p_i(M)$ is the marginalized mass posterior.
A source can thus contribute, with different weights, to several mass
intervals. The selection term corrects for the incomplete availability
of six-band mass posteriors within the optical parent sample
(Section~\ref{subsec:photometric_selection}), not for its absolute
completeness. The estimator neglects correlations between membership
and mass, both of which depend on the Gaia parallax
(Appendix~\ref{app:bayes}).

To quantify the radial variation, we define the enhancement factor

\begin{equation}
{\cal E}=
\frac{{\cal R}_{\rm BD}(R\geq5\,{\rm pc})}
{{\cal R}_{\rm BD}(1.5\leq R<3\,{\rm pc})},
\label{eq:substellar_enhancement}
\end{equation}

which exceeds unity when brown dwarfs become relatively more abundant
at larger projected distances $R$ from the Trapezium. Throughout this
section, brackets denote central 95\% source-bootstrap intervals
(Appendix~\ref{app:section7_statistical_framework}). They describe
sampling uncertainties conditional on the adopted inference,
membership, and selection models, not the full systematic
uncertainties. Paired values refer to AGSS2009 and CIFIST, in this
order.

\begin{figure*}[t]
\centering
\includegraphics[width=\textwidth]
{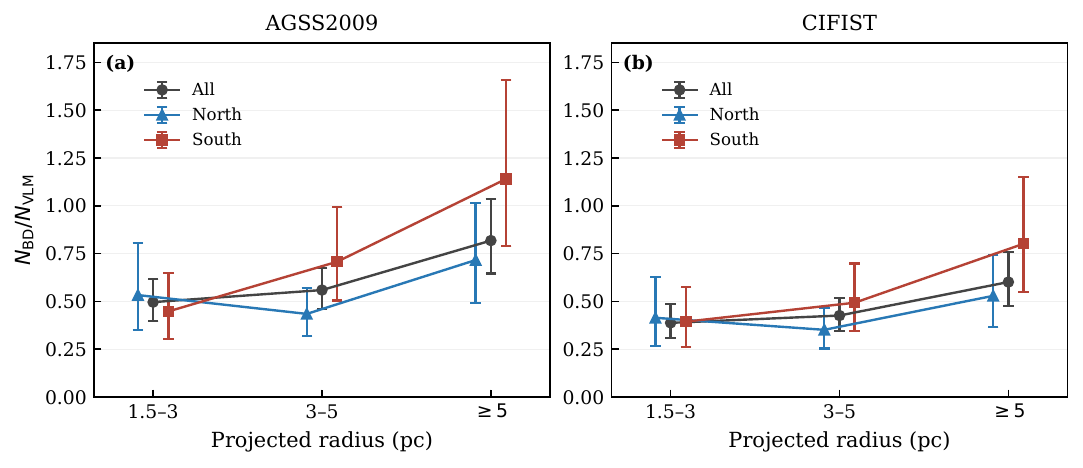}
\caption{
Posterior-weighted brown dwarf to very-low-mass stellar abundance
ratio for the master sample in three projected radial intervals, for the AGSS2009
(left) and CIFIST (right) atmosphere models. Brown dwarfs and
very-low-mass stars are defined by the mass intervals
$0.03$--$0.08\,M_\odot$ and $0.08$--$0.20\,M_\odot$,
respectively. Results are shown for the entire sample and
separately for the northern and southern populations.
The abundance estimates incorporate ONC membership probabilities
and inverse six-band selection probabilities.
Error bars represent central 95\% source-bootstrap intervals,
conditional on the adopted inference and selection models.
Lines connecting the measurements guide the eye between
discrete radial intervals.
}
\label{fig:radial_substellar_abundance}
\end{figure*}

Figure~\ref{fig:radial_substellar_abundance} shows that the relative
abundance of brown dwarfs increases with projected distance under both
atmosphere prescriptions. For the entire sample the enhancement factors
are 1.65 [1.20, 2.27] and 1.55 [1.12, 2.15], and both intervals exclude
unity. The increase is largest toward the south, where the number ratio
rises from 0.45 to 1.14 for AGSS2009 and from 0.39 to 0.80 for CIFIST,
corresponding to enhancements of 2.55 [1.51, 4.36] and
2.04 [1.19, 3.50]. The northern enhancements of 1.34 and 1.28 are more
modest, but a direct comparison of the two directions does not establish
a statistically significant difference
(Appendix~\ref{app:section7_mass_comparisons}; Table~\ref{tab:radial_substellar_abundance}).

Our principal observational finding is thus an outward increase in the
inferred relative abundance of brown dwarfs, by a factor of approximately
1.6 for the entire sample and two to two and a half toward the south.

\subsection{Which Masses Drive the Radial Enhancement?}
\label{subsec:comparison_mass}
\label{subsec:differential_mass_dependence}

An outward increase in the relative abundance of brown dwarfs does not
necessarily imply that the brown dwarfs themselves are more widely
distributed. The same effect arises if the stars used for comparison are
concentrated toward the cluster center. To distinguish the roles of the
two populations, we vary their mass intervals independently.

We first fix the brown dwarf interval at $0.05$--$0.08\,M_\odot$,
excluding the lowest masses, which are the most sensitive to age and
extinction at the faint magnitude boundary, and progressively raise the
upper mass boundary of the stellar population. For AGSS2009, the southern
enhancement increases from 1.66 for stars of $0.08$--$0.10\,M_\odot$ to
2.59 when the interval extends to $0.20\,M_\odot$ and 3.23 when it
extends to $1.00\,M_\odot$. CIFIST gives a similar trend
(Table~\ref{tab:comparison_mass}). This is the behavior expected if
higher-mass stars are more centrally concentrated, although the
measurements above $0.20\,M_\odot$ are increasingly affected by the
bright Gaia magnitude boundary.

We then fix the stellar interval at $0.08$--$0.20\,M_\odot$ and divide
the brown dwarfs at $0.05\,M_\odot$. The two substellar intervals give
almost identical enhancements, with a ratio of 0.96 for both atmosphere
prescriptions. Although the uncertainties are substantial
(Table~\ref{tab:comparison_bd_mass}), we find no evidence that the
enhancement is preferentially associated with the lowest-mass brown
dwarfs.

These results suggest that the spatial distribution depends on mass among
the low-mass stars, without comparably clear evidence within the
substellar population. We can examine this more directly by comparing
consecutive mass intervals without imposing a distinction between stars
and brown dwarfs. For each interval $\mathcal M_j$, we normalize the
outer-to-inner effective population ratio to that of a reference stellar
interval $\mathcal M_{\rm ref}$,

\begin{equation}
D_j=\frac{N_{\rm out}({\cal M}_j)/N_{\rm in}({\cal M}_j)}
{N_{\rm out}({\cal M}_{\rm ref})/N_{\rm in}({\cal M}_{\rm ref})},
\label{eq:differential_mass_ratio}
\end{equation}

where the inner and outer regions are those of
Equation~\ref{eq:substellar_enhancement}. We summarize the trend over a
specified mass range as

\begin{equation}
D_j\propto M_j^{-\gamma},
\label{eq:spatial_mass_exponent}
\end{equation}

where $M_j$ is the geometric center of $\mathcal M_j$ and $\gamma$ is
obtained from an equal-weight logarithmic fit. A positive exponent
indicates that lower inferred masses are relatively more abundant at
larger radii. The exponent describes the spatial mass dependence, not the
slope of the mass function.

\begin{figure*}[t]
\centering
\includegraphics[width=\textwidth]
{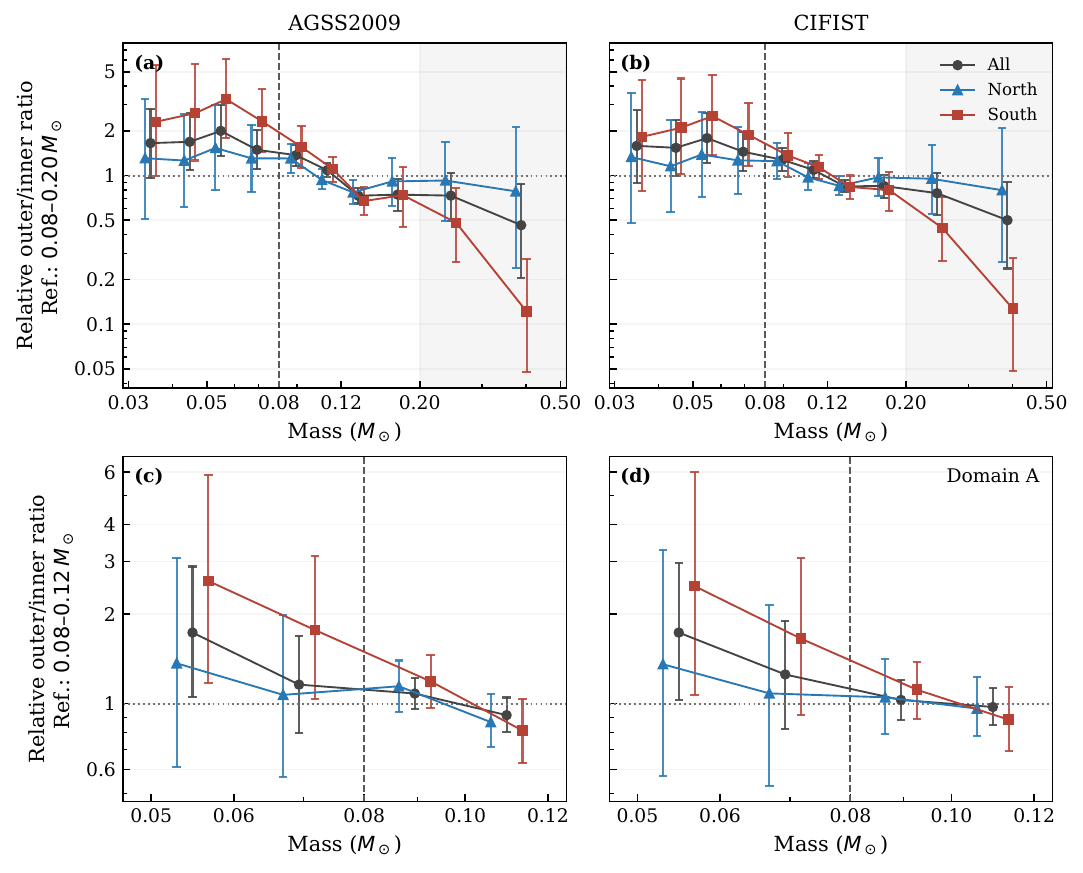}
\caption{
Differential spatial mass dependence of the inferred
ONC population in the master sample for AGSS2009 (left)
and CIFIST (right).
The upper panels show the outer-to-inner effective
population ratios for the reference inference,
normalized to the corresponding ratio for
$0.08$--$0.20\,M_\odot$.
The lower panels show the results within Domain A
(Section~\ref{sec:substellar_robustness}),
normalized to the corresponding ratio for
$0.08$--$0.12\,M_\odot$.
Gray, blue, and red symbols represent the entire
sample and the northern and southern sectors,
respectively.
Error bars denote central 95\% source-bootstrap
intervals.
Small horizontal offsets separate the directional
measurements.
Vertical dashed lines identify the adopted
hydrogen-burning limit.
The shaded region in the upper panels identifies
the higher mass range strongly affected by the
bright Gaia magnitude boundary.
}
\label{fig:mass_dependent_spatial_structure}
\end{figure*}

The upper panels of Figure~\ref{fig:mass_dependent_spatial_structure}
show a broad increase of $D_j$ toward lower inferred masses between 0.50
and $0.03\,M_\odot$, relative to $0.08$--$0.20\,M_\odot$. In the south,
all three intervals spanning $0.04$--$0.08\,M_\odot$ lie above unity under
both atmosphere prescriptions. Importantly, the trend appears to begin
above the hydrogen-burning limit: between 0.08 and $0.10\,M_\odot$ the
southern ratios are 1.56 [1.12, 2.16] and 1.37 [0.97, 1.95], although only
the AGSS2009 interval excludes unity. The individual measurements are
correlated and the central estimates are not strictly monotonic.
Nevertheless, they suggest that the enhancement of brown dwarfs is part
of a broader mass dependence, rather than an effect specifically
associated with crossing the hydrogen-burning limit.

\subsection{Can Selection or Inference Produce the Trend?}
\label{sec:substellar_robustness}
\label{subsec:physical_accessibility}
\label{subsec:physical_domain_sensitivity}

Before interpreting the trend in terms of mass segregation, we test
whether it can be produced by the optical magnitude boundaries, the
membership model, incomplete recovery, photometric calibration,
or the assumed distances and ages.
The detailed numerical comparisons are presented in
Appendix~\ref{app:population_sensitivity}.

\paragraph{Optical magnitude boundaries.}

If age or extinction varies with projected distance, the magnitude limits
can change the observed ratio of brown dwarfs to VLM stars even when the
mass function does not vary (Section~\ref{subsec:mass_accessibility}).
We therefore define a physical domain, Domain~A, within which objects on
both sides of the hydrogen-burning limit are accessible:

\begin{equation}
\begin{gathered}
0.05\leq M/M_\odot\leq0.12,\\
1\leq t/{\rm Myr}\leq3,\quad
0\leq A_V/{\rm mag}\leq2.
\end{gathered}
\label{eq:domain_a}
\end{equation}

Here, all sampled substellar models and 99.47\% of the sampled stellar
models satisfy $17<G_{\rm AB}\leq21$ under both atmosphere prescriptions
at 380, 400, and 420~pc. The domain is defined from the models, not from
the measured enhancement (Appendix~\ref{app:model_accessibility};
Table~\ref{tab:physical_domains}). Rather than selecting individual
objects, we integrate the joint posteriors over the domain $\Omega$,

\begin{equation}
N_\Omega({\cal M})=\sum_i
\frac{P_{i,\rm ONC}}{S_{2,i}}P_i({\cal M},\Omega),
\label{eq:restricted_population}
\end{equation}

where $P_i({\cal M},\Omega)$ is the probability that source $i$ lies in
both $\mathcal M$ and $\Omega$. The posteriors are not renormalized, so
that a source with little probability within the domain contributes
correspondingly little.

The southern enhancements within Domain~A are 2.00 [1.15, 3.65] and
1.89 [1.03, 3.61], similar to those obtained for the same mass intervals
without restricting age and extinction (Table~\ref{tab:accessible_enhancements}). The relative outer population
increases steadily toward lower inferred masses
(Figure~\ref{fig:mass_dependent_spatial_structure}, lower panels), with
southern exponents of 1.65 [0.46, 2.94] and 1.50 [0.22, 2.86]. For the
entire sample the exponents are 0.85 [0.08, 1.65] and
0.83 [$-0.01$, 1.69]; the evidence within Domain~A is therefore
significant under both prescriptions only in the south (Table~\ref{tab:spatial_mass_exponent}). Narrower domains
give similar results. A domain representing an older population
(Domain~D) gives enhancements near unity, but retains too little
posterior probability to establish a change
(Appendix~\ref{app:section7_domains}).

\paragraph{Population membership.}
\label{subsec:spatial_prior_sensitivity}
\label{subsec:membership_information}

NGC~1980 contributes substantially to the observed population in the
south, and the reference membership probabilities themselves incorporate
spatial information. The Domain~A trend is nevertheless recovered when we
use only the spatial population fractions, only the astrometric
likelihoods, or no membership weights at all
(Table~\ref{tab:membership_sensitivity};
Appendix~\ref{app:membership_prescriptions}). It also persists when the
compatibility criterion is relaxed from K95 to K99. This adds 69 sources
and lowers the standard southern enhancements by approximately 10\%,
to 2.28 [1.37, 3.83] and 1.84 [1.10, 3.11]. The Domain~A
exponents remain positive, at 1.46 [0.26, 2.69] and 1.34 [0.04, 2.67],
although the CIFIST enhancement within Domain~A becomes marginally
consistent with unity, at 1.78 [0.95, 3.31]
(Appendix~\ref{app:kinematic_threshold_sensitivity}).
Continuing the mixture optimization to convergence, or excluding the
reference stars of the far NGC~1981 component, which our model does not
separate from the ONC, has a negligible effect
(Appendix~\ref{app:mixture_convergence_sensitivity}). The trend therefore
does not depend on the adopted membership prescription, although these
tests do not independently validate the population model.

\paragraph{Observational recovery.}
\label{subsec:empirical_selection_sensitivity}

The correction for missing six-band photometry increases the southern
enhancement by only about 7\%. A potentially more serious limitation is
the loss of sources without adequate Gaia astrometry. Using the fraction
of Roman sources recovered by Gaia as a function of magnitude and color,
we find that recovery differs between the inner and outer southern
regions by similar amounts for brown dwarfs and VLM stars. For synthetic
Domain~A populations, comparing the same synthetic distribution
in the cells represented in both radial regions, it produces
apparent enhancements of only 1.003--1.016, with upper endpoints
of the propagated 95\% intervals not exceeding 1.26
(Appendix~\ref{app:section7_recovery}).

A more restrictive test retains only color--magnitude cells that are well
populated and well recovered by Gaia in both regions. It reduces the
enhancements by approximately 32\%, to 1.73 [1.01, 2.96] and
1.39 [0.81, 2.40], and the CIFIST result is then consistent with unity.
The interpretation of this test is ambiguous. In synthetic Domain~A
populations, the requirement on cell occupancy alone retains 85--87\% of
brown dwarfs but only 31--35\% of VLM stars, so that it can remove part
of the spatial dependence we wish to measure. The reduction cannot therefore be attributed solely to Gaia
astrometric incompleteness. Neither experiment establishes
absolute completeness.

\paragraph{Calibration, distances, ages, and accretion.}
\label{subsec:radial_age_prior_sensitivity}

Applying the tentative Gaia DR4 parallax corrections changes
the standard enhancements by less than 1\% and the southern
Domain~A enhancements by approximately 3--5\%
(Appendix~\ref{app:parallax_mass_sensitivity}). The assumed ages are more
important, because at a given luminosity an older age implies a larger
mass. Changing the age prior equally at all radii preserves the southern
enhancement, whereas adopting older ages in the outer region reduces it
(Appendix~\ref{app:age_prior_sensitivity}). For inner and outer prior
medians of 2.04 and 2.84~Myr both intervals remain above unity, but for an
outer median of 3.53~Myr, 1.7 times the inner value, the CIFIST
enhancement is already consistent with unity.

For comparison, the inferred southern outer-to-inner age ratios are 1.62
and 1.86 for VLM stars, but only 1.17 and 1.21 for brown dwarfs
(Section~\ref{subsec:population_ages}). A single prior for all masses does
not represent this difference, and the ages are inferred from the same
photometry as the masses. We therefore cannot independently exclude a
contribution from radial age variations. Combining older outer ages (2.84~Myr) with the common Gaia
recovery selection and additional inverse recovery weighting
gives enhancements of 1.48 [0.82, 2.67] and 1.17 [0.64, 2.12],
both consistent with unity.

Coherent offsets of $\pm0.15$ mag in F062, motivated by the
documented commissioning calibration limitations, change the
unrestricted southern enhancement by $-17\%$ to $+19\%$, but the
Domain~A enhancement by at most 4.3\% and the exponent by at most
0.07. The full-sample enhancement and the positive southern Domain~A
exponent persist for both atmosphere families under all tested
offsets, although the southern CIFIST enhancements become marginally
consistent with unity for the negative F062 offset
(Appendix~\ref{app:photometric_systematics}).

Adopting an alternative extinction law with $R_V=5.5$
instead of 3.1 slightly strengthens the inferred radial
mass dependence
(Appendix~\ref{app:extinction_law_sensitivity}).

Higher accretion is associated with larger inferred
Roman--Gaia masses relative to the HST reference
(Appendix~\ref{app:accretion_sensitivity}).
If accretion preferentially affects the inner population,
it could contribute to the observed enhancement.
If half of the inner population is displaced by $-0.05$~dex,
the CIFIST full-sample enhancement becomes marginally
consistent with unity; if all of it is displaced and the
outer population is unaffected, this holds for both
atmosphere families. The southern Domain~A mass-dependence
exponent nevertheless remains positive, at 1.52 and 1.49
even in the extreme case.

Taken together, these experiments show that the inferred radial
mass dependence is relatively insensitive to the adopted membership
prescription, photometric selection weights, Gaia parallax
correction, and extinction law. In the south, it persists within a physical domain where
the optical magnitude boundaries have little effect and the
estimated differential Gaia astrometric recovery is small.
The radial age distribution, observational recovery,
photometric calibration, and possible radial variations
in accretion remain important uncertainties, particularly
for the interpretation of the unrestricted sample.

\subsection{Does Mass Segregation Extend into the Substellar Regime?}
\label{sec:substellar_mass_migration}
\label{subsec:intrinsic_mass_dependence}
\label{subsec:physical_domain_migration}

The preceding tests concern the inferred masses. They do not establish
that mass segregation extends intrinsically below the hydrogen-burning
limit. If part of the posterior probability of a low-mass star falls
within the substellar interval, that star contributes to our effective
brown dwarf population. A radial variation of the stellar mass
distribution can then produce an apparent variation among brown dwarfs,
even if their intrinsic mass distribution is spatially invariant.

Excluding the posterior contributions closest to the limit
($0.072$--$0.088\,M_\odot$) increases the enhancement rather than removing
it (Appendix~\ref{app:mass_boundary_sensitivity}), but this does not address
redistribution between more widely separated masses. We therefore examine
the empirical performance of our mass inference, and then use forward
simulations to determine whether the observed trend requires an intrinsic
substellar gradient.

\paragraph{Empirical mass recovery.}

\begin{figure*}[t]
\centering
\includegraphics[width=\textwidth]
{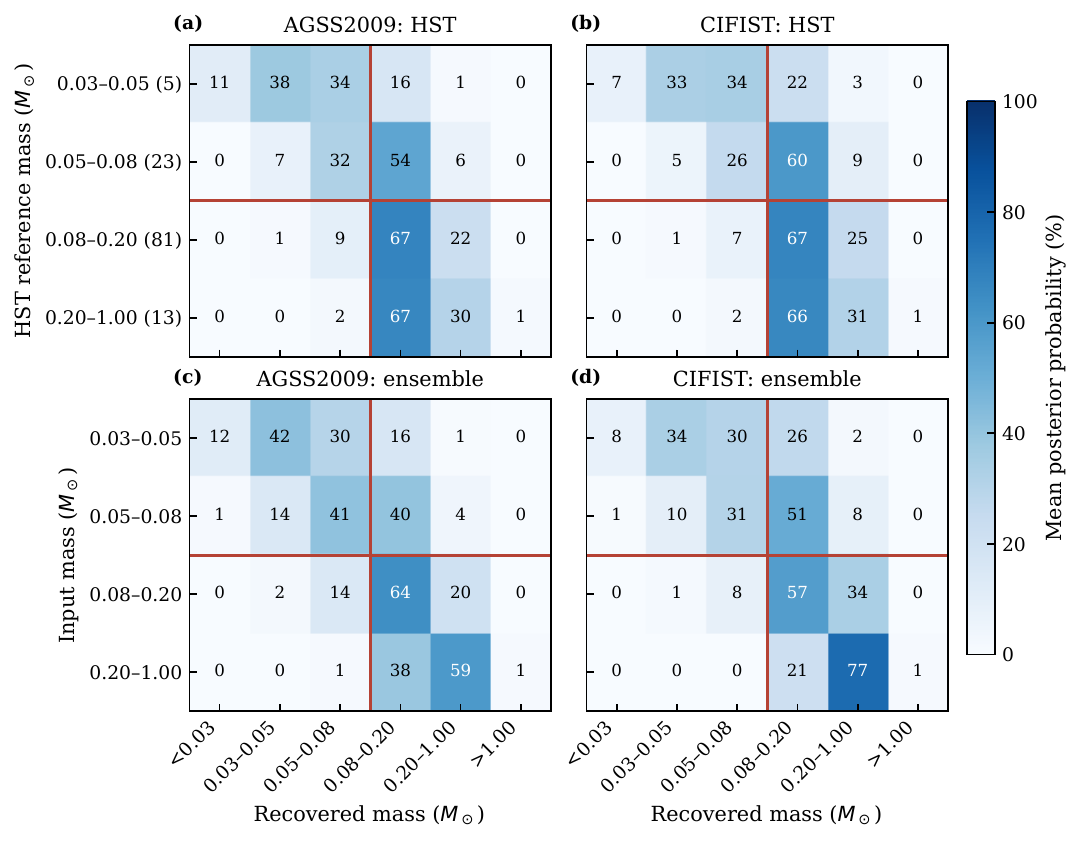}
\caption{
Empirical and synthetic posterior mass migration
for the two atmosphere families.
The upper panels show the mean posterior
probabilities assigned to the recovered
mass intervals for the 122 HST comparison objects
within the adopted optical magnitude boundaries,
using the extinction prior extending to
$A_V=10$ mag.
Numbers in parentheses identify the
empirical reference sample sizes.
The lower panels show the arithmetic mean
of 24 synthetic migration matrices for
each recovery atmosphere, encompassing
both input atmosphere prescriptions,
six physical scenarios, and the inner
and outer radial regions.
Each synthetic matrix retains its
original sampling weights.
The ensemble average is a descriptive
summary of the investigated configurations,
not a marginalization over their physical
probabilities.
Each row is normalized to unit probability,
with annotations expressed in percent and
rounded to the nearest integer.
Red lines identify the adopted
stellar--substellar boundary.
The HST reference masses are model-dependent
estimates, whereas the synthetic input
masses are known.
}
\label{fig:HST_mass_migration}
\end{figure*}

Of the 783 objects in the Roman--HST comparison sample
(Section~\ref{sec:reference_catalogs}), 122 have the measurements required
for our six-band inference and satisfy the optical magnitude boundaries.
According to their HST masses, 28 are brown dwarfs, 81 are VLM stars, and
13 are stars between 0.20 and $1.00\,M_\odot$. The upper panels of
Figure~\ref{fig:HST_mass_migration} show how our inference redistributes
their probability among mass intervals.

For HST masses of $0.03$--$0.05\,M_\odot$, approximately 72\% and 68\% of
the probability remains within the brown dwarf interval. These fractions
decrease to 40\% and 31\% for $0.05$--$0.08\,M_\odot$. Conversely,
approximately 8--10\% of the probability of the VLM stars is assigned to
the substellar interval. The net effect is a reduction from 28 reference
brown dwarfs to effective counts of 21.2 and 16.8
(Table~\ref{tab:empirical_abundance_recovery}), opposite to the increase
found for the Fang sample. The outcome depends on the mass distribution of
the comparison sample and on the inference assumptions, and neither
benchmark provides a universal correction. Both show that substantial
probability crosses the hydrogen-burning limit, so that part of the
spatial structure of the stellar population may be transferred to the
inferred brown dwarfs.

\paragraph{Forward modeling.}
\label{sec:substellar_forward_modeling}
\label{subsec:synthetic_mass_migration}
\label{subsec:segregation_discrimination}

To determine whether this transfer can reproduce the observations, we
consider three hypotheses:

\begin{enumerate}
\item H0: The intrinsic mass function is spatially invariant, and the
observed variation arises from selection and inference effects.

\item H1: The intrinsic spatial distribution depends on mass among stars,
whereas the shape of the substellar mass function is spatially invariant.

\item H2: The intrinsic spatial dependence on mass extends continuously
across the hydrogen-burning limit.
\end{enumerate}

We generate synthetic populations with prescribed intrinsic mass
distributions, calculate their Roman and Gaia photometry, apply the
observational selection and mass inference, and analyze the resulting
posteriors in the same manner as the observations
(Appendix~\ref{app:forward_simulation_methodology}). The simulations
reproduce the general pattern of the empirical redistribution
(Figure~\ref{fig:HST_mass_migration}, lower panels), but not its precise
amplitude. For HST masses of $0.05$--$0.08\,M_\odot$, our nominal 68\%
credible intervals contain the reference value in approximately 35\% of
the cases, compared with median synthetic coverages of 71\% and 59\%.
The HST masses are themselves model-dependent estimates
(Appendix~\ref{app:posterior_mass_migration}). We therefore use the
simulations to explore possible intrinsic distributions, not to correct
the observed one.

Under H0, the expected recovered abundance enhancements
for the scenarios with mass-independent input age prescriptions range from 0.90 to 1.22, well below the observed
southern values of 2.55 and 2.04. At most 1.31\% of finite-sample
realizations reach the corresponding observed enhancement
(Appendix~\ref{app:section7_forward_results}).

We also investigate populations with mass-dependent radial ages
and differential extinction, motivated by the inferred age
distributions in Section~\ref{subsec:population_ages}.
The realized outer-to-inner median age ratios are approximately
1.23 for brown dwarfs and 1.85 for VLM stars.
Fewer than 0.5\% of realizations reach the observed standard
enhancement. Across these configurations, the expected Domain~A
enhancements are 1.30--1.35 and the expected mass-dependence
exponents are 0.41--0.71, compared with the observed exponents
of 1.65 and 1.50. Up to approximately 12\% of realizations reach
the observed exponent (Appendix~\ref{app:mass_dependent_age_null}).
Within Domain A, approximately 8--17\% of these realizations reach the observed abundance enhancement.
Thus, the investigated radial age and extinction variations
can induce a positive inferred mass dependence, but the
spatially invariant mass functions have difficulty reproducing
the standard enhancement. These comparisons do not exclude
every possible H0 population.

To investigate H1 and H2, we multiply the numbers of outer synthetic
objects at each input mass by

\begin{equation}
w_{\rm out}(M)=
\begin{cases}
(M/M_0)^{-\gamma_{\rm BD}}, & M<M_0,\\
(M/M_0)^{-\gamma_\star}, & M\geq M_0,
\end{cases}
\label{eq:intrinsic_mass_gradient}
\end{equation}

where $M_0=0.08\,M_\odot$. In H1 we set $\gamma_{\rm BD}=0$ and
$\gamma_\star>0$, whereas in H2 we set $\gamma_{\rm BD}=\gamma_\star>0$.
These input exponents describe the intrinsic distributions and should not
be confused with the exponents recovered from the synthetic posteriors.

\begin{figure*}[t]
\centering
\includegraphics[width=\textwidth]
{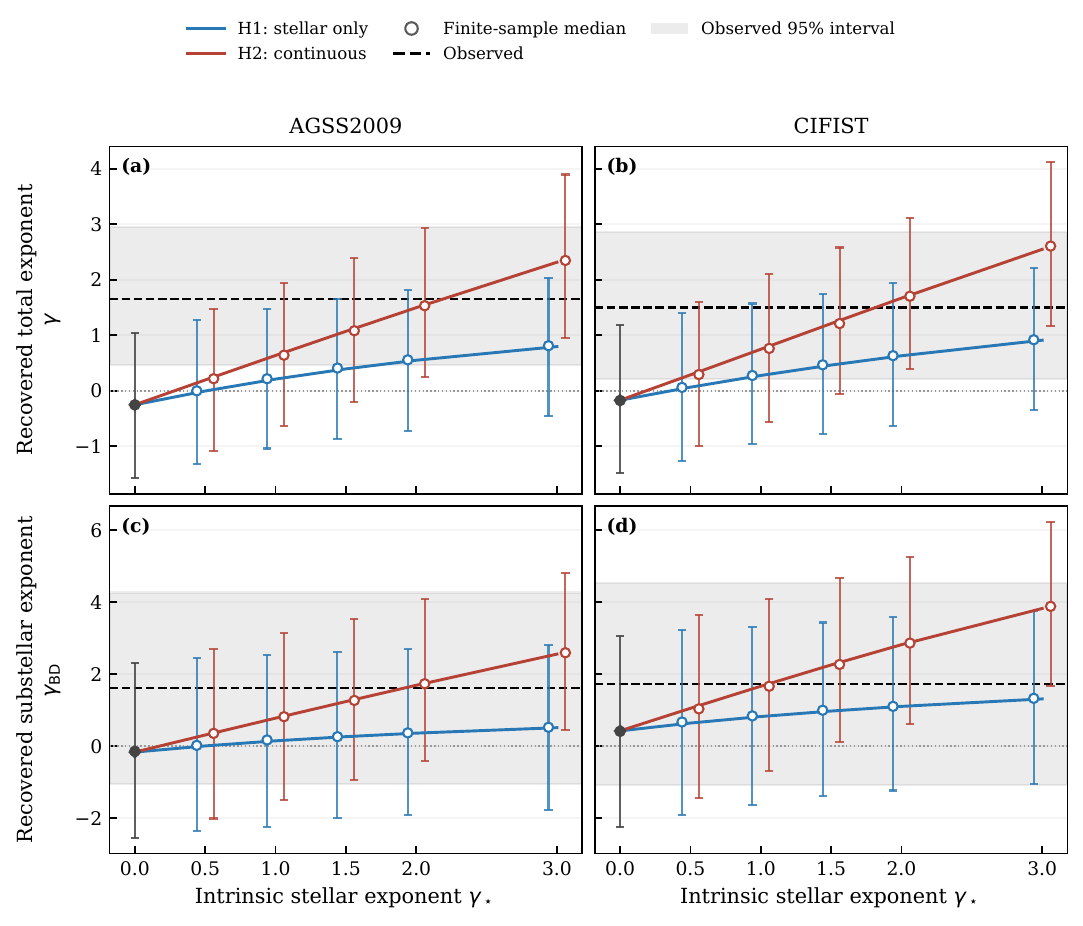}
\caption{
Recovered spatial mass-dependence exponents
for synthetic populations with intrinsic
stellar-only segregation (H1, blue) and
continuous segregation across the
hydrogen-burning limit (H2, red).
Both hypotheses reduce to the spatially
invariant mass distribution H0 at zero
intrinsic exponent.
The upper panels show the recovered exponent
across Domain A, while the lower panels show
the recovered exponent within the substellar
mass interval alone.
Results are presented for matched atmosphere
models and the representative scenario
combining differential extinction with nominal
inner and outer age centers of 2 and 3 Myr.
Solid curves denote the expected recovered
statistics.
Open symbols and error bars denote the medians
and central 95\% intervals of 4,000 finite-sample
realizations per configuration.
Horizontal dashed lines and gray bands indicate
the observed southern exponents and their central 95\% bootstrap intervals.
The simulation intervals describe finite-sample
fluctuations rather than uncertainties on the
expected response curves.
}
\label{fig:intrinsic_segregation_hypotheses}
\end{figure*}

Figure~\ref{fig:intrinsic_segregation_hypotheses} shows that a
sufficiently strong mass dependence among stars produces a positive
inferred exponent among brown dwarfs, even when their intrinsic
distribution is spatially invariant (H1). For the largest stellar input
exponent considered, $\gamma_\star=3$, the matched-atmosphere experiments
give expected exponents across Domain~A of 0.80 and 0.91. These are
smaller than the observed values of 1.65 and 1.50, but within their
bootstrap intervals (Table~\ref{tab:forward_mass_dependence}). When the
atmosphere models used to generate and recover the population differ, H1
can approach the observed central values: a differential-extinction
experiment with CIFIST input photometry, AGSS2009 recovery,
nominal inner and outer age centers of 2 and 2.6 Myr,
and $\gamma_\star=3$, gives median exponents of 1.61 across Domain~A and 1.81
among brown dwarfs. Continuous segregation (H2) reproduces the observed
gradients with a smaller input exponent of approximately 2.

The two hypotheses differ in the mass dependence they predict among brown
dwarfs, but the sample size and redistribution of posterior
probability between mass intervals limit our ability to distinguish them. In southern Domain~A,
the exponents within the substellar interval alone are
1.61 [$-1.06$, 4.27] and 1.73 [$-1.08$, 4.54], and those within the
stellar interval alone are 1.88 [$-0.34$, 4.10] and 1.14 [$-1.22$, 3.38].
All four intervals include zero. Only the trend across the combined mass
range is significantly constrained.

\paragraph{Summary.}
\label{sec:substellar_interpretation}

The Roman and Gaia observations reveal an outward increase
in the relative abundance of objects of lower inferred mass,
particularly toward the south of the ONC. The trend appears
to begin within the stellar population and extends, in the
inferred mass distribution, across the hydrogen-burning limit.

Our observations are consistent with a continuous extension
of mass segregation into the substellar regime, although
uncertainties in individual mass determinations prevent us
from excluding an intrinsic mass dependence confined to the
stellar population. In the following section we investigate
whether tangential kinematics provide complementary evidence.

\section{Tangential Kinematics}
\label{sec:kinematics}

The preceding spatial analysis reveals an increase in the inferred abundance of brown dwarfs relative to VLM stars toward the ONC outskirts, particularly to the south, but does not uniquely identify the physical origin of this trend. We now ask whether the present motions of stars and brown dwarfs provide complementary evidence for different dynamical histories.

Preferential dynamical redistribution of brown dwarfs might be accompanied by larger outward velocities, velocity dispersions, or velocity anisotropy relative to the low-mass stellar population. Gaia proper motions allow us to investigate these possibilities in the plane of the sky, distinguishing projected radial and azimuthal motions relative to the Trapezium from spectroscopic line-of-sight velocities.

\subsection{Tangential Velocity Estimators}
\label{sec:tangential_velocity_estimators}

At an adopted distance of 400 pc, tangential velocities are calculated as

\begin{equation}
\boldsymbol{v}_i =
\kappa
\left(
\boldsymbol{\mu}_i -
\boldsymbol{\mu}_{{\rm ref},i}
\right),
\label{eq:tangential_velocity}
\end{equation}

where $\kappa=4.74047\,d_{\rm kpc}$ and $\boldsymbol{\mu}_{{\rm ref},i}$ is the reference proper motion.

The inferred velocities depend on the adopted reference motion. We therefore consider three reference frames: the central ONC bulk motion, the mean extended ONC motion, and the position-dependent extended ONC velocity field derived in Section~\ref{sec:populations}. The latter is our principal reference frame because it accounts for the large-scale spatial variation of the mean astrometry.

For projected coordinates $(X_i,Y_i)$, the radial and azimuthal unit vectors are $\hat{\boldsymbol{e}}_{R,i}=(X_i,Y_i)/R_i$ and $\hat{\boldsymbol{e}}_{\phi,i}=(-Y_i,X_i)/R_i$. The corresponding velocity components are obtained by projecting $\boldsymbol{v}_i$ onto these directions.

The projected measurement variances are

\begin{equation}
\epsilon_{a,i}^{2} =
\kappa^2
\hat{\boldsymbol{e}}_{a,i}^{\rm T}
\boldsymbol{C}_{\mu,i}
\hat{\boldsymbol{e}}_{a,i},
\label{eq:projected_velocity_covariance}
\end{equation}

where $\boldsymbol{C}_{\mu,i}$ is the full Gaia proper-motion covariance matrix.

For mass interval $\mathcal{M}$, we adopt weights $w_i=P_{i,\rm ONC}P_{i,\mathcal{M}}/S_{2,i}$, with weighted mean $\overline{v}=\sum_i w_i v_i/W$, where $W=\sum_i w_i$.

The measurement-error-corrected variance is

\begin{equation}
s_{\rm int}^{2} =
\frac{
\displaystyle\sum_i w_i(v_i-\overline{v})^2
-
\displaystyle\sum_i w_i
\left(1-\frac{w_i}{W}\right)\epsilon_i^2
}{D},
\label{eq:intrinsic_velocity_variance}
\end{equation}

where $D=W-\sum_i w_i^2/W$. The correction assumes independent measurement errors between sources and does not correct for kinematic selection.

Uncertainties in the velocity-moment comparisons are estimated from 4,000 paired source-bootstrap realizations, retaining negative variance estimates in the statistical comparisons. The separate comparison with the template-predicted anisotropy uses 10,000 paired realizations. The intervals are conditional on the adopted mass posteriors, membership probabilities, and reference velocity fields.

\subsection{Mass-dependent Tangential Motions}
\label{sec:mass_dependent_kinematics}

We use the master sample and the unrestricted mass posteriors, comparing brown dwarfs ($0.03$--$0.08\,M_\odot$) with VLM stars ($0.08$--$0.20\,M_\odot$), without imposing the additional Domain A restrictions.

Table~\ref{tab:kinematic_reference_frames} illustrates why the choice of reference motion matters. At projected radii of 3--5 pc, the inferred brown dwarf minus VLM mean radial velocities are approximately 0.33 km s$^{-1}$ relative to the central ONC bulk motion, with nominal 95\% intervals excluding zero. The differences decrease to 0.16 and 0.18 km s$^{-1}$ relative to the local velocity field, and both intervals then include zero.

The table thus demonstrates that an apparent differential outward motion can depend on how the regional velocity structure is represented. An interpretation based exclusively on the central cluster motion would overstate the evidence for different stellar and substellar kinematics.

\begin{deluxetable*}{llcc}
\tablecaption{
Reference-frame dependence of the differential
projected radial velocity
\label{tab:kinematic_reference_frames}
}
\tablehead{
\colhead{Spatial interval} &
\colhead{Reference frame} &
\colhead{AGSS2009} &
\colhead{CIFIST} \\
\colhead{} &
\colhead{} &
\colhead{$\Delta v_R$ (km s$^{-1}$)} &
\colhead{$\Delta v_R$ (km s$^{-1}$)}
}
\startdata
All, $3\leq R<5$ pc & Central ONC & $0.336\,[0.060,0.597]$ & $0.327\,[0.046,0.602]$ \\
 & Extended ONC & $0.210\,[-0.051,0.461]$ & $0.227\,[-0.039,0.494]$ \\
 & Local gradient & $0.156\,[-0.099,0.403]$ & $0.183\,[-0.079,0.447]$ \\
\hline
South, $R\geq5$ pc & Central ONC & $0.322\,[-0.293,0.961]$ & $0.320\,[-0.339,0.989]$ \\
 & Extended ONC & $0.270\,[-0.382,0.945]$ & $0.267\,[-0.423,0.974]$ \\
 & Local gradient & $0.284\,[-0.355,0.945]$ & $0.281\,[-0.394,0.978]$ \\
\enddata
\tablecomments{
$\Delta v_R=\overline{v}_{R,\rm BD}
-\overline{v}_{R,\rm VLM}$.
Brackets indicate central 95\% paired-bootstrap intervals.
All measurements use the master sample mass posteriors
and population and selection weights.
}
\end{deluxetable*}

The southern population beyond 5 pc is particularly interesting because it exhibits the largest inferred substellar abundance enhancement. This interval contains 124 master-sample sources. As summarized in Table~\ref{tab:outer_southern_kinematics}, the mean radial velocities of the inferred brown dwarf population relative to the local velocity field are approximately $-0.10$ and $-0.08$ km s$^{-1}$, compared with $-0.39$ and $-0.37$ km s$^{-1}$ for VLM stars using AGSS2009 and CIFIST, respectively.

The resulting differential radial velocities are positive, approximately 0.28 km s$^{-1}$, but their conditional 95\% intervals extend from approximately $-0.4$ to $+1.0$ km s$^{-1}$. Neither population exhibits a positive mean radial residual in this reference frame, and the differential azimuthal velocities are consistent with zero. Thus, the region exhibiting the strongest spatial abundance enhancement does not provide compelling evidence for preferential outward motion of brown dwarfs.

The inferred brown dwarfs do not exhibit larger radial velocity dispersions than VLM stars in this region. The central estimates of the radial variance differences are negative for both atmosphere prescriptions, but their uncertainties are substantial and the corresponding confidence intervals include zero.

For the population beyond 5 pc combining all directions, we find differential azimuthal velocities of $-0.216\,[-0.456,0.022]$ and $-0.246\,[-0.485,-0.008]$ km s$^{-1}$ relative to the local velocity field. Although the central estimates agree between the atmosphere families, only the CIFIST interval marginally excludes zero. Given the correlated comparisons and the directional structure of the population, we do not regard this as compelling evidence for differential rotation.

Taken together, the measurements do not establish systematically enhanced outward motion or velocity dispersion among inferred brown dwarfs.

\subsection{Projected Velocity Anisotropy}
\label{sec:projected_velocity_anisotropy}

We characterize the velocity anisotropy in the plane of the sky using

\begin{equation}
\beta_{\rm 2D}
=1-\frac{\sigma_\phi^2}{\sigma_R^2},
\label{eq:projected_anisotropy}
\end{equation}

where $\sigma_R$ and $\sigma_\phi$ are the measurement-error-corrected velocity dispersions.

\begin{deluxetable*}{lcc}
\tablecaption{
Tangential kinematics of the southern population
beyond 5 pc
\label{tab:outer_southern_kinematics}
}
\tablehead{
\colhead{Quantity} &
\colhead{AGSS2009} &
\colhead{CIFIST}
}
\startdata
\multicolumn{3}{c}{Mean velocities (km s$^{-1}$)} \\
$\overline{v}_{R,\rm BD}$ & $-0.104$ & $-0.084$ \\
$\overline{v}_{R,\rm VLM}$ & $-0.388$ & $-0.366$ \\
$\Delta v_R$ & $0.284\,[-0.355,0.945]$ & $0.281\,[-0.394,0.978]$ \\
$\Delta v_\phi$ & $-0.010\,[-0.390,0.368]$ & $-0.040\,[-0.428,0.345]$ \\
\hline
\multicolumn{3}{c}{Intrinsic velocity dispersions (km s$^{-1}$)} \\
$\sigma_{R,\rm BD}$ & $1.644$ & $1.617$ \\
$\sigma_{R,\rm VLM}$ & $1.752$ & $1.763$ \\
$\sigma_{\phi,\rm BD}$ & $0.998$ & $1.046$ \\
$\sigma_{\phi,\rm VLM}$ & $0.947$ & $0.929$ \\
\hline
\multicolumn{3}{c}{Intrinsic variance differences (km$^2$ s$^{-2}$)} \\
$\Delta\sigma_R^2$ & $-0.367\,[-2.210,1.242]$ & $-0.494\,[-2.465,1.223]$ \\
$\Delta\sigma_\phi^2$ & $0.099\,[-0.371,0.611]$ & $0.232\,[-0.280,0.771]$ \\
\hline
\multicolumn{3}{c}{Projected velocity anisotropy} \\
$\beta_{\rm 2D,BD}$ & $0.632\,[0.390,0.796]$ & $0.581\,[0.273,0.780]$ \\
$\beta_{\rm 2D,VLM}$ & $0.708\,[0.319,0.862]$ & $0.723\,[0.391,0.861]$ \\
$\Delta\beta_{\rm 2D}$ & $-0.076\,[-0.301,0.292]$ & $-0.141\,[-0.426,0.197]$ \\
\enddata
\tablecomments{
The measurements use the master sample.
Velocities are evaluated relative to the
position-dependent extended ONC velocity field.
Differences are defined as the brown dwarf value
minus the corresponding VLM value.
Brackets indicate central 95\% paired-bootstrap intervals.
}
\end{deluxetable*}

Table~\ref{tab:outer_southern_kinematics} reveals a common kinematic property of the two inferred mass populations. Their radial velocity dispersions in the southern outskirts beyond 5 pc are approximately 1.6--1.8 km s$^{-1}$, compared with azimuthal dispersions of 0.9--1.1 km s$^{-1}$. The corresponding projected anisotropy parameters are approximately 0.6 for brown dwarfs and 0.7 for VLM stars.

Although the individual conditional intervals exclude isotropy, the differences between the two mass populations are consistent with zero. Positive radial anisotropy is also found when combining all directions in the outermost radial interval, whereas the estimates at smaller radii are generally closer to isotropy or less well constrained.

Radial anisotropy must not be confused with net outward motion: it describes the relative dispersions of the radial and azimuthal velocity components rather than their means. Furthermore, an anisotropic Cartesian velocity distribution can produce unequal projected radial and azimuthal dispersions when sampled over restricted directional sectors. We investigate this geometrical contribution using the extended ONC astrometric template.

\subsubsection{Comparison with the extended ONC
astrometric template}
\label{subsec:template_anisotropy}

To assess how much of the observed radial anisotropy can be attributed to the intrinsic velocity structure of the extended ONC, we project its astrometric covariance onto the radial and azimuthal directions of the 124 master-sample sources in the southern outskirts beyond 5 pc.

The extended ONC astrometric template has an anisotropic intrinsic proper-motion covariance. Its projection onto the cluster-centric directions predicts different radial and azimuthal variances,

\begin{equation}
V_{{\rm tpl},a,i} =
\kappa^2
\hat{\boldsymbol{e}}_{a,i}^{\rm T}
\boldsymbol{C}_{\mu,\rm tpl}
\hat{\boldsymbol{e}}_{a,i},
\label{eq:template_projected_variance}
\end{equation}

where $\boldsymbol{C}_{\mu,\rm tpl}$ is the intrinsic template covariance.

We evaluate the predicted population variances using the observed source positions and the same population and selection weights as the observations.

The predicted radial dispersions are approximately 1.52--1.54 km s$^{-1}$, compared with azimuthal dispersions of 1.09--1.11 km s$^{-1}$.

We define the excess projected anisotropy as

\begin{equation}
\delta\beta_{\rm 2D} =
\beta_{\rm obs}-\beta_{\rm tpl},
\label{eq:excess_projected_anisotropy}
\end{equation}

and the corresponding excess radial-minus-azimuthal variance as

\begin{align}
{\cal A}_{\rm excess}={}&
(\sigma_{R,\rm obs}^{2}
-\sigma_{\phi,\rm obs}^{2})
\nonumber\\
&-
(\sigma_{R,\rm tpl}^{2}
-\sigma_{\phi,\rm tpl}^{2}).
\label{eq:excess_variance_anisotropy}
\end{align}

\begin{deluxetable*}{llcccc}
\tablecaption{
Observed and Template-Predicted Projected
Velocity Anisotropy
\label{tab:template_anisotropy}
}
\tablehead{
\colhead{Atmosphere} &
\colhead{Population} &
\colhead{$\beta_{\rm obs}$} &
\colhead{$\beta_{\rm tpl}$} &
\colhead{$\beta_{\rm obs}-\beta_{\rm tpl}$} &
\colhead{${\cal A}_{\rm excess}$} \\
\colhead{} &
\colhead{} &
\colhead{} &
\colhead{} &
\colhead{} &
\colhead{(km$^2$ s$^{-2}$)}
}
\startdata
AGSS2009 & BD & 0.632 & 0.476 & $0.156\,[-0.080,0.314]$ & $0.602\,[-0.335,1.560]$ \\
AGSS2009 & VLM & 0.708 & 0.496 & $0.212\,[-0.175,0.380]$ & $1.005\,[-0.690,3.203]$ \\
CIFIST & BD & 0.581 & 0.474 & $0.107\,[-0.183,0.297]$ & $0.420\,[-0.563,1.427]$ \\
CIFIST & VLM & 0.723 & 0.495 & $0.227\,[-0.106,0.379]$ & $1.081\,[-0.529,3.141]$ \\
\enddata
\tablecomments{
The comparison uses the southern population
at projected radii $R\geq5$ pc and the
position-dependent extended ONC reference field.
The template predictions account for the actual
source positions and population weights.
${\cal A}_{\rm excess}$ denotes the difference
between the observed and template-predicted
radial-minus-azimuthal intrinsic variances.
Brackets indicate central 95\% intervals from 10,000 paired source-bootstrap realizations, conditional on the fixed astrometric template.
}
\end{deluxetable*}

Table~\ref{tab:template_anisotropy} compares the measured anisotropy with that predicted by the intrinsic velocity covariance of the extended ONC. The template alone predicts projected anisotropy parameters of approximately 0.47--0.50, accounting for much of the observed radial anisotropy. Although all four central estimates of the excess anisotropy are positive, their confidence intervals include zero. The same is true of the excess radial-minus-azimuthal variances.

The measured radial anisotropy therefore does not establish the presence of an additional dynamical process beyond that represented by the extended ONC velocity distribution. Moreover, the central estimates of the excess anisotropy are larger for VLM stars than for brown dwarfs under both atmosphere prescriptions.

This comparison is conditional on the fitted template covariance and does not account for the full astrometric selection function. In particular, K95 is based on the HST astrometric reference distribution rather than the extended ONC template.

\subsection{Kinematic Constraints on the Extended Substellar Population}
\label{sec:kinematic_constraints}

The tangential kinematics provide an important qualification to the spatial results of Section~\ref{sec:distribution}. Although the inferred brown dwarf abundance increases relative to that of VLM stars toward the outskirts, the two mass populations do not exhibit statistically established differences in outward motion, velocity dispersion, or projected radial anisotropy.

The observations therefore provide no independent kinematic support for preferential dynamical ejection as the origin of the inferred outer substellar enhancement.

However, a spatial difference need not be accompanied by a detectable present-day velocity difference. A relative velocity of only 1 km s$^{-1}$ corresponds to a displacement of approximately 1 pc per Myr. Earlier differences in the dynamical evolution of the populations could therefore contribute to their current spatial distributions.

Moreover, the posterior mass migration discussed in Section~\ref{sec:substellar_mass_migration} can dilute genuine differences between the velocity distributions of the intrinsic populations. The astrometric membership selection can also underrepresent objects with large velocity offsets, including potential dynamically ejected members.

The present measurements consequently neither exclude earlier preferential dynamical redistribution nor constitute an unbiased search for high-velocity brown dwarfs.

\section{Discussion}
\label{sec:discussion}

\subsection{Mass Segregation and the Hydrogen-Burning Limit}
\label{sec:discussion_extended_population}

The peak of the stellar initial mass function and the hydrogen-burning
limit are two fundamentally different physical scales. The former emerges
from the formation and growth of stars, the latter from the physics of
stellar interiors, and there is no a priori reason for fragmentation,
accretion, or dynamical interactions to change abruptly at the
hydrogen-burning limit. If mass segregation reflects these processes, one
might expect it to continue among brown dwarfs.

The coverage of Roman extends the radial investigation of
\citet{Andersen2011} well beyond the central ONC, and complements the
evidence of \citet{Strampelli2024} for mass segregation among subsolar
stars, although the different selections and mass estimates preclude a
direct quantitative combination. Our measurements show that lower inferred
masses are relatively more abundant in the outskirts, particularly toward
the south, and that the size of the enhancement depends on the stars used
for comparison. The latter result is particularly informative, because an
abundance ratio alone cannot distinguish a redistribution of brown dwarfs
from a mass-dependent redistribution of stars.

Two conclusions should not be drawn from this trend. First, its continuity
across the hydrogen-burning limit does not establish that the intrinsic
distribution is also continuous, since posterior mass migration can
transfer a stellar gradient into the inferred substellar population
(Section~\ref{sec:substellar_mass_migration}). For the same reason, an
apparent discontinuity in a photometrically inferred distribution need not
identify a transition between formation mechanisms. Second, even an
unambiguous present-day mass dependence would not imply a spatial variation
of the initial mass function, because dynamical evolution may alter the
distribution after formation.

\subsection{Population Superposition and the Southern Enhancement}
\label{sec:discussion_population_superposition}

The increasing contribution of NGC~1980 toward the south suggests an
alternative origin for the southern enhancement: a changing mixture of
populations with different mass distributions can produce a radial trend
even if none of them varies intrinsically with radius. The membership- and
selection-weighted BD/VLM ratios of the master sample make this possibility
relevant. They are approximately 0.59 and 0.45 for the combined ONC, and
0.84 and 0.56 for NGC~1980, for AGSS2009 and CIFIST, respectively. NGC~1980
is thus relatively richer in inferred brown dwarfs, by factors of
approximately 1.44 and 1.24.

Superposition alone does not readily explain the observations, however. The
enhancement is measured for sources weighted by their ONC membership
probability, and persists under alternative membership prescriptions.
Moreover, the central estimates in the outer south, 1.14 and 0.80, exceed
the average ratios of NGC~1980 itself, so that residual contamination with
the average composition of NGC~1980 could contribute to the trend but would
not reproduce these values. Within the ONC, the ratio also increases from the
central to the extended component, from approximately 0.54 to 0.62 for
AGSS2009 and from 0.42 to 0.46 for CIFIST, in the same direction as the
radial trend.

These ratios refer to optically accessible samples, not to complete
populations. Differences in distance, extinction, and age affect both the
probability that an object of a given mass is observed and the accuracy with
which its mass is recovered.

\subsection{Mass-Dependent Age Distributions}
\label{sec:discussion_population_ages}

The very-low-mass stars of NGC~1980 appear approximately 60\% older than
those of the ONC, whereas the inferred brown dwarf ages differ by only about
7\% (Section~\ref{subsec:population_ages}). A similar tendency is suggested
between the inner and outer southern ONC. If intrinsic, this contrast could reflect different formation
histories for the two mass ranges.

We do not consider this interpretation established. The inferred masses,
ages, and extinctions are correlated, and the temperature sensitivity of the
photometry, the luminosity evolution, unresolved multiplicity, and
observational accessibility all depend on mass. The substellar ages in
particular may be affected by stars migrating across the mass boundary, and
by the preferential selection of younger, intrinsically brighter objects.
The similar substellar ages in the two populations should therefore not be
interpreted as evidence that NGC~1980 continued forming brown dwarfs after
most of its stars.

The contrast nevertheless has two practical consequences. Adopting a single
characteristic age for a young population may obscure mass-dependent effects
in the inference, and mass and age distributions must be interpreted jointly.
Spectroscopy of both populations is needed to determine whether the contrast
is real.

\subsection{Origin and Dynamical Evolution of the Extended Substellar Population}
\label{sec:discussion_dynamical_origin}

The populations superposed on the Roman field differ in distance, mean
proper motion, and velocity dispersion, with NGC~1980 substantially colder
than either ONC component (Section~\ref{sec:populations}). The extended
low-mass population must therefore be considered in the context of an
evolving star-forming complex, rather than solely as the product of the
expansion of an isolated cluster. Formation in different environments,
gravitational relaxation, interactions in young multiple systems, and
evolution of the cluster potential can all modify the spatial distribution
as a function of mass.

Ordinary stellar velocities are sufficient, in principle, to redistribute
objects over these distances. Neglecting gravitational forces, the projected
velocity needed to travel from the cluster center to a distance $R$ is

\begin{equation}
v_{\rm travel}\simeq
2.44
\left(\frac{R}{5\,{\rm pc}}\right)
\left(\frac{t}{2\,{\rm Myr}}\right)^{-1}
\,{\rm km\,s^{-1}},
\label{eq:ballistic_travel_velocity}
\end{equation}

or 1.6--2.4 km s$^{-1}$ to reach 5 pc in 2--3 Myr. This is comparable to the
measured dispersions of the extended ONC, 1.10 and 1.51 km s$^{-1}$ in the
eastward and northward directions. The estimate does not establish a central
origin for the outer population, since the birth locations,
three-dimensional geometry, and time-dependent potential are unknown.

Preferential ejection of brown dwarfs could leave a kinematic signature, but
we find no compelling evidence for one: relative to VLM stars, the inferred brown dwarfs of the southern
outskirts do not show statistically established differences in outward motion,
velocity dispersion, or radial anisotropy, and much of the anisotropy common
to both follows from the intrinsic velocity distribution of the extended ONC
(Table~\ref{tab:template_anisotropy}). The measured tangential kinematics therefore do not require
preferential ejection, but neither do they exclude it. Spatial differences can accumulate without leaving
a detectable present-day velocity contrast, the astrometric selection may
exclude objects with large velocity offsets, and mass migration can dilute
genuine differences.

Testing formation and dynamical models will thus require joint predictions of
spatial, mass, age, and velocity distributions, evaluated through the
observational selection and the physical-parameter inference. Comparing
simulated intrinsic masses directly with photometrically inferred
populations may otherwise obscure or generate apparent signatures of
particular formation mechanisms.

\subsection{Limitations and Future Observational Requirements}
\label{sec:discussion_future}

The master sample represents the optically accessible part of the extended
Roman population. The many Roman sources without adequate Gaia astrometry offer a
route to lower masses and larger extinctions, but interpreting their spatial
structure requires two complementary measurements.

\subsubsection{Spectroscopic characterization across the hydrogen-burning limit}
\label{subsec:future_spectroscopy}

Optical and near-infrared spectroscopy can reduce the degeneracy among
effective temperature, luminosity, extinction, and evolutionary state. TiO,
VO, water, and FeH absorption provide temperature diagnostics, while
gravity-sensitive features, lithium, and accretion signatures help
characterize youth and deviations from photospheric models. Uncertainties in
the evolutionary models and unresolved multiplicity would remain, and
dynamical masses of suitable young binaries would provide independent
benchmarks.

The choice of targets is critical. Selecting only the most probable BDs would
not quantify the stellar probability migrating into the BD interval. Probable
stars, probable BDs, and ambiguous sources should all be sampled across
radius, magnitude, and extinction, so that the mass recovery can be
characterized empirically.

The extent and source density of the survey motivate highly multiplexed
spectroscopy from the red optical through the near-infrared. Intermediate
resolving powers ($R\sim3{,}000$--$5{,}000$) would support photospheric
classification and gravity diagnostics, while higher resolving powers
($R\gtrsim20{,}000$) would additionally provide precise line-of-sight
velocities. Looking further ahead, the Habitable Worlds Observatory (HWO)
would be a natural facility for this work if equipped with visible and
near-infrared multi-object spectroscopy. Its angular resolution and
sensitivity would give access to regions affected by crowding and structured
nebular emission, and allow comparable investigations of young populations
spanning different ages, stellar densities, and metallicities.

\subsubsection{Three-dimensional kinematics and infrared astrometry}
\label{subsec:future_astrometry}

Line-of-sight velocities would improve the separation of the overlapping
Orion populations and constrain three-dimensional motions. The small
differential velocities measured here motivate sub-km s$^{-1}$ precision where
feasible, with multi-epoch spectroscopy to identify binaries and velocity
variability.

Multi-epoch Roman imaging offers the prospect of proper motions below the Gaia
sensitivity limit. At 400 pc, 0.1 mas yr$^{-1}$ corresponds to
0.19 km s$^{-1}$, or a displacement of 0.5 mas over five years. These are
illustrative science requirements, not demonstrated Roman performance.
Infrared astrometry would make membership and kinematic selections less
dependent on optical accessibility, reaching more extinguished and
intrinsically fainter objects, including those that the present Gaia-based
selection may have excluded.

Together, representative multiplexed spectroscopy and infrared astrometry
would address the two uncertainties exposed here: the intrinsic spatial mass
distribution and the dynamical history of the population.

\section{Conclusions}
\label{sec:conclusions}

We develop and apply statistical methods combining Roman commissioning imaging
with Gaia DR4 astrometry and photometry to investigate whether the mass segregation of the ONC extends across the
hydrogen-burning limit, using 811 optically accessible sources beyond 1.5 pc from
the Trapezium. Brackets indicate central 95\% source-bootstrap intervals, and
paired values refer to the AGSS2009 and CIFIST atmosphere models. Our main results
are:

\begin{enumerate}
\item The abundance of brown dwarfs ($0.03$--$0.08\,M_\odot$) relative to VLM stars
($0.08$--$0.20\,M_\odot$) increases between 1.5--3 pc and beyond 5 pc, by factors of
1.65 [1.20, 2.27] and 1.55 [1.12, 2.15] for the entire sample. The increase is
largest toward the south, at 2.55 [1.51, 4.36] and 2.04 [1.19, 3.50], although the
difference between north and south is not statistically significant.

\item The enhancement grows when higher-mass stars are included in the comparison,
but does not depend clearly on the brown dwarf mass interval. It may therefore
reflect, at least in part, mass segregation within the stellar population. In a
physical domain almost entirely accessible within our optical magnitude limits, the
outer-to-inner population ratio in the south scales as $M^{-\gamma}$ over
$0.05$--$0.12\,M_\odot$, with exponents of 1.65 [0.46, 2.94] and 1.50 [0.22, 2.86].

\item The trend is relatively insensitive to the alternative membership
prescriptions investigated, despite the overlap with other Orion populations,
notably NGC~1980 toward the south. Assumed radial age variations, empirical restrictions on Gaia
recovery, and possible radial variations in accretion can reduce
its significance, while photometric calibration offsets do so to
a lesser extent. The reduction can be substantial when radial
age variations and restrictions on Gaia recovery are combined.
The positive southern Domain~A mass-dependence exponent
persists for both atmosphere families under the investigated
differential mass perturbations associated with accretion.
Within Domain~A, the estimated differential Gaia astrometric recovery alone
is insufficient to reproduce the observed enhancement.

\item The VLM stars of NGC~1980 have inferred median ages approximately 60\% greater
than those of the ONC, whereas the brown dwarf ages differ by only about 7\%. A
similar contrast is suggested between the inner and outer southern ONC. These
photometric ages do not establish different formation histories for stars and brown
dwarfs.

\item In forward simulations with spatially invariant mass functions, fewer than 2\%
of the realizations per investigated null configuration reach the observed southern enhancement, including those with
larger radial age variations among VLM stars. The mass-dependence exponent is less
discriminating, with up to approximately 12\% reaching the observed value.

\item Continuous mass segregation across the hydrogen-burning limit reproduces
the observed exponents and is consistent with our observations.
Segregation confined to the stars also produces an apparent substellar gradient,
because part of the stellar posterior probability migrates into the brown dwarf
interval. In matched-atmosphere experiments it generally recovers smaller exponents,
but stellar-only segregation cannot be excluded within the uncertainties.

\item The spatial trend is not accompanied by compelling differences in tangential
kinematics. The inferred brown dwarfs of the southern outskirts do not show
statistically established differences from VLM stars in outward motion, velocity
dispersion, or radial anisotropy. Preferential ejection is neither required nor
excluded, since our astrometric selection may miss high-velocity members.
\end{enumerate}

The principal result of this investigation is thus a mass-dependent spatial structure
that extends, in the inferred masses, across the stellar--substellar boundary. Whether
it is intrinsic below the hydrogen-burning limit, and whether it originates during
formation or subsequent dynamical evolution, remain open questions. Answering them
requires spatially representative spectroscopy across the hydrogen-burning limit,
including sources with ambiguous photometric masses, and infrared astrometry beyond
the Gaia sensitivity limit. The large area and source density of the Roman survey
motivate highly multiplexed visible and near-infrared spectroscopy, including
prospective capabilities for the Habitable Worlds Observatory.

\begin{acknowledgments}

The author gratefully acknowledges the Nancy Grace
Roman Space Telescope commissioning team for obtaining
and publicly releasing the observations analyzed in
this investigation.

This work is based in part on observations made with the NASA Nancy
Grace Roman Space Telescope. The data were obtained from the Mikulski
Archive for Space Telescopes at the Space Telescope Science Institute,
which is operated by the Association of Universities for Research in
Astronomy, Inc., under NASA contract NAS5-26555 for Roman. These
observations are associated with the Commissioning Program, PID 1083.

This work made use of services provided by the Roman Research Nexus, a
cloud-based science platform operated by the Space Telescope Science
Institute under NASA contract 80GSFC190054.

This work has made use of data from the European
Space Agency (ESA) mission Gaia
(\url{https://www.cosmos.esa.int/gaia}), processed
by the Gaia Data Processing and Analysis Consortium
(DPAC, \url{https://www.cosmos.esa.int/web/gaia/dpac/consortium}).
Funding for DPAC has been provided by national
institutions, in particular the institutions
participating in the Gaia Multilateral Agreement.

This investigation also makes use of archival
observations obtained with the NASA/ESA Hubble
Space Telescope.

\end{acknowledgments}

\section*{AI Disclosure}
The author made extensive use of OpenAI's ChatGPT
as an AI-assisted research tool throughout this
investigation, including statistical methodology,
numerical implementation, statistical analysis, preparation of figures and electronic
data products, and manuscript drafting and editing.
Anthropic's Claude was also used for manuscript review 
and editorial condensation. The author directed the scientific investigation,
reviewed and tested the computational implementations,
evaluated the results, and retains full responsibility
for the scientific interpretation and the contents
of this publication.


\facilities{Roman, Gaia, HST}

\software{Astropy, NumPy, SciPy, pandas, Matplotlib, ChatGPT (OpenAI), Claude (Anthropic)}

\clearpage
\appendix

\section{Bayesian Mass Inference}
\label{app:bayes}

\subsection{Joint Posterior Distribution}

For each source $i$, we denote the vector of observed magnitudes by $\boldsymbol m_i$ and its measured Gaia parallax by $\varpi_i$. Assuming that the photometric and parallax measurement likelihoods factorize conditional on the physical parameters, the joint posterior distribution is

\begin{equation}
\begin{split}
p(M,t,A_V,d\mid\boldsymbol m_i,\varpi_i)
\propto{}&
\mathcal L_{\mathrm{phot},i}
(\boldsymbol m_i\mid M,t,A_V,d)\\
&\times
\mathcal L_{\varpi,i}(\varpi_i\mid d)
\pi(M,t,A_V,d).
\end{split}
\end{equation}

Here $\pi(M,t,A_V,d)$ denotes the joint prior distribution of the physical parameters. The photometric likelihood is Gaussian in the magnitude residuals, with the covariance matrix specified below,

\[
\mathcal L_{\mathrm{phot},i}
\propto
\exp\left[
-\frac{1}{2}
\boldsymbol\Delta_i^\mathsf{T}
\mathbf C_{m,i}^{-1}
\boldsymbol\Delta_i
\right],
\]

where $\boldsymbol\Delta_i=\boldsymbol m_i-\boldsymbol m_i^{\mathrm{mod}}$.

The Gaia parallax likelihood is

\begin{equation}
{\cal L}_{\varpi,i}(d)\propto
\exp\left[
-\frac{
(\varpi_i-1000/d)^2
}{
2\sigma_{\varpi,i}^{2}
}
\right],
\end{equation}

where $\varpi_i$ and $\sigma_{\varpi,i}$ are the measured parallax and its uncertainty in milliarcseconds, and $d$ is expressed in parsecs.

The initial distance prior is uniform in physical distance between 100 and 2000 pc. Multiplying this broad prior by the parallax likelihood produces the individual Gaia-constrained distance probability distribution. Equivalently, this distribution may be used as a distance prior for the photometric inference, provided that the Gaia parallax likelihood is not included a second time.

Within the adopted mass, age, extinction, and distance ranges, and restricting the inference to valid evolutionary and atmosphere model combinations, the prior density is proportional to $M^{-1}t^{-1}$. Integration over distance gives the joint mass--age--extinction posterior,

\[
p_i(M,t,A_V)=
\int p(M,t,A_V,d\mid
\boldsymbol m_i,\varpi_i)\,dd.
\]

The individual mass probability density is then obtained by marginalizing over age and extinction,

\[
p_i(M)=\iint p_i(M,t,A_V)\,dt\,dA_V,
\]

with normalization $\int p_i(M)\,dM=1$. The numerical implementation of these operations is described in the following subsections.

\subsection{Synthetic photometry and likelihood}
For photon-counting response $T_b(\lambda)$, extinction is applied to the model surface spectrum before computing

\begin{equation}
\langle f_\nu\rangle_b=\frac{\int f_\lambda T_b\lambda\,d\lambda}{c\int T_b\lambda^{-1}\,d\lambda}.
\end{equation}

The absolute AB magnitude is $M_b=-2.5\log_{10}[\langle f_{\nu,\rm surf}\rangle_b(R_\star/10\,{\rm pc})^2/(3631\,{\rm Jy})]$ and $m_b^{\rm mod}=M_b+5\log_{10}(d/10\,{\rm pc})$. For band order F062, F106, F158, F213, $G$, $G_{\rm RP}$, the covariance is

\begin{equation}
\mathbf C_{m,i}=\mathrm{diag}[\max(s_{ib},0.15\,{\rm mag})^2]+\sigma_{\rm NIR}^2\boldsymbol v\boldsymbol v^\mathsf{T},
\end{equation}

where $s_{ib}$ is the reported magnitude uncertainty, $\boldsymbol v=(0,1,1,1,0,0)^\mathsf{T}$ and $\sigma_{\rm NIR}=0.35$ mag. The distance-marginalized likelihood is

\begin{equation}
\mathcal L_i(M,t,A_V)\propto\int_{100}^{2000}\exp\left[-\frac{1}{2}\boldsymbol\Delta_i^\mathsf{T}\mathbf C_{m,i}^{-1}\boldsymbol\Delta_i-\frac{(\varpi_i-1000/d)^2}{2\sigma_{\varpi,i}^2}\right]dd,
\end{equation}

with $\boldsymbol\Delta_i=\boldsymbol m_i-\boldsymbol m_i^{\rm mod}$, distance in pc and parallax in mas. This adopts a uniform physical distance prior. The integration uses quadrature in true parallax $q=1000/d$ with Jacobian $1000/q^2$; the implementation separates the distance modulus and photometric shape terms for efficiency. Likelihood normalizations constant for a source and covariance prescription are omitted.

\subsection{Model grid and priors}
The reference prior is proportional to $M^{-1}t^{-1}$ over the mass, age and extinction ranges in Section~\ref{sec:mass}. For valid grid cells indexed by $(j,k,l)$, the prior weight is $\omega_{jkl}\propto\Delta\log M_j\,\Delta\log t_k\,\Delta A_{V,l}$, zero otherwise. The normalized posterior is

\begin{equation}
\Pi_{i,jkl}=\frac{\mathcal L_{i,jkl}\omega_{jkl}}{\sum_{j'k'l'}\mathcal L_{i,j'k'l'}\omega_{j'k'l'}}.
\end{equation}

Mass and joint mass--age posteriors are obtained by summation, accounting for fractional cells at integration boundaries.

\subsection{Population-weighted estimator}
The product $P_{ik}P_{i,\cal M}$ approximates the joint membership and mass probability but shares Gaia parallax information. An alternative formulation (Appendix~\ref{app:population_sensitivity}) conditions the mass inference separately on each ONC component. For population mean $\boldsymbol\mu_k$, covariance $\boldsymbol\Sigma_k$, measurement $\boldsymbol a_i$ and covariance $\mathbf C_i$, the conditional true astrometric distribution is Gaussian with

\begin{align}
\mathbf K_{ik}&=\boldsymbol\Sigma_k(\boldsymbol\Sigma_k+\mathbf C_i)^{-1},\\
\boldsymbol m_{ik}&=\boldsymbol\mu_k+\mathbf K_{ik}(\boldsymbol a_i-\boldsymbol\mu_k),\\
\mathbf V_{ik}&=(\mathbf I-\mathbf K_{ik})\boldsymbol\Sigma_k(\mathbf I-\mathbf K_{ik})^\mathsf T+\mathbf K_{ik}\mathbf C_i\mathbf K_{ik}^\mathsf T.
\end{align}

The position-dependent mean is evaluated at the source. Its conditional true-parallax marginal replaces the distance prior and measured-parallax likelihood in photometric inference, with no second parallax likelihood or distance Jacobian. The resulting probabilities enter Equation~(\ref{eq:population_conditional_abundance}); membership probabilities remain fixed. This is not a fully joint population inference.

\subsection{Transformation to the Hertzsprung--Russell Diagram}
\label{app:hr_posterior_transformation}

Within the adopted evolutionary models, effective temperature and bolometric luminosity depend only on mass and age. The corresponding joint temperature--luminosity posterior can therefore be constructed directly from the joint mass--age posterior. Let

\begin{equation}
Q_{i,jk}=\sum_l\Pi_{i,jkl}
\end{equation}

denote the joint mass--age posterior probability of source $i$ in evolutionary grid cell $(j,k)$, after marginalizing over extinction. The posterior mean effective temperature and bolometric luminosity are

\begin{align}
\langle T_{\rm eff}\rangle_i
&=\sum_{jk}Q_{i,jk}T_{{\rm eff},jk},\\
\langle L\rangle_i
&=\sum_{jk}Q_{i,jk}L_{jk}.
\end{align}

Individual sources in Figure~\ref{fig:evolutionary_models} are represented by $\langle T_{\rm eff}\rangle_i$ and $\log_{10}(\langle L\rangle_i/L_\odot)$, the latter being the logarithm of the posterior mean luminosity, not the posterior mean logarithmic luminosity.

For the complete joint HR posterior, define an indicator $B_{ab,jk}$ equal to unity if evolutionary state $(j,k)$ falls within temperature--luminosity bin $(a,b)$ and zero otherwise. The probability assigned to that bin is

\begin{align}
H_{i,ab}
&=\sum_{jkl}B_{ab,jk}\Pi_{i,jkl}\\
&=\sum_{jk}B_{ab,jk}Q_{i,jk}.
\label{eq:hr_posterior_transform}
\end{align}

The second equality follows because HR bin assignment is independent of extinction. We adopt temperature bins of width 10 K spanning 2100--4700 K and logarithmic luminosity bins of width 0.01 dex spanning $-4$ to $1.5$. The reference prior supports 4461 mass--age cells, corresponding to 446100 mass--age--extinction states and 4062 occupied HR bins.

The numerical equivalence of the two expressions in Equation~\ref{eq:hr_posterior_transform} was verified using the original 738-source subset of the master sample and both atmosphere families, with a maximum total variation distance of $9.61\times10^{-9}$. The HR posteriors can therefore be constructed directly from the physical-parameter posteriors without repeating the photometric inference.

The population HR diagrams in Figure~\ref{fig:population_hrd} combine individual posteriors according to Equation~\ref{eq:population_hrd}. For display, the combined distributions are smoothed with a Gaussian kernel of standard deviations 20 K and 0.02 dex and renormalized to unit integrated probability. This graphical operation does not enter the physical-parameter inference or population age comparisons.

\subsection{Population Age Distributions within Specified Mass Intervals}
\label{app:restricted_age_posteriors}

To construct an age distribution within mass interval $\mathcal{M}=[M_{\rm lo},M_{\rm hi}]$, let $f_{j,\mathcal{M}}$ denote the fractional overlap of mass cell $j$ with this interval, evaluated in logarithmic mass:

\begin{equation}
f_{j,\mathcal{M}}=
\frac{
\max\left[
0,\,
\min(\ln M_{j+1},\ln M_{\rm hi})
-\max(\ln M_j,\ln M_{\rm lo})
\right]
}{
\ln M_{j+1}-\ln M_j
}.
\end{equation}

The contribution of source $i$ to age cell $k$ within this mass interval is

\begin{equation}
A_{i,k}^{(\mathcal{M})}
=
\sum_j f_{j,\mathcal{M}}Q_{i,jk}.
\end{equation}

Summing over age cells gives the probability that source $i$ belongs to the specified mass interval. We retain this normalization so that each source contributes according to its probability of belonging to that interval.

For population $c$ and spatial region $\mathcal{R}$, the normalized age distribution is

\begin{equation}
\mathcal{A}_{c,k}^{(\mathcal{M},\mathcal{R})}
=
\frac{
\displaystyle\sum_{i\in\mathcal{R}}
w_{ic}A_{i,k}^{(\mathcal{M})}
}{
\displaystyle\sum_{i\in\mathcal{R}}
w_{ic}\sum_{k'}A_{i,k'}^{(\mathcal{M})}
}.
\label{eq:restricted_population_age}
\end{equation}

The reference weights for the mass-restricted age comparisons are

\begin{equation}
w_{ic}=\frac{P_{ic}}{S_{2,i}}.
\end{equation}

For the unrestricted descriptive population age distributions accompanying the HR diagrams, we instead adopt $w_{ic}=P_{ic}$.

The age quantiles are evaluated from the cumulative probability distribution, with interpolation in logarithmic age within the cell containing the required quantile.

For an age cell with boundaries $t_k$ and $t_{k+1}$, the mean age under a logarithmically uniform distribution is

\begin{equation}
\overline{t}_k=
\frac{t_{k+1}-t_k}
{\ln(t_{k+1}/t_k)}.
\end{equation}

The mean logarithmic age is

\begin{equation}
\overline{\log_{10}t}_k=
\frac{\log_{10}t_k+\log_{10}t_{k+1}}{2}.
\end{equation}

These cell means enter the arithmetic and geometric mean ages of the stacked distributions. Probabilities above or below a specified age boundary are evaluated using fractional cell contributions in logarithmic age.

The resulting distributions describe inferred population ages conditional on the adopted source posteriors, membership model, and observational selection. They are not hierarchical posteriors of the intrinsic star formation history.

\subsection{Paired Source-Bootstrap Age Comparisons}
\label{app:age_bootstrap}

The finite-sample variability of the age comparisons in Section~\ref{subsec:population_ages} is estimated from 10,000 bootstrap realizations of the master sample. The resampling unit is the individual source. Each realization draws 811 sources with replacement, or equivalently draws their multiplicities from

\begin{equation}
(n_1^{(b)},\ldots,n_N^{(b)})
\sim
\operatorname{Multinomial}
\left(N;\frac{1}{N},\ldots,\frac{1}{N}\right),
\end{equation}

where $N=811$. Resampling is global, without stratification by spatial region, population, or inferred mass. Source identifiers are sorted before generating realizations using the NumPy default random number generator with seed 20261213.

The bootstrap age distribution is obtained by introducing the source multiplicities into Equation~\ref{eq:restricted_population_age}:

\begin{equation}
\mathcal{A}_{c,k}^{(b,\mathcal{M},\mathcal{R})}
=
\frac{
\displaystyle
\sum_{i\in\mathcal{R}}
n_i^{(b)}w_{ic}A_{i,k}^{(\mathcal{M})}
}{
\displaystyle
\sum_{i\in\mathcal{R}}
n_i^{(b)}w_{ic}
\sum_{k'}A_{i,k'}^{(\mathcal{M})}
}.
\label{eq:bootstrap_population_age}
\end{equation}

The individual mass--age posteriors, membership probabilities, and photometric selection weights remain fixed. The same source multiplicities are used for all population, mass, spatial, and atmosphere comparisons.

For each realization, we obtain the median of each age distribution by interpolation of its cumulative probability in logarithmic age. For example, the age contrast between NGC~1980 and the ONC in mass interval $\mathcal{M}$ is

\begin{equation}
C_{\mathcal{M}}^{(b)}
=
\frac{
t_{50,\mathrm{NGC1980},\mathcal{M}}^{(b)}
}{
t_{50,\mathrm{ONC},\mathcal{M}}^{(b)}
}.
\end{equation}

To determine whether this population age contrast depends on mass, we calculate the double ratio

\begin{equation}
C_{\mathrm{mass}}^{(b)}
=
\frac{
C_{\mathrm{VLM}}^{(b)}
}{
C_{\mathrm{BD}}^{(b)}
},
\label{eq:bootstrap_population_age_contrast}
\end{equation}

where the BD and VLM stellar intervals are $0.03$--$0.08\,M_\odot$ and $0.08$--$0.20\,M_\odot$, respectively. The same procedure compares the inner ($1.5\leq R<3$ pc) and outer ($R\geq5$ pc) southern ONC populations, including the double ratio quantifying the mass dependence of their radial age contrast.

Reference estimates assign unit multiplicity to every source. The reported 95\% intervals are the empirical 2.5th and 97.5th percentiles of the ratios or double ratios evaluated within each realization. This paired procedure preserves the statistical dependence between the compared populations.

The intervals describe finite-source sampling variability conditional on the adopted inference, membership, selection models, and observational sample. The bootstrap does not refit these models or repeat the individual Bayesian inference, and therefore does not incorporate their systematic uncertainties. The comparison between AGSS2009 and CIFIST provides a separate assessment of sensitivity to the adopted atmosphere family.

\clearpage
\section{Electronic Catalogs}
\label{app:catalog}

The electronic catalogs, posterior distributions, supplementary
numerical results, data documentation, and abundance reproduction
script accompanying this investigation are available through
Zenodo at \url{https://doi.org/10.5281/zenodo.25503582}.

The electronic products accompanying this investigation comprise four source catalogs and supplementary joint mass--age posterior distributions, summarized in Table~\ref{tab:electronic_products}.

\begin{deluxetable*}{lrl}
\tablecaption{
Electronic data products
\label{tab:electronic_products}
}
\tablehead{
\colhead{Product} &
\colhead{Entries} &
\colhead{Format}
}
\startdata
Roman photometric census
& 1,106,825 & Parquet \\
Roman--Gaia association catalog
& 26,680 & Parquet \\
Regional Gaia population catalog
& 80,707 & Parquet \\
Primary Roman--Gaia science catalog
& 811 & Parquet \\
Joint mass--age posterior archive
& 1,622 & NPZ \\
\enddata
\tablecomments{
The regional Gaia catalog contains membership
probabilities for 42,699 sources.
The posterior archive contains separate distributions
for the AGSS2009 and CIFIST atmosphere families.
}
\end{deluxetable*}

\subsection{Roman Photometric Census}

The consolidated Roman photometric census contains 1,106,825 sources with at least one accepted photometric measurement.

Each source is assigned a unique identifier within the consolidated catalog. The catalog provides celestial coordinates, representative AB magnitudes and their reported uncertainties in the five Roman passbands, measurement identifiers, photometric quality indicators, and information concerning source morphology and positional association ambiguities.

The photometric selection and source consolidation procedures are described in Section~\ref{sec:observations}. The census is not a membership catalog and should not be interpreted as a complete census of the Orion stellar population.

\subsection{Roman--Gaia Associations and Astrometric Populations}

The Roman--Gaia association catalog contains 26,680 reciprocal nearest-neighbor associations within $0\farcs50$. It provides Roman and Gaia DR4 source identifiers, positional separations, information concerning competing associations, Gaia astrometric measurements, propagated positions at the Roman observing epoch, and association quality indicators. The more restrictive association criteria adopted for the science analysis are described in Section~\ref{sec:observations}.

The regional Gaia population catalog contains 80,707 sources and includes parallaxes, proper motions, associated covariance elements, astrometric quality indicators, and population membership probabilities where available.

Membership probabilities are provided for the 42,699 sources satisfying the adopted population fitting criteria. For the remaining sources, these probabilities are undefined rather than set to zero. These probabilities are conditional on the adopted astrometric population model.

\subsection{Primary Roman--Gaia Science Catalog}

The science catalog (Science811) contains the 811 sources used throughout the spatial, evolutionary, and kinematic analyses.

The catalog combines Roman and Gaia photometry, astrometry, observational quality indicators, projected spatial coordinates, population membership probabilities, and inference selection probabilities $S_1$ and $S_2$.

Physical parameter estimates are provided separately for the AGSS2009 and CIFIST atmosphere families, adopting the reference priors $0\leq A_V\leq10$ mag and $0.5\leq t\leq10$ Myr.

The atmosphere-dependent columns include the 16th, 50th, and 84th percentiles of the marginalized mass distribution, posterior median age and extinction, posterior mean effective temperature and logarithmic surface gravity, and integrated posterior probabilities for the adopted stellar and substellar mass intervals.

The catalog also provides the effective population weights used in the abundance analysis. For example, the brown dwarf contribution of source $i$ is

\begin{equation}
w_{i,\rm BD}=
\frac{P_{i,\rm ONC}^{\rm combined}
P_{i,\rm BD}}{S_{2,i}},
\end{equation}

where $P_{i,\rm ONC}^{\rm combined}$ is the sum of the central and extended ONC membership probabilities.

These quantities are intended for probabilistic population analysis rather than definitive classification of individual sources.

\subsection{Joint Mass--Age Posterior Distributions}

The supplementary posterior archive contains 1,622 joint mass--age probability distributions, corresponding to the 811 sources of the master sample evaluated with both atmosphere families.

Each distribution is identified by its source identifier and atmosphere family, allowing it to be associated with the corresponding entries in the primary science catalog.

The archive contains the arrays \texttt{SourceID}, \texttt{Atmosphere}, \texttt{mass\_edges}, \texttt{age\_edges}, and \texttt{probability}.

The probability array has dimensions $1622\times103\times67$, with the second and third indices corresponding to mass and age, respectively.

The mass grid boundaries extend from 0.01 to $1.4\,M_\odot$ and are expressed in solar masses. The age grid boundaries extend from 0.5 to 40 Myr and are expressed in Myr. The latter describes the numerical model grid rather than the age support of the reference inference, which adopts an age prior of 0.5--10 Myr.

The stored values represent integrated posterior cell probabilities, marginalized over extinction and distance, rather than probability densities or independent posterior samples. Each source and atmosphere distribution is normalized independently.

These distributions preserve the joint dependence of mass and age, allowing population age distributions to be evaluated within specified mass intervals. Alternative age priors can be applied by reweighting the posterior probabilities within the support of the reference prior. Such reweighting cannot recover probability outside the original physical parameter support or account for changes in the photometric likelihood.

Because extinction and distance have been marginalized, this archive alone is not sufficient to reproduce experiments requiring joint restrictions in mass, age, and extinction.

The electronic release includes machine-readable column definitions, catalog conventions, data-product provenance, and an example program reproducing the principal abundance enhancement measurements.

\section{Supplementary Population Analysis and Forward-Modeling Experiments}
\label{app:population_sensitivity}

This appendix documents the methods and supplementary numerical results
underlying Section~\ref{sec:distribution}, following the sequence of
the main analysis: statistical estimators and comparison mass intervals,
physical domains, membership, observational recovery, mass inference,
and forward modeling. Unless explicitly stated otherwise, the
observational comparisons use the 811-source master sample.

\subsection{Statistical framework for the radial analysis}
\label{app:section7_statistical_framework}

The effective population counts and radial statistics are defined in
Section~\ref{subsec:population_estimator} and
Section~\ref{subsec:differential_mass_dependence}. For restricted
comparisons we substitute $N_\Omega({\cal M})$ for $N({\cal M})$ in the
outer-to-inner ratios. The joint probability is integrated over
the mass interval intersected with $\Omega_M$, the age interval
$\Omega_t$, and the extinction interval $\Omega_{A_V}$, without
renormalizing the posterior. Fractional integration of the posterior
grid cells is described in
Appendix~\ref{app:restricted_accessibility_posteriors}.

The exponent $\gamma$ is obtained by fitting a straight line to
the logarithm of $D_j$ as a function of the logarithm of the
geometric mass-bin center, with equal weights for all bins.
The common multiplicative normalization affects the intercept
but not the exponent. Restricted and unrestricted exponents
can therefore be compared directly when the same mass bins
are used. Because the same sources contribute to multiple
mass intervals and the ratios share the reference normalization,
the measurements are correlated.

To investigate how these quantities fluctuate when the statistical
representation of individual sources changes, we generate
10,000 bootstrap realizations of the sample.
In each realization, we randomly draw sources from the
master sample with replacement until the original sample
size is reached.
We retain the mass posteriors, membership probabilities,
and photometric selection weights previously determined
for each source, and recalculate the population counts
and the statistical quantities derived from them.
Thus, only the number of times each source contributes
to the population estimates varies between realizations.
When comparing alternative treatments of the same data,
we use the same bootstrap realizations to account for
the statistical correlations between the results.

Except where explicitly stated otherwise, brackets denote the central 95\%
intervals of the resulting bootstrap distributions.
These intervals quantify the sampling uncertainties
conditional on the adopted models, rather than the full
systematic uncertainties.

The bootstrap intervals reported in the different tables refer to
their respective sensitivity experiments. Small differences between
interval endpoints for the same reference central estimate are retained
as reported in the original experiments. Comparisons of alternative
treatments use paired realizations within each experiment.

\subsubsection{Population-conditional abundance estimation}
\label{app:historical_population_sensitivity}

The Bayesian formulation in Appendix~\ref{app:bayes} allows the physical-parameter inference to be conditioned on individual astrometric populations. In this case, the effective population in mass interval ${\cal M}$ is obtained by integrating the population-conditional mass posteriors and weighting their contributions by the corresponding membership probabilities:

\begin{equation}
N({\cal M}) =
\sum_i \frac{1}{S_{2,i}}
\sum_{k\in{\rm ONC}}
P_{ik}
\int_{\cal M}p_i(M\mid k)\,dM.
\label{eq:population_conditional_abundance}
\end{equation}

This expression permits population-specific distance distributions and age priors to enter the mass inference. If the age priors are estimated from the same photometry, however, the procedure does not constitute an independent joint determination of population ages and masses. We present this expression as an alternative formulation, not as a separate population-conditional inference experiment. The abundance measurements and sensitivity comparisons presented here use the reference mass posteriors or the explicitly described modifications of those posteriors.

\subsection{Radial abundance ratios and comparison mass intervals}
\label{app:section7_mass_comparisons}

\begin{deluxetable*}{llccc}
\tablecaption{
Posterior-weighted substellar abundance ratios for the master sample
\label{tab:radial_substellar_abundance}
}
\tablehead{
\colhead{Atmosphere} &
\colhead{Region} &
\colhead{$1.5\leq R<3$ pc} &
\colhead{$3\leq R<5$ pc} &
\colhead{$R\geq5$ pc}
}
\startdata
AGSS2009 & All
& $0.496_{-0.100}^{+0.120}$
& $0.559_{-0.100}^{+0.115}$
& $0.818_{-0.172}^{+0.218}$ \\
 & North
& $0.533_{-0.182}^{+0.273}$
& $0.434_{-0.118}^{+0.137}$
& $0.716_{-0.224}^{+0.298}$ \\
 & South
& $0.447_{-0.146}^{+0.200}$
& $0.707_{-0.203}^{+0.285}$
& $1.141_{-0.353}^{+0.519}$ \\
\hline
CIFIST & All
& $0.388_{-0.080}^{+0.097}$
& $0.426_{-0.080}^{+0.090}$
& $0.601_{-0.127}^{+0.155}$ \\
 & North
& $0.414_{-0.146}^{+0.214}$
& $0.351_{-0.098}^{+0.115}$
& $0.529_{-0.165}^{+0.211}$ \\
 & South
& $0.394_{-0.131}^{+0.181}$
& $0.493_{-0.149}^{+0.205}$
& $0.801_{-0.255}^{+0.351}$ \\
\enddata
\tablecomments{
The abundance statistic is defined by
Equation~(\ref{eq:substellar_abundance}).
Uncertainties correspond to the central 95\% bootstrap intervals
and do not include the full range of systematic uncertainties.
}
\end{deluxetable*}

\begin{deluxetable*}{lcc}
\tablecaption{
Southern radial abundance enhancement for
alternative stellar comparison mass intervals
\label{tab:comparison_mass}
}
\tablehead{
\colhead{Stellar mass interval ($M_\odot$)} &
\colhead{AGSS2009} &
\colhead{CIFIST}
}
\startdata
$0.08$--$0.10$ & 1.66 [1.12, 2.50] & 1.51 [1.02, 2.23] \\
$0.08$--$0.12$ & 1.94 [1.27, 3.05] & 1.65 [1.08, 2.54] \\
$0.08$--$0.15$ & 2.41 [1.51, 3.91] & 1.92 [1.20, 3.10] \\
$0.08$--$0.20$ & 2.59 [1.60, 4.30] & 2.07 [1.26, 3.45] \\
$0.08$--$1.00$ & 3.23 [1.98, 5.41] & 2.74 [1.64, 4.67] \\
\hline
$0.12$--$0.20$ & 3.69 [1.96, 7.25] & 2.52 [1.36, 4.81] \\
$0.20$--$0.50$ & 7.61 [3.45, 18.12] & 6.30 [3.01, 13.97] \\
\enddata
\tablecomments{
The brown dwarf mass interval is fixed at
$0.05$--$0.08\,M_\odot$.
The upper block corresponds to progressively extending
the stellar comparison interval from the hydrogen-burning
limit, while the lower block isolates higher-mass stellar
populations.
All measurements use the master sample, combined ONC
membership probabilities, and inverse six-band
selection probabilities.
The inner and outer regions correspond to
$1.5\leq R<3$ pc and $R\geq5$ pc, respectively.
Brackets give central 95\% source-bootstrap intervals.
The measurements are correlated because they use the
same sources and, in several cases, overlapping mass
intervals.
The higher-mass stellar comparisons are particularly
affected by the bright Gaia magnitude boundary.
}
\end{deluxetable*}

\begin{deluxetable*}{lcc}
\tablecaption{
Southern radial abundance enhancement for
alternative brown dwarf mass intervals
\label{tab:comparison_bd_mass}
}
\tablehead{
\colhead{Brown dwarf mass interval ($M_\odot$)} &
\colhead{AGSS2009} &
\colhead{CIFIST}
}
\startdata
$0.03$--$0.08$ & 2.55 [1.52, 4.39] & 2.04 [1.20, 3.51] \\
\hline
$0.03$--$0.05$ & 2.48 [1.18, 5.49] & 1.98 [0.95, 4.38] \\
$0.05$--$0.08$ & 2.59 [1.60, 4.31] & 2.07 [1.27, 3.46] \\
\enddata
\tablecomments{
The stellar comparison interval is fixed at
$0.08$--$0.20\,M_\odot$.
Brackets give central 95\% intervals from 10,000
source-bootstrap realizations within the inner
and outer southern regions.
}
\end{deluxetable*}

\begin{deluxetable*}{lcc}
\tablecaption{
Descriptive Spatial Mass-Dependence Exponents
within Domain A
\label{tab:spatial_mass_exponent}
}
\tablehead{
\colhead{Region} &
\colhead{AGSS2009} &
\colhead{CIFIST} \\
\colhead{} &
\colhead{$\gamma$} &
\colhead{$\gamma$}
}
\startdata
All & 0.850 [0.078, 1.650] & 0.831 [$-0.012$, 1.689] \\
North & 0.545 [$-0.734$, 1.809] & 0.454 [$-0.945$, 1.827] \\
South & 1.654 [0.458, 2.944] & 1.500 [0.216, 2.863] \\
\enddata
\tablecomments{
All measurements use the master sample.
The exponents describe the posterior-inferred
spatial dependence across
$0.05$--$0.12\,M_\odot$.
Brackets denote central 95\% source-bootstrap
intervals conditional on the adopted mass
inference and population models.
Positive exponents indicate a larger relative
outer population contribution toward lower
inferred masses.
}
\end{deluxetable*}

The southern-to-northern enhancement ratios are
1.90 [0.89, 4.15] and 1.59 [0.74, 3.55] for AGSS2009 and CIFIST.
The ratio of the two narrower substellar enhancement factors
is 0.96 in both cases, with paired bootstrap intervals of
[0.54, 1.77] and [0.55, 1.71], respectively.
The paired bootstrap intervals of the differences between the
restricted and unrestricted southern exponents, and between
northern and southern exponents, include zero in both cases.

\subsubsection{Differential population ratios}

The unrestricted comparison covers $0.03$--$0.50\,M_\odot$ and
uses the reference mass interval $0.08$--$0.20\,M_\odot$.
The Domain A comparison covers four consecutive mass intervals
from 0.05 to $0.12\,M_\odot$ and uses the reference interval
$0.08$--$0.12\,M_\odot$. In the unrestricted southern comparison,
the $0.08$--$0.10\,M_\odot$ ratios are 1.559 [1.122, 2.159]
and 1.368 [0.972, 1.946] for AGSS2009 and CIFIST, respectively.
All three intervals between 0.04 and $0.08\,M_\odot$ have
bootstrap intervals above unity under both atmosphere prescriptions.
Figure~\ref{fig:mass_dependent_spatial_structure} presents the
differential measurements; Table~\ref{tab:differential_mass_ratio}
lists the southern Domain A values. Different reference intervals
change the normalization, not the fitted exponent. Higher mass
measurements are affected by the bright Gaia boundary.

\begin{deluxetable*}{lcc}
\tablecaption{
Differential Mass Dependence in the Southern
Population within Domain A
\label{tab:differential_mass_ratio}
}
\tablehead{
\colhead{Mass interval} &
\colhead{AGSS2009} &
\colhead{CIFIST} \\
\colhead{($M_\odot$)} &
\colhead{$D_j$} &
\colhead{$D_j$}
}
\startdata
0.05--0.06 & 2.583 [1.176, 5.876] & 2.481 [1.072, 5.985] \\
0.06--0.08 & 1.768 [1.039, 3.133] & 1.652 [0.918, 3.080] \\
0.08--0.10 & 1.188 [0.969, 1.456] & 1.114 [0.886, 1.381] \\
0.10--0.12 & 0.812 [0.632, 1.037] & 0.883 [0.692, 1.137] \\
\enddata
\tablecomments{
All measurements use the master sample.
Outer-to-inner effective population ratios
normalized to the corresponding ratio for
the $0.08$--$0.12\,M_\odot$ reference interval.
Brackets denote central 95\% source-bootstrap
intervals.
The four estimates are correlated through
their common normalization and the individual
mass posterior distributions.
}
\end{deluxetable*}

\subsection{Model-based accessibility and physical domain comparisons}
\label{app:section7_domains}

The model magnitude requirements are evaluated at 380, 400,
and 420 pc under both atmosphere prescriptions. The four
predefined domains in Table~\ref{tab:physical_domains} are
chosen from these magnitude-accessibility calculations, not
from the measured enhancement. Domain A covers a comparatively
broad range of ages and extinctions; Domains B and C are
more restrictive alternatives with the same mass range.
Domain D represents older objects (3--5 Myr), with a wider
accessible stellar mass range. For all four domains, the
population comparison retains the same BD and VLM mass
intervals ($0.05$--$0.08\,M_\odot$ and $0.08$--$0.12\,M_\odot$).
The fractions in the table are properties of the diagnostic
model grid, not estimates of catalog completeness.

\begin{deluxetable*}{lccccc}
\tablecaption{
Physical Domains Satisfying the Optical Magnitude Requirements
\label{tab:physical_domains}
}
\tablehead{
\colhead{Domain} &
\colhead{Mass} &
\colhead{Age} &
\colhead{$A_V$} &
\colhead{BD fraction} &
\colhead{Stellar fraction} \\
\colhead{} &
\colhead{($M_\odot$)} &
\colhead{(Myr)} &
\colhead{(mag)} &
\colhead{(\%)} &
\colhead{(\%)}
}
\startdata
A & 0.05--0.12 & 1--3   & 0--2   & 100 & 99.47 \\
B & 0.05--0.12 & 1--3   & 1--2   & 100 & 100 \\
C & 0.05--0.12 & 1.5--3 & 0.5--2 & 100 & 100 \\
D & 0.05--0.20 & 3--5   & 1--2   & 100 & 100 \\
\enddata
\tablecomments{
The fractions refer to the sampled model grid points
satisfying $17<G_{\rm AB}\leq21$ simultaneously
for both atmosphere prescriptions and distances of
380, 400, and 420 pc.
The stellar fractions are evaluated over the full
stellar mass range of each domain.
These fractions do not represent observational
completeness estimates.
}
\end{deluxetable*}

For reference, we first calculate the radial abundance
enhancement by integrating the individual posteriors
over the adopted stellar and substellar mass intervals
and the full ranges of age and extinction.
Keeping the same mass intervals, we then repeat the
calculation using narrower integration ranges, first
in age alone, then in extinction alone, and finally
in both age and extinction according to the definitions
of Domains A--D.
In this way, we can investigate separately and jointly
the influence of the adopted age and extinction ranges
on the inferred radial abundance enhancement.

\begin{deluxetable*}{lcc}
\tablecaption{
Southern radial abundance enhancement under
alternative physical parameter restrictions
\label{tab:accessible_enhancements}
}
\tablehead{
\colhead{Posterior restriction} &
\colhead{AGSS2009} &
\colhead{CIFIST}
}
\startdata
Reference & 1.942 [1.267, 3.051] & 1.651 [1.083, 2.540] \\
Age only & 2.196 [1.328, 3.830] & 2.021 [1.149, 3.732] \\
Extinction only & 1.808 [1.138, 2.954] & 1.571 [0.998, 2.491] \\
\hline
Domain A & 2.003 [1.154, 3.652] & 1.893 [1.032, 3.613] \\
Domain B & 3.059 [1.199, 8.047] & 2.942 [1.102, 7.926] \\
Domain C & 2.135 [1.038, 4.412] & 2.280 [1.067, 4.990] \\
Domain D & 0.980 [0.483, 1.975] & 0.946 [0.436, 2.033] \\
\enddata
\tablecomments{
All measurements use the master sample and compare
the mass intervals $0.05$--$0.08\,M_\odot$
and $0.08$--$0.12\,M_\odot$.
The reference calculation imposes no additional
restrictions on age or extinction.
The age-only restriction retains ages of
1--3 Myr, and the extinction-only restriction
retains $A_V=0$--2 mag.
Brackets denote central 95\% source-bootstrap
intervals.
}
\end{deluxetable*}

Averaged over the individual source posteriors, Domain A retains
approximately 18--22\% of the full probability, compared with
2--6\% for Domains B and C. For Domain D, the outer southern
effective population contributions are only approximately 3--4\%
of the unrestricted values. Paired bootstrap comparisons do not
establish significant changes in the enhancement for any of the
four domains relative to the reference using the same mass intervals.

\begin{figure*}[t]
\centering
\includegraphics[width=\textwidth]
{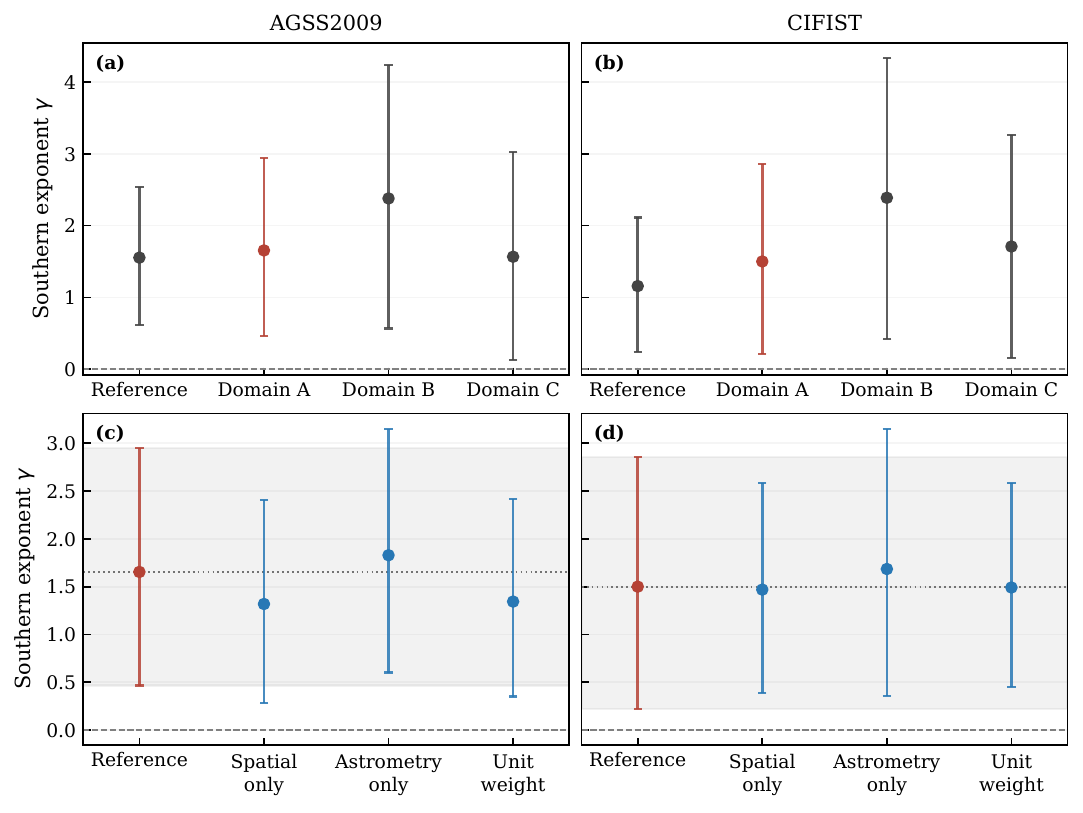}
\caption{
Sensitivity of the southern spatial mass-dependence
exponent in the master sample to the adopted posterior physical domain
(upper panels) and membership weighting scheme
(lower panels), for AGSS2009 and CIFIST.
The upper panels compare the unrestricted reference
inference with the three magnitude-accessible
posterior domains over the common mass interval
$0.05$--$0.12\,M_\odot$.
The lower panels compare the reference, spatial-only,
astrometry-only, and unit membership factors within
Domain A.
Error bars indicate central 95\% source-bootstrap
intervals.
The shaded regions in the lower panels reproduce
the reference bootstrap intervals.
All measurements retain the inverse six-band
photometric selection correction.
}
\label{fig:mass_dependence_sensitivity}
\end{figure*}

The upper panels of Figure~\ref{fig:mass_dependence_sensitivity}
compare the unrestricted and Domain A--C exponents over the same
four mass intervals. All eight central 95\% source-bootstrap
intervals exclude zero. The more restrictive domains yield wider
intervals; their larger point estimates do not establish stronger
intrinsic segregation.

\subsubsection{Extension of Domain A to lower masses}

Lowering the mass boundary from 0.05 to $0.03\,M_\odot$,
while retaining the same age and extinction intervals,
gives a domain within which approximately 98.4\%
of the sampled model grid points satisfy the optical
magnitude requirements.

This extension increases the mean retained posterior
probability from 0.218 to 0.261 for AGSS2009 and from
0.177 to 0.213 for CIFIST.
The corresponding southern abundance enhancements
are 1.81 [1.00, 3.38] and 1.77 [0.94, 3.44],
respectively, with the unrounded bootstrap intervals
including unity in both cases.
The paired comparisons with the unrestricted calculation
over the same mass intervals do not establish a
significant change in the enhancement.

\subsection{Alternative membership weights}
\label{app:section7_membership}
\label{app:membership_prescriptions}

All membership comparisons use Domain A and the same K95-screened
master sample, reference mass posteriors, inverse six-band selection
weights, and astrometric templates. Only the membership term in
Equation~\ref{eq:restricted_population} changes. Denoting the
reference membership probability for component $k$ by $P_{ik}$
and its spatial prior by $\pi_{ik}$, the four prescriptions are:
\begin{enumerate}
\item Reference: the sum of the reference membership probabilities
for the central and extended ONC components.
\item Spatial only: the sum of the corresponding spatial priors.
\item Astrometry only: equal priors for the fourteen population
components, retaining the individual parallax and proper-motion
likelihoods.
\item Unit weight: no additional membership discrimination.
\end{enumerate}

For prescription (3),
we assign equal prior probabilities to all fourteen
population components. For nonzero spatial prior
probabilities $\pi_{ik}$, the normalized astrometric
likelihoods can be recovered from the reference membership
probabilities $P_{ik}$ by dividing out the spatial priors
and renormalizing over all components,

\begin{equation}
\widetilde{\mathcal L}_{ik}
=
\frac{P_{ik}/\pi_{ik}}
{\sum_j P_{ij}/\pi_{ij}}.
\label{eq:relative_astrometric_likelihood}
\end{equation}

The corresponding ONC membership probability is obtained
by summing these quantities over the central and extended
ONC components.
This removes the influence of the spatial population
fractions, but retains the position-dependent mean
astrometry of the extended ONC template.

\begin{deluxetable*}{lcccc}
\tabletypesize{\scriptsize}
\tablecaption{
Southern Domain A Results under Alternative
Membership Weighting Schemes
\label{tab:membership_sensitivity}
}
\tablehead{
& \multicolumn{2}{c}{AGSS2009}
& \multicolumn{2}{c}{CIFIST}\\
\cline{2-3}\cline{4-5}
\colhead{Membership factor}
& \colhead{${\cal E}_{A}$}
& \colhead{$\gamma$}
& \colhead{${\cal E}_{A}$}
& \colhead{$\gamma$}
}
\startdata
Reference & 2.003 [1.151, 3.611] & 1.654 [0.466, 2.947] & 1.893 [1.032, 3.622] & 1.500 [0.217, 2.857] \\
Spatial only & 1.774 [1.075, 3.011] & 1.319 [0.283, 2.411] & 1.940 [1.132, 3.377] & 1.469 [0.388, 2.587] \\
Astrometry only & 2.186 [1.268, 3.891] & 1.829 [0.602, 3.148] & 2.015 [1.082, 3.939] & 1.685 [0.361, 3.153] \\
Unit & 1.815 [1.118, 3.021] & 1.344 [0.351, 2.417] & 1.990 [1.181, 3.436] & 1.491 [0.455, 2.580] \\
\enddata
\tablecomments{
All measurements use the master sample.
${\cal E}_{A}$ compares the
$0.05$--$0.08\,M_\odot$ and
$0.08$--$0.12\,M_\odot$ mass intervals
within Domain A.
The descriptive exponent $\gamma$
characterizes the spatial mass dependence
over the four mass intervals in this domain.
Brackets denote central 95\% source-bootstrap
intervals from the membership-sensitivity
experiment.
All comparisons retain the inverse six-band
photometric selection correction.
Unit membership weighting does not remove
the initial kinematic screening.
The alternative membership factors
are diagnostic weights rather than
independent population solutions.
}
\end{deluxetable*}

The paired comparisons with the reference membership prescription
do not establish significant changes in the enhancement or exponent.
The lower panels of Figure~\ref{fig:mass_dependence_sensitivity}
show the corresponding exponents. These experiments retain the
position-dependent astrometric templates and do not test the
validity of the underlying population model.

\subsubsection{Sensitivity to the kinematic compatibility threshold}
\label{app:kinematic_threshold_sensitivity}

Relaxing K95 to K99 while retaining all other observational
requirements increases the optical parent from 993 to 1072
sources, and the sample satisfying the six-band requirements
from 813 to 882. The minimum $S_1$ and $S_2$ requirements
exclude the same two sources, giving 811 and 880 sources,
respectively. The 69 additional objects comprise 14, 28,
and 27 in the inner, intermediate, and outer radial intervals.
Their summed reference ONC membership probability is 22.25.
The original inference procedure with $0\leq A_V\leq10$ mag is applied to these
additional sources, and the selection probabilities are evaluated
both with the original K95 selection model and with a refit
to the K99 parent. The original K95 selection probabilities
are reproduced exactly before the expansion.

For the refitted K99 selection model, the full-sample standard
enhancements are 1.617 [1.177, 2.221] and 1.521 [1.095, 2.096]
for AGSS2009 and CIFIST, respectively; the corresponding
southern enhancements are 2.284 [1.372, 3.831] and
1.843 [1.097, 3.112]. The southern Domain A enhancements
are 1.829 [1.042, 3.231] and 1.781 [0.953, 3.306];
the latter interval includes unity. The corresponding exponents
are 1.460 [0.262, 2.687] and 1.340 [0.039, 2.665].
Retaining the original K95 selection model gives similar
results. Coupled source-bootstrap realizations share draws
of the original sources, while retaining the correct marginal
resampling distributions for samples of 811 and 880 sources.
None of the paired comparisons of these quantities establishes
a significant change relative to K95.

\subsubsection{Convergence and population discrimination}
\label{app:mixture_convergence_sensitivity}

We continue the original population mixture optimization
from iteration 200 to iteration 521, at which the convergence
criteria are satisfied: the change in penalized objective per
fitted source is below $10^{-6}$ and the largest membership
probability change over 20 iterations for the investigated
samples is below 0.005. For the 42,699 fitted sources the
penalized objective improves from $-155134.20$ to $-155087.53$.
The astrometric templates and spatial regularization are
unchanged. Convergence of this continuation does not demonstrate
uniqueness of the solution with respect to different initializations.

The mean absolute change in combined ONC membership probability
for the 811 sources is 0.0015. The summed ONC probabilities
change from 531.61 to 530.49, and the inferred effective field
contribution increases from 7.42 to 7.75. The full-sample
enhancements change by less than 0.04\% and the southern
enhancements by less than 0.07\%. Within Domain A, the southern
exponents change from 1.654 to 1.652 and from 1.500 to 1.499
for AGSS2009 and CIFIST, respectively. Repeating the K99
calculations with the converged probabilities likewise produces
negligible changes. These comparisons retain the original
inference and photometric selection probabilities.

The converged model assigns a mean probability of 0.747 to
the near NGC~1981 component for its 50 reference stars.
For the 66 reference stars of the far component, the mean
probabilities are 0.227 and 0.516 for the central and extended
ONC, respectively, and only 0.005 for their own component.
This is a limitation of population discrimination, rather than
a consequence of the original stopping criterion.
Of the far-component reference stars, 24 enter the master
sample (14 north, 9 east, 1 south). Excluding them, retaining
the original weights, changes the full-sample enhancements
from 1.649 to 1.671 and from 1.551 to 1.561, respectively;
the southern enhancements change from 2.549 to 2.569 and
from 2.035 to 2.046. This experiment assesses the contribution
of identified reference stars, not unidentified members of the
far component.

\subsection{Photometric selection and Gaia astrometric recovery}
\label{app:section7_recovery}

\subsubsection{Sensitivity to the photometric selection weights}
\label{app:photometric_weight_sensitivity}

We repeat the standard abundance comparison over the full age
and extinction ranges, changing only the photometric selection
weight. The reference $S_2^{-1}$ and simpler $S_1^{-1}$
weights are alternative estimates of the same conditional
selection probability (Section~\ref{subsec:photometric_selection}).

For AGSS2009, the enhancements using the reference, simpler,
and unit weights are 2.549 [1.507, 4.433], 2.619 [1.559, 4.507],
and 2.374 [1.402, 4.127], respectively. For CIFIST, they are
2.035 [1.184, 3.549], 2.111 [1.236, 3.635], and
1.895 [1.105, 3.299]. The paired enhancement ratios relative
to the $S_2^{-1}$ reference are 1.027 [0.985, 1.067] and
1.037 [0.995, 1.076] for $S_1^{-1}$ weighting, and
0.931 [0.912, 0.952] for unit weighting under both atmosphere
prescriptions. The photometric correction therefore changes
the central estimate modestly, without accounting for the
observed enhancement itself.

\subsubsection{Empirical Gaia recovery grid}
\label{app:empirical_common_support}

We estimate Gaia astrometric recovery using the Roman reference
catalog. For each directional sector and radial interval, we
construct one-magnitude F158 bins and use F062--F158 color
boundaries of 2.5, 3.5, and 4.5 mag.

For a cell containing $N_{\rm Roman}$ reference sources, of which $N_{\rm good}$ have good Gaia astrometry, the recovery factor is estimated using the Jeffreys posterior mean,

\begin{equation}
p_{\rm rec} =
\frac{N_{\rm good}+0.5}{N_{\rm Roman}+1}.
\label{eq:empirical_astrometric_recovery}
\end{equation}

The grid spans $13\leq F158_{\rm AB}<19$, encompassing the
F158 magnitudes of all master-sample sources. It is used in
two distinct experiments below: to estimate recovery for a
synthetic Domain A population and to select observed sources.

\subsubsection{Domain A recovery probability experiment}

We use synthetic input physical parameters within Domain A and
retain entries whose noiseless optical magnitudes satisfy
$17<G_{\rm AB}\leq21$. For each atmosphere and scenario, we
pool the synthetic inner and outer populations and use this
same distribution of synthetic objects for both empirical
radial recovery estimates. Only cells with at least one Roman
reference source in each region contribute to the comparison
(19 cells in the southern recovery grid). The support fractions
reported in Table~\ref{tab:domainA_gaia_recovery} are the
fractions of the synthetic population in those cells, not
observed recovery fractions. No minimum Gaia recovery
probability is imposed.

For each supported color--magnitude cell $c$ and region $r$,
the adequate-astrometry probability is estimated as
$q_{cr}=(N_{{\rm good},cr}+0.5)/(N_{{\rm Roman},cr}+1)$.
Averaging these probabilities over the same supported synthetic
BD and VLM populations gives $\bar q_{{\rm BD},r}$ and
$\bar q_{{\rm VLM},r}$. The apparent enhancement due only to
the differing recovery probabilities is

\begin{equation}
{\cal E}_{\rm rec}=
\frac{\bar q_{{\rm BD},{\rm out}}/\bar q_{{\rm VLM},{\rm out}}}
{\bar q_{{\rm BD},{\rm in}}/\bar q_{{\rm VLM},{\rm in}}}.
\label{eq:domainA_gaia_recovery}
\end{equation}

The uncertainty intervals are obtained from 10,000 draws from
the per-cell Jeffreys beta posterior with parameters
$N_{\rm good}+0.5$ and $N_{\rm Roman}-N_{\rm good}+0.5$.
Each cell and radial region has a common probability draw
for the synthetic objects contributing to it, including both
mass classes. The intervals thus propagate uncertainty in the
empirical recovery probabilities; they are not source-bootstrap
intervals of the observed enhancement.
This diagnostic does not model mass migration, the full
kinematic selection, or the absolute completeness of Roman.

\begin{deluxetable*}{llccccccc}
\tabletypesize{\scriptsize}
\tablecaption{Domain A: enhancement due to empirical Gaia astrometric recovery alone\label{tab:domainA_gaia_recovery}}
\tablehead{
\colhead{Atmosphere} & \colhead{Scenario} &
\colhead{BD support} & \colhead{VLM support} &
\colhead{$\bar q_{\rm BD,in}$} & \colhead{$\bar q_{\rm BD,out}$} &
\colhead{$\bar q_{\rm VLM,in}$} & \colhead{$\bar q_{\rm VLM,out}$} &
\colhead{$\mathcal E_{\rm rec}$}}
\startdata
AGSS2009 & Age30       & .982 & .964 & .923 & .955 & .895 & .924 & 1.003 [0.889, 1.178] \\
AGSS2009 & Age50       & .979 & .965 & .919 & .952 & .895 & .924 & 1.003 [0.892, 1.175] \\
AGSS2009 & Combined30  & .976 & .956 & .919 & .952 & .900 & .927 & 1.006 [0.897, 1.177] \\
AGSS2009 & Combined50  & .973 & .956 & .915 & .948 & .901 & .928 & 1.007 [0.899, 1.172] \\
AGSS2009 & Control     & .978 & .964 & .921 & .953 & .895 & .923 & 1.004 [0.889, 1.181] \\
AGSS2009 & Extinction  & .972 & .955 & .917 & .950 & .900 & .926 & 1.007 [0.896, 1.181] \\
CIFIST   & Age30       & .959 & .911 & .919 & .944 & .908 & .924 & 1.011 [0.881, 1.246] \\
CIFIST   & Age50       & .955 & .915 & .917 & .942 & .908 & .924 & 1.010 [0.881, 1.243] \\
CIFIST   & Combined30  & .950 & .892 & .903 & .931 & .912 & .926 & 1.016 [0.889, 1.242] \\
CIFIST   & Combined50  & .945 & .895 & .900 & .928 & .912 & .926 & 1.015 [0.889, 1.239] \\
CIFIST   & Control     & .960 & .910 & .920 & .944 & .908 & .922 & 1.010 [0.880, 1.251] \\
CIFIST   & Extinction  & .951 & .892 & .905 & .932 & .911 & .924 & 1.015 [0.888, 1.247] \\
\enddata
\tablecomments{Support and recovery values are fractions.
Brackets give central 95\% probability intervals from the
empirical recovery uncertainty propagation. The same supported
synthetic population is used to evaluate the inner and outer
recovery probabilities.}
\end{deluxetable*}

\subsubsection{Common Gaia recovery selection of observed sources}
\label{app:common_recovery_selection}

As a complementary diagnostic using the standard mass intervals
and full age and extinction ranges, we retain only observed sources
in cells containing at least ten Roman reference sources and
$p_{\rm rec}\geq0.5$ in both radial regions. This selection,
applied separately to each directional sector, changes the list
of observed sources, unlike the integrations over physical domains.
The F158 magnitude enters through the recovery grid, not through
an additional sample magnitude boundary.

The southern selection retains 54 of 93 inner sources and 91 of
124 outer sources. The resulting enhancements are
1.73 [1.01, 2.96] and 1.39 [0.81, 2.40], respectively,
compared with 2.55 and 2.04 in the reference calculation.

The effect of the common Gaia recovery selection on the abundance enhancement can be written exactly in terms of the fractions of each effective population retained. If $f$ denotes the retained fraction, then

\begin{equation}
\frac{{\cal E}_{\rm CM}}{{\cal E}_{\rm primary}}
=
\frac{f_{\rm BD,out}}{f_{\rm BD,in}}
\frac{f_{\rm VLM,in}}{f_{\rm VLM,out}}.
\label{eq:common_support_attenuation}
\end{equation}

The retained fractions are evaluated before additional inverse recovery weighting. Table~\ref{tab:common_support_retention} shows that the attenuation arises primarily from preferential removal of the inner VLM stellar population. This identity explains the change in the measured ratio but does not determine whether the removed sources introduce an observational bias or contain genuine information on the spatial mass dependence.

\begin{deluxetable*}{lccccc}
\tabletypesize{\small}
\tablecaption{
Effective Population Fractions Retained by
the Southern Common Gaia Recovery Selection
\label{tab:common_support_retention}
}
\tablehead{
&
\multicolumn{2}{c}{Brown dwarfs}
& \multicolumn{2}{c}{VLM stars}
& \\
\cline{2-3}\cline{4-5}
\colhead{Atmosphere}
& \colhead{Inner}
& \colhead{Outer}
& \colhead{Inner}
& \colhead{Outer}
& \colhead{${\cal E}_{\rm CM}/{\cal E}_{\rm primary}$}
}
\startdata
AGSS2009 & 0.904 & 0.882 & 0.391 & 0.562 & 0.679 \\
CIFIST   & 0.890 & 0.864 & 0.446 & 0.632 & 0.685 \\
\enddata
\tablecomments{
All fractions are relative to the effective population estimates of the master sample, using reference membership and inverse six-band selection weights. The fractions are posterior-weighted effective population contributions, not raw source retention or completeness estimates.
}
\end{deluxetable*}

The minimum cell-count requirement itself has a strongly
mass-dependent effect: among the synthetic Control populations
of Domain A, it retains 85--87\% of BDs but only 31--35\%
of VLM stars. A low cell occupancy is not necessarily a sign
of poor observational completeness. The attenuation in the
observed selection cannot therefore be attributed uniquely to
incomplete Gaia recovery.

\begin{figure*}[t]
\centering
\includegraphics[width=\textwidth]
{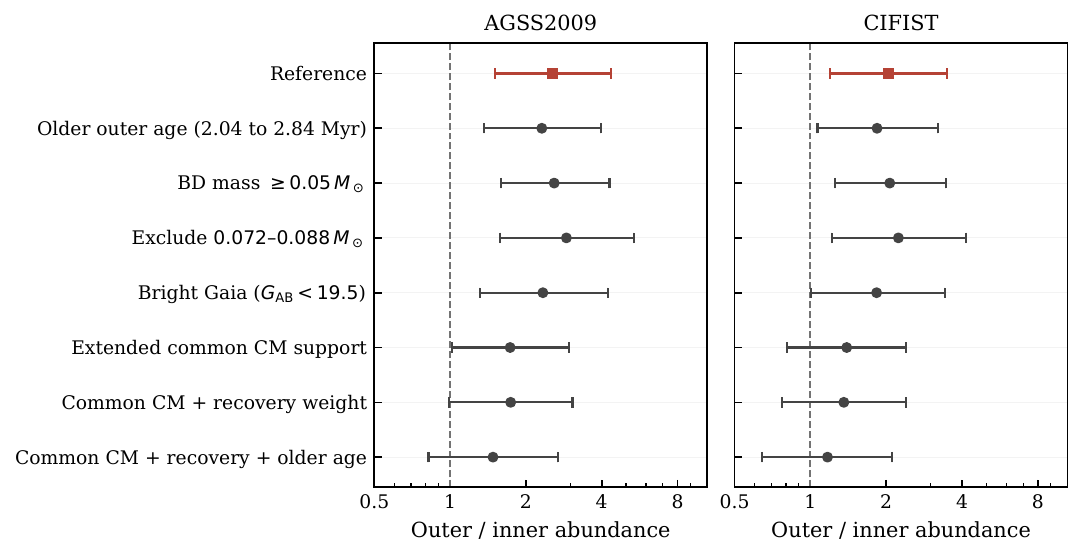}
\caption{
Sensitivity of the southern substellar abundance
enhancement in the master sample to alternative age
priors, mass boundaries, and observational
restrictions.
Here CM denotes color--magnitude.
The reference measurement is highlighted in red.
The older-outer-age experiment adopts truncated
lognormal age priors of width 0.35 dex, with
actual inner and outer medians of 2.040 and
2.839 Myr, respectively.
The boundary-exclusion experiment removes
posterior contributions between 0.072 and
$0.088\,M_\odot$.
The final row combines the older outer age
prior with the common Gaia recovery
selection and additional inverse recovery
weighting.
The vertical dashed line indicates equal
inner and outer abundance ratios.
Error bars represent central 95\%
source-bootstrap intervals conditional on
each set of assumptions.
}
\label{fig:substellar_robustness}
\end{figure*}

Restricting to brighter Gaia sources ($G_{\rm AB}<19.5$) gives
southern enhancements of 2.34 [1.31, 4.22] and 1.83 [1.00, 3.41];
the unrounded bootstrap intervals exclude unity for both
atmospheres. Within the common Gaia recovery selection, applying
additional inverse recovery weights $1/p_{\rm rec}$ gives
1.74 [0.99, 3.06] and 1.36 [0.77, 2.39]. This latter
experiment is a diagnostic correction within the selected cells,
not a complete selection-function correction. Both measurements
are consistent with unity. Figure~\ref{fig:substellar_robustness}
summarizes these and the age and mass-boundary experiments.

\subsection{Sensitivity of the inferred mass distribution}
\label{app:section7_mass_recovery}

\subsubsection{Sensitivity to the tentative Gaia parallax bias}
\label{app:parallax_mass_sensitivity}

The tentative Gaia DR4 parallax bias $b_i$ is available for
all 811 master sources, with a mean of $-61.15\,\mu$as and
a dispersion of $3.30\,\mu$as. At a nominal distance of
400 pc this corresponds to a mean absolute magnitude shift of
0.0525 mag. The individual biases depend on Gaia magnitude,
but the population-weighted inner-to-outer differences in
each mass class do not exceed $0.65\,\mu$as for the entire
sample or for either of the investigated northern and southern
sectors.

We repeat the reference mass inference with $0\leq A_V\leq10$ mag with parallaxes
$\varpi_i-b_i$, preserving their reported uncertainties,
the photometry, inference priors, sample selection, and
reference membership probabilities. The median ratios of
corrected to original posterior median masses are 0.9764
and 0.9776 for AGSS2009 and CIFIST, respectively.
The corrected full-sample enhancements are 1.653 and 1.541;
the corrected southern enhancements are 2.571 and 2.030.
Within southern Domain A the corrected enhancements are
2.107 [1.201, 3.840] and 1.942 [1.063, 3.668], with
exponents 1.805 [0.578, 3.081] and 1.614 [0.333, 2.976].
Paired bootstrap intervals include unity for enhancement
ratios and zero for exponent differences. The experiment
therefore finds no significant change in these statistics.
It isolates the influence of the tentative bias on mass
determination, without refitting the astrometric population
model or redefining the kinematic sample.

\subsubsection{Sensitivity to alternative age priors}
\label{app:age_prior_sensitivity}

The experiments in this subsection use the master sample joint mass--age posterior distributions. Unlike the restricted-domain calculations in Appendix~\ref{app:restricted_accessibility_posteriors}, these experiments replace the reference age prior and renormalize the individual posterior distributions.

Let $p_{i,kj}$ be the posterior probability associated with mass cell $k$ and age cell $j$ for source $i$, after marginalization over extinction and distance. We write $u=\log_{10}(t/{\rm Myr})$ and denote the lower and upper age-cell boundaries by $u_{j,-}$ and $u_{j,+}$, clipped to the reference age interval of 0.5--10 Myr.

The reference prior is uniform in logarithmic age, so its discrete probability is

\begin{equation}
\pi_{0,j}\propto u_{j,+}-u_{j,-}.
\label{eq:production_age_cell_prior}
\end{equation}

The alternative priors are Gaussian in logarithmic age with nominal center $\mu$ and dispersion $\sigma_u$, truncated to the same physical age interval:

\begin{equation}
\pi_{1,j}\propto
\Phi\left(\frac{u_{j,+}-\mu}{\sigma_u}\right)
-
\Phi\left(\frac{u_{j,-}-\mu}{\sigma_u}\right),
\label{eq:alternative_age_cell_prior}
\end{equation}

where $\Phi$ is the standard normal cumulative distribution function. Both discrete priors are normalized over the supported age cells.

The replacement of the prior is performed at the mass--age cell level:

\begin{equation}
p'_{i,kj} =
\frac{p_{i,kj}\pi_{1,j}/\pi_{0,j}}
{\displaystyle\sum_{k',j'}
p_{i,k'j'}\pi_{1,j'}/\pi_{0,j'}}.
\label{eq:age_prior_reweighting}
\end{equation}

Only cells with positive reference prior probability contribute. This reweighting preserves the mass--age dependence at the resolution of the stored posterior grid. Mass probabilities are subsequently calculated using fractional logarithmic mass-cell overlaps.

The alternative priors are applied separately to the inner and outer populations, retaining the reference membership and selection weights. The same 10,000 multinomial source-bootstrap realizations of the master sample are used for all spatial regions, atmosphere prescriptions, and age scenarios. The reported intervals characterize individual enhancement estimates rather than paired differences between age scenarios.

Table~\ref{tab:age_prior_sensitivity} presents the results for the standard and narrow mass comparisons. The latter does not impose the extinction restriction of Domain A. The tabulated ages are the actual medians of the truncated priors, not their nominal centers or the inferred population age medians.

\begin{deluxetable*}{lcccccc}
\tabletypesize{\scriptsize}
\tablecaption{
Southern Abundance Enhancement under Alternative Age Priors
\label{tab:age_prior_sensitivity}
}
\tablehead{
& & &
\multicolumn{2}{c}{AGSS2009}
& \multicolumn{2}{c}{CIFIST}\\
\cline{4-5}\cline{6-7}
\colhead{Width}
& \colhead{Inner}
& \colhead{Outer}
& \colhead{Standard}
& \colhead{Narrow}
& \colhead{Standard}
& \colhead{Narrow}\\
\colhead{(dex)}
& \colhead{(Myr)}
& \colhead{(Myr)}
& & & &
}
\startdata
Log-uniform & 2.236 & 2.236 & 2.549 [1.507, 4.362] & 1.942 [1.267, 3.051] & 2.035 [1.194, 3.499] & 1.651 [1.083, 2.540] \\
0.35 & 1.622 & 1.622 & 2.820 [1.640, 4.952] & 2.097 [1.336, 3.411] & 2.271 [1.313, 3.974] & 1.738 [1.097, 2.807] \\
0.35 & 2.040 & 2.040 & 2.653 [1.553, 4.602] & 2.011 [1.301, 3.193] & 2.152 [1.245, 3.761] & 1.681 [1.085, 2.653] \\
0.35 & 2.839 & 2.839 & 2.419 [1.426, 4.153] & 1.881 [1.238, 2.916] & 1.986 [1.150, 3.476] & 1.582 [1.035, 2.442] \\
0.35 & 2.040 & 2.530 & 2.428 [1.429, 4.177] & 1.931 [1.258, 3.025] & 1.943 [1.125, 3.382] & 1.607 [1.042, 2.498] \\
0.35 & 2.040 & 2.839 & 2.314 [1.365, 3.962] & 1.889 [1.235, 2.945] & 1.840 [1.068, 3.201] & 1.567 [1.019, 2.424] \\
0.35 & 2.040 & 3.532 & 2.105 [1.244, 3.575] & 1.812 [1.191, 2.790] & 1.655 [0.961, 2.869] & 1.490 [0.978, 2.279] \\
0.35 & 2.040 & 4.108 & 1.962 [1.163, 3.333] & 1.758 [1.161, 2.695] & 1.533 [0.891, 2.656] & 1.434 [0.945, 2.185] \\
0.20 & 2.001 & 2.001 & 2.842 [1.636, 5.029] & 2.140 [1.343, 3.487] & 2.346 [1.338, 4.188] & 1.749 [1.086, 2.881] \\
0.20 & 2.001 & 2.992 & 2.236 [1.302, 3.894] & 1.872 [1.212, 2.937] & 1.763 [1.010, 3.115] & 1.491 [0.952, 2.352] \\
0.20 & 2.001 & 3.947 & 1.913 [1.121, 3.294] & 1.731 [1.140, 2.677] & 1.466 [0.838, 2.577] & 1.355 [0.871, 2.117] \\
\enddata
\tablecomments{
Measurements with reference membership
and inverse six-band selection weights.
The inner and outer ages are the actual medians
of the adopted truncated age priors.
The standard comparison uses the mass intervals
$0.03$--$0.08\,M_\odot$ and
$0.08$--$0.20\,M_\odot$;
the narrow comparison uses
$0.05$--$0.08\,M_\odot$ and
$0.08$--$0.12\,M_\odot$.
The reference log-uniform prior is listed first.
Brackets denote central 95\% source-bootstrap intervals.
}
\end{deluxetable*}

To determine the age offsets required to reduce the central enhancement to unity, we evaluate 100 logarithmically spaced nominal outer prior centers between 0.5 and 20 Myr, for inner centers of 1.5, 2, and 3 Myr and logarithmic widths of 0.35 and 0.20 dex. The priors remain truncated to 0.5--10 Myr.

We use Brent's method to determine the first bracketed root of ${\cal E}-1=0$ for an outer prior center at least as large as the inner center. Table~\ref{tab:age_prior_null_crossings} gives the results for a nominal inner center of 2 Myr. A missing crossing indicates that none was detected within the investigated range, rather than insensitivity to arbitrary age distributions.

\begin{deluxetable*}{llcccc}
\tabletypesize{\small}
\tablecaption{
Age Offsets Required to Reduce the Central
Southern Enhancement to Unity
\label{tab:age_prior_null_crossings}
}
\tablehead{
& &
\multicolumn{2}{c}{AGSS2009}
& \multicolumn{2}{c}{CIFIST}\\
\cline{3-4}\cline{5-6}
\colhead{Width}
& \colhead{Mass case}
& \colhead{$t_{\rm null}$}
& \colhead{${\cal E}_{\rm end}$}
& \colhead{$t_{\rm null}$}
& \colhead{${\cal E}_{\rm end}$}\\
\colhead{(dex)}
& &
\colhead{(Myr)}
& &
\colhead{(Myr)}
&
}
\startdata
0.35 & Standard & \nodata & 1.381 & \nodata & 1.055 \\
0.35 & Narrow & \nodata & 1.518 & \nodata & 1.170 \\
0.20 & Standard & 8.130 & 0.856 & 6.669 & 0.674 \\
0.20 & Narrow & \nodata & 1.163 & 7.628 & 0.873 \\
\enddata
\tablecomments{
The inner nominal prior center is 2 Myr,
corresponding to actual prior medians of
2.040 and 2.001 Myr for widths of 0.35
and 0.20 dex, respectively.
$t_{\rm null}$ is the actual outer prior
median at the first detected unity crossing.
${\cal E}_{\rm end}$ is the central
enhancement at the maximum nominal outer
prior center of 20 Myr.
Missing values indicate no detected crossing.
Mass comparisons are defined in
Table~\ref{tab:age_prior_sensitivity}.
These crossings concern central estimates,
not statistical significance thresholds.
}
\end{deluxetable*}

Combining the common Gaia recovery selection and additional inverse
recovery weighting with the broad older-outer age prior (width
0.35 dex; inner and outer prior medians 2.04 and 2.84 Myr)
gives enhancements of 1.48 [0.82, 2.67] and 1.17 [0.64, 2.12].
Both bootstrap intervals include unity.

\subsubsection{Sensitivity to mass uncertainties near the hydrogen-burning limit}
\label{app:mass_boundary_sensitivity}

The inferred relative abundances of stars and brown dwarfs are particularly sensitive to the accuracy of the mass
posteriors in the vicinity of the hydrogen-burning limit. A systematic error in the inferred probability distribution
near this boundary may transfer probability from one population to the other, simultaneously affecting the
numerator and denominator of the abundance ratio.

To investigate whether the inferred radial enhancement depends critically on posterior contributions near this
boundary, we exclude posterior probability contributions within 10\% of $0.08\,M_\odot$, corresponding to the mass
interval $0.072$--$0.088\,M_\odot$, without discarding entire sources or renormalizing their posteriors.

The resulting southern enhancements are 2.90 [1.58, 5.37] and 2.24 [1.22, 4.17] for AGSS2009 and CIFIST, respectively.
The paired comparisons indicate increases of approximately 14\% and 10\%, respectively, with nominal 95\% bootstrap
intervals excluding no change. Raising the lower brown dwarf mass boundary to
$0.05\,M_\odot$ gives a similar result.

The inferred radial enhancement therefore does not depend on posterior probability contributions immediately adjacent
to the hydrogen-burning limit. Indeed, the enhancement increases when these contributions
are excluded. This experiment does not, however, eliminate the influence
of systematic uncertainties in the mass posteriors, since probability can also be redistributed between masses well
outside the excluded interval.

\subsubsection{Sensitivity to photometric calibration uncertainties}
\label{app:photometric_systematics}

To assess the effect of residual calibration uncertainties in the
Roman commissioning products
(Section~\ref{sec:roman_observations}), we repeat the reference
inference for the 811 sources of the master sample after applying
coherent offsets of $\pm0.15$ mag to F062 and, separately,
simultaneous offsets of $\pm0.05$ mag to F106, F158, and F213.
The Gaia measurements, sample definition, membership probabilities,
selection weights, and priors are unchanged.
Table~\ref{tab:photometric_systematics} summarizes the results.

The F062 offsets produce median relative changes in the
individual mass estimates ranging from $-9\%$ to $+15\%$
and change the unrestricted southern enhancement by up to
approximately 19\%. The largest reduction occurs for the
negative F062 offset, giving southern enhancements of
2.15 [1.28, 3.66] and 1.68 [0.98, 2.92], and full-sample
enhancements of 1.56 [1.13, 2.15] and 1.45 [1.03, 2.03],
for AGSS2009 and CIFIST, respectively.
The full-sample 95\% bootstrap intervals exclude unity for both
atmosphere families under all four offsets, whereas the southern
CIFIST interval marginally includes unity for the negative F062
offset.

The near-infrared offsets change the median inferred masses
by less than 0.4\% and the southern enhancement by less
than 2\%. This small response is consistent with the adopted
correlated model-discrepancy term of 0.35 mag in the
photometric likelihood (Appendix~\ref{app:bayes}), which already
allows for coherent departures in these three passbands.

Within Domain~A, the southern enhancement changes by at
most 4.3\% and the mass-dependence exponent by at most
0.07. All paired 95\% bootstrap intervals are consistent
with no change in these two quantities. The 95\% bootstrap
intervals of the exponent exclude zero for both atmosphere
families under all four offsets, although the interval of
the CIFIST enhancement also marginally includes unity for
the negative F062 offset.

These results indicate that the restricted-domain analysis
is less sensitive to the tested coherent calibration offsets
than the unrestricted abundance ratios. These experiments
do not constitute an independent photometric calibration
and do not exclude calibration errors that vary across
the field or more complex combinations of offsets.

\begin{deluxetable*}{llcccc}
\tabletypesize{\scriptsize}
\tablecaption{Sensitivity to Coherent Photometric Offsets
\label{tab:photometric_systematics}}
\tablehead{
\colhead{Atmosphere} & \colhead{Offset} &
\colhead{Full sample} & \colhead{South} &
\colhead{South, Domain A} & \colhead{South, Domain A} \\
\colhead{} & \colhead{(mag)} & \colhead{$\mathcal{E}$} &
\colhead{$\mathcal{E}$} & \colhead{$\mathcal{E}$} &
\colhead{$\gamma$}
}
\startdata
AGSS2009 & Reference & 1.65 [1.19, 2.29] & 2.55 [1.52, 4.37] & 2.00 [1.14, 3.61] & 1.65 [0.43, 2.95] \\
 & F062 $-0.15$ & 1.56 [1.13, 2.15] & 2.15 [1.28, 3.66] & 1.94 [1.09, 3.57] & 1.59 [0.35, 2.91] \\
 & F062 $+0.15$ & 1.74 [1.24, 2.42] & 2.97 [1.76, 5.11] & 2.09 [1.18, 3.78] & 1.72 [0.52, 3.00] \\
 & NIR $-0.05$ & 1.66 [1.19, 2.30] & 2.59 [1.54, 4.44] & 1.99 [1.13, 3.57] & 1.63 [0.40, 2.92] \\
 & NIR $+0.05$ & 1.64 [1.18, 2.27] & 2.51 [1.50, 4.30] & 2.01 [1.14, 3.65] & 1.68 [0.45, 2.97] \\
\hline
CIFIST & Reference & 1.55 [1.11, 2.15] & 2.04 [1.20, 3.52] & 1.89 [1.01, 3.58] & 1.50 [0.19, 2.87] \\
 & F062 $-0.15$ & 1.45 [1.03, 2.03] & 1.68 [0.98, 2.92] & 1.90 [0.98, 3.86] & 1.50 [0.11, 2.97] \\
 & F062 $+0.15$ & 1.63 [1.17, 2.27] & 2.42 [1.43, 4.18] & 1.89 [1.05, 3.46] & 1.51 [0.24, 2.83] \\
 & NIR $-0.05$ & 1.56 [1.12, 2.16] & 2.07 [1.22, 3.58] & 1.88 [1.01, 3.54] & 1.47 [0.16, 2.83] \\
 & NIR $+0.05$ & 1.54 [1.10, 2.14] & 2.00 [1.18, 3.45] & 1.90 [1.02, 3.64] & 1.53 [0.22, 2.91] \\
\enddata
\tablecomments{NIR denotes simultaneous offsets in F106, F158, and
F213. Brackets denote central 95\% source-bootstrap intervals.
The reference and perturbed results use the same 10,000 bootstrap
realizations adopted for the kinematic-selection sensitivity
experiment. The reference intervals differ slightly from those
quoted in the main text.}
\end{deluxetable*}

\subsubsection{Sensitivity to Accretion-Related Excess Emission}
\label{app:accretion_sensitivity}

The reference inference adopts photospheric spectra without
explicitly modeling accretion-related continuum veiling,
emission lines, or circumstellar infrared excesses.
Although the broad photometric passbands dilute individual
emission lines, non-photospheric continuum emission may modify
both the normalization and colors of the observed spectral
energy distributions.

We cross-identify the 169 sources of our HST benchmark,
before application of the optical magnitude cut, with the
published stellar and accretion luminosity catalog of
\citet{Strampelli2024}.
Unambiguous positional associations within $0.30\arcsec$
yield 111 counterparts, with a median separation of
$0.086\arcsec$. Of these, 86 have usable relative accretion
luminosity estimates, and 63 are identified as ONC members
in that study. We retain our original HST reference masses
because the published Strampelli mass estimates are rounded
to $0.1\,M_\odot$, precluding a detailed comparison across
the hydrogen-burning limit.

We define the relative accretion luminosity
$f_{\rm acc}=L_{\rm acc}/L_\star$ and the logarithmic
mass residual
\begin{equation}
\Delta\log M =
\log_{10}\left(
\frac{M_{\rm Roman+Gaia}}{M_{\rm HST}}
\right),
\end{equation}
where $M_{\rm Roman+Gaia}$ is the reference posterior median.
Dividing the 63 ONC members at $f_{\rm acc}=0.1$ produces
groups containing 26 and 37 sources, with median relative
accretion luminosities of 0.061 and 0.267, respectively.
The median mass residual increases from 0.027 to 0.078 dex
for AGSS2009 and from 0.094 to 0.150 dex for CIFIST.
The corresponding RMS residuals increase from 0.110 to
0.174 dex and from 0.137 to 0.207 dex, respectively.
The fraction of HST reference masses contained within the
central 68\% Roman--Gaia posterior intervals decreases
from 65\% to 51\% and from 54\% to 38\%, respectively.

To account approximately for the dependence of accretion
properties on stellar mass, we fit
\begin{equation}
\Delta\log M =
a+b\log_{10}f_{\rm acc}
+c\log_{10}(M_{\rm HST}/M_\odot).
\end{equation}
The inferred slopes $b$ are 0.043 and 0.048 for AGSS2009
and CIFIST, respectively, with central 95\% intervals
of [0.009, 0.077] and [0.008, 0.077] obtained from
4,000 source-bootstrap realizations. A restriction to
positional separations within $0.15\arcsec$ gives similar
results. Restricting the sample to sources with upper and
lower logarithmic accretion luminosity uncertainties no
greater than 1 dex yields slopes of 0.050
[0.0003, 0.113] and 0.039 [$-0.009$, 0.093],
respectively.

These comparisons indicate a modest positive dependence
of the relative mass estimates on accretion luminosity,
accompanied by increased scatter and reduced posterior
coverage among higher-accretion sources. Among the HST
reference brown dwarfs, the mean probability assigned
to the substellar interval is lower for the higher-accretion
group (0.34 and 0.25, compared with 0.54 and 0.46).
However, these groups contain only nine and four objects,
respectively.

If accreting sources are more common in the inner region,
such a bias could reduce the inferred inner brown dwarf
abundance and contribute to the measured outer-to-inner
enhancement. To assess the sensitivity to this possibility,
we translate inner-region mass posterior distributions
by $-0.05$ dex, corresponding to an approximately 11\%
reduction in inferred mass. This displacement is motivated
by the difference in median mass residuals between the
two accretion groups, rather than by a measurement of
the absolute mass bias.

We consider population-average mixtures in which 25\%,
50\%, or 100\% of the inner population is affected.
The outer population remains unchanged. The reference
membership probabilities, observational weights, and
age--extinction restrictions are retained. The restricted
mass distributions are translated without renormalization.
Table~\ref{tab:accretion_radial_sensitivity} summarizes
the results using 10,000 paired source-bootstrap
realizations.

When 50\% of the inner population is affected, the
unrestricted southern enhancement decreases to
2.23 [1.34, 3.77] and 1.82 [1.08, 3.10] for AGSS2009
and CIFIST, respectively. The corresponding full-sample
enhancements are 1.42 [1.03, 1.94] and 1.37 [0.99, 1.88],
so that the CIFIST interval already includes unity.
The southern Domain~A enhancement for CIFIST is likewise
consistent with unity at this affected fraction,
at 1.77 [0.98, 3.28]. If the entire inner population
is affected, the southern enhancements become
1.97 [1.19, 3.30] and 1.64 [0.98, 2.77], and the
full-sample enhancements become 1.23 [0.89, 1.67]
and 1.22 [0.88, 1.66], respectively. The full-sample
enhancements are then consistent with unity for both
atmosphere families. This represents an extreme
differential perturbation, since it affects all inner
sources but assumes no corresponding displacement
among outer sources.

Within southern Domain~A, this extreme perturbation
reduces the enhancement to 1.73 [1.00, 3.10] and
1.68 [0.94, 3.16], respectively. The CIFIST interval
includes unity, and the AGSS2009 lower bound is only
marginally above unity. The mass-dependence exponents
become 1.52 [0.32, 2.77] and 1.49 [0.25, 2.80],
compared with the reference values of 1.65 and 1.50.
Their 95\% bootstrap intervals exclude zero for both
atmosphere families under all tested affected fractions.

These experiments indicate that differential mass
biases associated with accretion can reduce the
unrestricted abundance enhancement, while the
positive southern Domain~A mass dependence is less
sensitive to the tested perturbations. They do not
constitute a physical accretion simulation, since
potential changes in inferred ages, extinctions, and
observational selection are not included. The comparison
does not calibrate accretion-induced mass biases
absolutely, since the original HST reference masses
may themselves be affected by accretion. The central
HST benchmark cannot establish the radial distribution
of accretion across the master sample.

\begin{deluxetable*}{llcccc}
\tablecaption{Sensitivity to Differential Inner-Region Mass Displacements
\label{tab:accretion_radial_sensitivity}}
\tablehead{
\colhead{Atmosphere} &
\colhead{Affected} &
\colhead{Full sample} &
\colhead{South} &
\colhead{South, Domain~A} &
\colhead{South, Domain~A} \\
\colhead{} &
\colhead{fraction} &
\colhead{$\mathcal{E}$} &
\colhead{$\mathcal{E}$} &
\colhead{$\mathcal{E}$} &
\colhead{$\gamma$}
}
\startdata
AGSS2009 & Reference & 1.65 [1.19, 2.29] & 2.55 [1.52, 4.37] & 2.00 [1.14, 3.61] & 1.65 [0.43, 2.95] \\
 & 25\% & 1.53 [1.11, 2.10] & 2.38 [1.43, 4.05] & 1.92 [1.11, 3.44] & 1.62 [0.42, 2.85] \\
 & 50\% & 1.42 [1.03, 1.94] & 2.23 [1.34, 3.77] & 1.85 [1.07, 3.29] & 1.58 [0.40, 2.81] \\
 & 100\% & 1.23 [0.89, 1.67] & 1.97 [1.19, 3.30] & 1.73 [1.00, 3.10] & 1.52 [0.32, 2.77] \\
CIFIST & Reference & 1.55 [1.11, 2.15] & 2.04 [1.20, 3.52] & 1.89 [1.01, 3.58] & 1.50 [0.19, 2.87] \\
 & 25\% & 1.45 [1.05, 2.00] & 1.92 [1.13, 3.29] & 1.83 [1.00, 3.41] & 1.50 [0.21, 2.82] \\
 & 50\% & 1.37 [0.99, 1.88] & 1.82 [1.08, 3.10] & 1.77 [0.98, 3.28] & 1.49 [0.24, 2.80] \\
 & 100\% & 1.22 [0.88, 1.66] & 1.64 [0.98, 2.77] & 1.68 [0.94, 3.16] & 1.49 [0.25, 2.80] \\
\enddata
\tablecomments{
The affected fraction refers to the population-average
mixture of inner-region mass posterior distributions displaced
by $-0.05$ dex. The outer population is unaffected.
Brackets indicate central 95\% source-bootstrap intervals.
Reference intervals may differ slightly from those of
the principal measurements because they use a separate
set of bootstrap realizations, shared by all scenarios in
this table.
The unrounded lower bounds of the southern Domain~A
enhancements are 1.0015 for the CIFIST 25\% scenario and
1.0012 for the AGSS2009 100\% scenario.
}
\end{deluxetable*}

\subsubsection{Sensitivity to the extinction law}
\label{app:extinction_law_sensitivity}

To investigate the sensitivity to the extinction law,
we repeat the physical-parameter inference for all 811
sources using the \citet{Cardelli1989} law with $R_V=5.5$
instead of $R_V=3.1$,
while retaining the reference photometry, priors,
membership probabilities, and selection weights.

The median individual mass estimates decrease by 3.5\%
and 3.1\% for AGSS2009 and CIFIST, respectively.
The full-sample enhancements increase to
1.68 [1.21, 2.34] and 1.60 [1.14, 2.23], and the
southern enhancements to 2.68 [1.58, 4.67] and
2.20 [1.28, 3.84].
Within southern Domain~A, the enhancements become
2.09 [1.19, 3.81] and 1.97 [1.07, 3.68], with
mass-dependence exponents of 1.81 [0.59, 3.08] and
1.61 [0.33, 2.95], respectively.
Brackets denote central 95\% source-bootstrap intervals.
Adopting a larger $R_V$ therefore slightly strengthens
the inferred radial mass dependence.

\subsection{Empirical and synthetic posterior mass migration}
\label{app:posterior_mass_migration}

The Roman--HST reference sample used in Section~\ref{sec:substellar_mass_migration} contains 783 objects with reference masses between 0.03 and $1.00\,M_\odot$. Of these, 391 have good Gaia astrometry and 169 satisfy the six-band photometric and astrometric requirements for physical-parameter inference. Applying the optical magnitude boundaries $17<G_{\rm AB}\leq21$ leaves 122 sources for the empirical mass-recovery benchmark. These comprise 28 brown dwarfs, 81 VLM stars, and 13 stars with reference masses above $0.20\,M_\odot$.

The same optical magnitude requirements are applied to the synthetic populations. Unless otherwise specified, the extinction prior extends to $A_V=10$ mag.

\subsubsection{Mass probabilities and migration matrices}

For a posterior probability $p_{ik}$ associated with mass cell $k$ of source $i$, we evaluate the contribution to mass interval $[M_a,M_b]$ using the fractional logarithmic mass-cell overlap,

\begin{equation}
f_k(M_a,M_b)=
\frac{
\left[
\ln\left(
\frac{\min(M_{k,+},M_b)}
{\max(M_{k,-},M_a)}
\right)
\right]_+
}{
\ln(M_{k,+}/M_{k,-})
},
\label{eq:migration_mass_cell_overlap}
\end{equation}

where $[x]_+=\max(x,0)$ and $M_{k,-}$ and $M_{k,+}$ are the mass-cell boundaries. The integrated probability is

\begin{equation}
P_i(M_a,M_b)=\sum_k p_{ik}f_k(M_a,M_b).
\label{eq:migration_integrated_probability}
\end{equation}

This expression is applied directly to the stored synthetic mass posteriors. For the empirical benchmark we use the previously integrated mass probabilities stored in the HST inference catalog.

Let $I_a$ and $I_b$ denote reference and recovered mass intervals, respectively. The absolute empirical migration matrix is

\begin{equation}
A_{ab}=
\sum_{i:M_i^{\rm ref}\in I_a}P_i(I_b),
\label{eq:empirical_absolute_migration}
\end{equation}

and the corresponding normalized matrix is

\begin{equation}
T_{ab}^{\rm HST}=
\frac{A_{ab}}{N_a^{\rm ref}},
\label{eq:empirical_normalized_migration}
\end{equation}

where $N_a^{\rm ref}$ is the number of reference sources in interval $I_a$.

The six recovered mass intervals are bounded at 0.03, 0.05, 0.08, 0.20, and $1.00\,M_\odot$, with additional intervals below and above these boundaries extending to the limits of the inference grid. The reference population is divided into four intervals between 0.03 and $1.00\,M_\odot$.

The recovered probabilities exhaust the posterior mass distribution, so that

\begin{equation}
\sum_b A_{ab}=N_a^{\rm ref},
\qquad
\sum_b T_{ab}^{\rm HST}=1.
\end{equation}

The inferred effective population in interval $I_b$ is consequently

\begin{equation}
\widehat N_b=\sum_a A_{ab}.
\end{equation}

Unlike conventional confusion matrices, these matrices describe redistribution of posterior probability rather than hard mass classifications. The empirical calculations use unit source weights, without membership or inverse observational selection corrections.

Table~\ref{tab:empirical_abundance_recovery} summarizes the abundance recovery in the optical benchmark. The reference masses are model-dependent external estimates rather than known physical input masses.

\begin{deluxetable*}{lccccccc}
\tabletypesize{\scriptsize}
\tablecaption{
Empirical Abundance Recovery in the HST Benchmark
\label{tab:empirical_abundance_recovery}
}
\tablehead{
\colhead{Atmosphere}
& \colhead{$M_{\rm BD,min}$}
& \colhead{$N_{\rm BD}^{\rm ref}$}
& \colhead{$\widehat N_{\rm BD}$}
& \colhead{$\widehat N_{\rm VLM}$}
& \colhead{${\cal R}_{\rm ref}$}
& \colhead{$\widehat{\cal R}$}
& \colhead{$f_{\rm star}$}\\
& \colhead{($M_\odot$)}
& & & & & &
\colhead{(\%)}
}
\startdata
AGSS2009 & 0.03 & 28 & 21.22 & 76.45 & 0.346 & 0.278 & 40.2 \\
AGSS2009 & 0.05 & 23 & 16.78 & 76.45 & 0.284 & 0.219 & 45.5 \\
CIFIST & 0.03 & 28 & 16.83 & 77.66 & 0.346 & 0.217 & 37.8 \\
CIFIST & 0.05 & 23 & 13.26 & 77.66 & 0.284 & 0.171 & 42.6 \\
\enddata
\tablecomments{
The benchmark contains 122 sources, including
81 reference VLM stars with masses between
0.08 and $0.20\,M_\odot$.
The extinction prior extends to 10 mag.
${\cal R}_{\rm ref}$ and $\widehat{\cal R}$
are the reference and inferred BD/VLM abundance
ratios, respectively.
$f_{\rm star}$ is the fraction of inferred
brown dwarf probability originating from
sources with reference masses of at least
$0.08\,M_\odot$.
}
\end{deluxetable*}

\subsubsection{Synthetic recovery and mass standardization}

For the synthetic experiments, the input masses are known. Using the original synthetic sampling weights $w_i$, the normalized migration matrix is

\begin{equation}
T_{ab}^{\rm sim}=
\frac{
\displaystyle\sum_{i:M_i^{\rm true}\in I_a}
w_iP_i(I_b)
}{
\displaystyle\sum_{i:M_i^{\rm true}\in I_a}w_i
}.
\label{eq:synthetic_normalized_migration}
\end{equation}

To investigate the effect of differences between the empirical and synthetic mass distributions within each reference interval, we divide each interval into up to five logarithmically spaced subdivisions. Let $H_j$ denote the number of empirical reference objects and $S_j$ the sum of the original synthetic sampling weights in subdivision $j$. The standardized weights are

\begin{equation}
w_i^{\rm std}=
w_i\frac{H_{j(i)}}{S_{j(i)}}.
\label{eq:synthetic_mass_standardization}
\end{equation}

If any empirically occupied subdivision lacks synthetic support, the number of subdivisions is reduced until all are supported. Synthetic objects in subdivisions without empirical representation receive zero weight. This procedure standardizes the within-interval mass distribution, but not age, extinction, photometry, or measurement uncertainty.

The concentration of the weights is characterized by the effective sample size

\begin{equation}
N_{\rm eff}=
\frac{(\sum_i w_i)^2}{\sum_i w_i^2}.
\label{eq:migration_effective_sample_size}
\end{equation}

The recovery of known input masses within the nominal central 68\% credible intervals is measured through

\begin{equation}
C_{68}^{\rm sim}=
\frac{
\sum_i w_i
{\bf 1}(M_{16,i}\leq M_i^{\rm true}
\leq M_{84,i})
}{
\sum_i w_i
},
\label{eq:synthetic_mass_coverage}
\end{equation}

where $M_{16,i}$ and $M_{84,i}$ are the posterior mass quantiles. The corresponding empirical statistic uses the HST reference masses and unit weights.

The logarithmic mass residual is

\begin{equation}
\delta_i=\log_{10}
\left(\frac{M_{50,i}}{M_i^{\rm true}}\right).
\end{equation}

We report its weighted mean and its weighted root mean square relative to zero residual, rather than its scatter about the mean.

We quantify differences between the empirical and synthetic migration distributions using the total variation distance

\begin{equation}
D_{{\rm TV},a}=
\frac{1}{2}\sum_b
\left|T_{ab}^{\rm sim}-T_{ab}^{\rm HST}\right|.
\label{eq:migration_total_variation}
\end{equation}

\subsubsection{Ensemble recovery statistics}

The synthetic migration calculations span two input atmosphere prescriptions, two recovery atmosphere prescriptions, six physical scenarios, and two radial regions. For each recovery atmosphere and reference mass interval, we therefore obtain 24 synthetic migration distributions.

The synthetic matrices shown in the main text are the arithmetic means

\begin{equation}
\overline T_{ab}^{\rm sim}=
\frac{1}{24}\sum_{c=1}^{24}T_{ab}^{(c)},
\label{eq:ensemble_mean_migration}
\end{equation}

where each configuration retains its original synthetic sampling weights. Each configuration contributes equally to this descriptive ensemble average. The average is not a marginalization over the physical probabilities of the investigated scenarios.

Table~\ref{tab:ensemble_migration_statistics} summarizes the recovered substellar probabilities and mass credible-interval coverage. The ranges describe variation across the investigated configurations and are not statistical confidence intervals.

\begin{deluxetable*}{llcccc}
\tabletypesize{\scriptsize}
\tablecaption{
Empirical and Synthetic Posterior Recovery Statistics
\label{tab:ensemble_migration_statistics}
}
\tablehead{
& &
\multicolumn{2}{c}{Recovered BD probability}
& \multicolumn{2}{c}{68\% interval coverage}\\
\cline{3-4}\cline{5-6}
\colhead{Atmosphere}
& \colhead{Reference mass}
& \colhead{HST}
& \colhead{Synthetic}
& \colhead{HST}
& \colhead{Synthetic}\\
&
\colhead{($M_\odot$)}
& \colhead{(\%)}
& \colhead{(\%)}
& \colhead{(\%)}
& \colhead{(\%)}
}
\startdata
AGSS2009 & 0.03--0.05 & 71.5 & 71.6 [66.6, 77.2] & 60.0 & 67.0 [56.4, 86.8] \\
AGSS2009 & 0.05--0.08 & 39.6 & 55.0 [43.6, 65.5] & 34.8 & 71.3 [58.8, 81.4] \\
AGSS2009 & 0.08--0.20 & 10.3 & 16.2 [9.9, 22.7] & 49.4 & 74.1 [65.4, 82.0] \\
AGSS2009 & 0.20--1.00 & 1.7 & 1.1 [0.6, 3.1] & 23.1 & 76.0 [60.4, 87.9] \\
CIFIST & 0.03--0.05 & 67.7 & 64.1 [55.1, 73.4] & 40.0 & 51.1 [28.1, 81.2] \\
CIFIST & 0.05--0.08 & 30.8 & 40.1 [26.0, 54.7] & 34.8 & 58.9 [29.1, 75.6] \\
CIFIST & 0.08--0.20 & 7.5 & 9.1 [3.9, 14.1] & 42.0 & 58.4 [35.7, 78.4] \\
CIFIST & 0.20--1.00 & 1.9 & 0.4 [0.1, 1.5] & 23.1 & 70.0 [49.5, 82.2] \\
\enddata
\tablecomments{
The empirical measurements use the
122-object optical HST benchmark.
Synthetic BD probabilities are arithmetic
ensemble means, while the synthetic coverage
statistics are medians.
Brackets give the minimum and maximum
across the 24 original-weighting
configurations for each recovery atmosphere.
The recovered BD interval is
$0.03$--$0.08\,M_\odot$.
}
\end{deluxetable*}

Synthetic credible-interval coverage exceeds empirical coverage in 170 of 192 configuration-level comparisons. These comparisons are correlated, and the discrepancy may reflect limitations of both the synthetic recovery and the external reference mass scale. Moreover, averaging migration matrices can conceal discrepancies of opposite signs.

Table~\ref{tab:migration_standardization} shows that within-interval mass standardization reduces the total variation distance in 50 of 192 paired comparisons, while substantially reducing effective sample sizes, particularly for brown dwarfs.

\begin{deluxetable*}{lccccc}
\tabletypesize{\small}
\tablecaption{
Effect of Within-Interval Mass Standardization
\label{tab:migration_standardization}
}
\tablehead{
&
\multicolumn{2}{c}{Median total variation}
& \multicolumn{2}{c}{Median effective size}
& \\
\cline{2-3}\cline{4-5}
\colhead{Reference mass}
& \colhead{Original}
& \colhead{Standardized}
& \colhead{Original}
& \colhead{Standardized}
& \colhead{Improved}\\
\colhead{($M_\odot$)}
& & & & &
}
\startdata
0.03--0.05 & 0.093 & 0.132 & 49.6 & 13.0 & 14/48 \\
0.05--0.08 & 0.161 & 0.170 & 66.1 & 23.8 & 10/48 \\
0.08--0.20 & 0.091 & 0.100 & 157.1 & 128.0 & 24/48 \\
0.20--1.00 & 0.393 & 0.466 & 52.7 & 25.5 & 2/48 \\
\enddata
\tablecomments{
Each reference interval has 48 paired
comparisons spanning both input and recovery
atmospheres, six physical scenarios, and
two radial regions.
The final column counts configurations
for which mass standardization decreases
the total variation distance from the
empirical migration distribution.
}
\end{deluxetable*}

We therefore retain the original synthetic sampling weights for the principal comparison. The standardized calculations are a diagnostic of the influence of the within-interval reference mass distribution, rather than a preferred calibration of the synthetic populations.

\subsection{Forward simulation methodology}
\label{app:forward_simulation_methodology}

The forward experiments in Section~\ref{sec:substellar_mass_migration} and the abundance-normalization experiments described below use the same synthetic populations and Bayesian recovery infrastructure. The 811-source master sample provides the observational benchmark throughout these experiments.

\subsubsection{Intrinsic populations and physical parameters}

The reference population is sampled from a lognormal mass distribution,

\begin{equation}
\frac{dN}{d\log_{10}M}\propto
\exp\left[
-\frac{1}{2}
\left(
\frac{\log_{10}(M/0.20\,M_\odot)}{0.55}
\right)^2
\right].
\end{equation}

The distribution is discretized on the supported reference mass grid, weighting each cell by its logarithmic width and retaining cell centers between 0.01 and $1.4\,M_\odot$. A common realization of 20,000 objects contains 3,730 BDs and 6,042 VLM stars, giving an intrinsic BD/VLM ratio of 0.6173 for the adopted intervals of 0.03--0.08 and 0.08--$0.20\,M_\odot$, respectively.

All configurations share the same input masses. The inner age distribution has a nominal center of 2 Myr, while the outer centers are 2, 2.6, or 3 Myr, with logarithmic dispersion 0.35 dex throughout. Age and extinction states are drawn from the supported reference grid conditional on input mass, using the normalized product of their weights. The realized median ages are 2.035, 2.499, and 2.866 Myr, corresponding to median increases of approximately 23\% and 41\% in the differential-age scenarios.

The extinction distributions are constructed from the empirical 16th, 50th, and 84th percentiles of the individual posterior median extinctions in each radial population. For empirical quantiles $q_{16}$, $q_{50}$, and $q_{84}$, we adopt an asymmetric lognormal density,

\begin{equation}
p(A_V)\propto
\frac{1}{A_V\sigma(A_V)}
\exp\left[
-\frac{\ln^2(A_V/q_{50})}{2\sigma^2(A_V)}
\right],
\end{equation}

where

\begin{equation}
\sigma(A_V)=
\begin{cases}
\ln(q_{50}/q_{16}), & A_V<q_{50},\\
\ln(q_{84}/q_{50}), & A_V\geq q_{50}.
\end{cases}
\end{equation}

For scenarios without differential extinction, both radial populations use the outer extinction prescription. For scenarios with differential extinction, each uses its own empirical prescription.

Table~\ref{tab:forward_extinction_parameters} lists the input percentiles and the realized distributions for Combined50. The differences reflect discretization, truncation, and conditioning on supported physical states. The empirical percentiles are obtained from observationally selected populations and are not estimates of an independently determined intrinsic extinction distribution.

\begin{deluxetable*}{llcccccc}
\tablecaption{
Input and realized extinction distributions
for the Combined50 synthetic populations
\label{tab:forward_extinction_parameters}
}
\tablehead{
& &
\multicolumn{3}{c}{Empirical input} &
\multicolumn{3}{c}{Realized distribution} \\
\cline{3-5}\cline{6-8}
\colhead{Atmosphere} &
\colhead{Region} &
\colhead{$q_{16}$} &
\colhead{$q_{50}$} &
\colhead{$q_{84}$} &
\colhead{$q_{16}$} &
\colhead{$q_{50}$} &
\colhead{$q_{84}$}
}
\startdata
AGSS2009 & Inner & 0.474 & 1.178 & 3.884 & 0.45 & 1.15 & 3.35 \\
AGSS2009 & Outer & 0.302 & 0.508 & 1.116 & 0.35 & 0.55 & 1.15 \\
CIFIST & Inner & 0.433 & 1.111 & 3.997 & 0.45 & 1.05 & 3.35 \\
CIFIST & Outer & 0.273 & 0.419 & 1.080 & 0.25 & 0.45 & 1.05 \\
\enddata
\tablecomments{
All extinction values are in magnitudes.
Realized percentiles refer to the synthetic parent populations
before observational selection.
}
\end{deluxetable*}

Combining the three outer age centers and two extinction prescriptions gives six physical scenarios. With two generating atmospheres and two radial regions, the synthetic parent contains 480,000 entries across 24 configurations. Common masses, distances, photometric perturbations, and age--extinction sampling variates reduce numerical fluctuations between configurations; the configurations are not independent Monte Carlo realizations.

\subsubsection{Synthetic photometry and Bayesian recovery}

Distances are drawn from a Gaussian distribution centered at 400 pc with a dispersion of 10 pc, clipped to 350--450 pc. The synthetic magnitudes are calculated using the reference evolutionary and atmosphere models and perturbed according to

\begin{equation}
\epsilon_b=\eta_b+c_b\xi,
\end{equation}

where the independent terms $\eta_b$ have a Gaussian dispersion of 0.15 mag and the common term $\xi$ has a Gaussian dispersion of 0.35 mag. The coefficient $c_b$ is unity for F106, F158, and F213 and zero otherwise. The resulting covariance is consistent with the adopted photometric likelihood.

The optical magnitude requirements, $17<G_{\rm AB}\leq21$, are applied to the perturbed magnitudes, leaving 245,920 synthetic population entries.

The computational recovery sample is stratified by input atmosphere, physical scenario, radial region, true mass class, and membership in the empirical common color--magnitude support. The five true mass classes are separated at 0.03, 0.08, 0.20, and $1\,M_\odot$. We draw without replacement up to 80 objects per BD or VLM stratum and up to 40 per remaining stratum.

For a stratum containing $N_h$ parent objects and $n_h$ sampled objects, each sampled object receives weight

\begin{equation}
w_{{\rm samp},i}=\frac{N_h}{n_h}.
\end{equation}

The resulting recovery sample contains 11,759 observations in 216 occupied strata. The sampling weights reconstruct the magnitude-limited parent counts within each stratum and correct computational subsampling, not observational incompleteness.

For each synthetic observation, we identify the ten observed master-sample sources in the corresponding southern radial region closest in Gaia $G$ magnitude. The reported parallax uncertainty of one randomly chosen source is assigned to the synthetic observation. The simulated parallax is

\begin{equation}
\varpi_i^{\rm sim}
=\frac{1000}{d_i}+\epsilon_{\varpi,i},
\end{equation}

where $d_i$ is in parsecs, the parallax is in milliarcseconds, and $\epsilon_{\varpi,i}$ is a Gaussian perturbation with the assigned uncertainty.

The median assigned parallax uncertainties in the computational recovery sample are 0.134 and 0.123 mas in the inner and outer regions, respectively.

Each observation is recovered with both atmosphere families using the reference six-band likelihood, distance quadrature, and reference physical priors extending to $A_V=10$ mag. The 23,518 posterior solutions therefore include matched- and cross-atmosphere recovery.

Table~\ref{tab:forward_global_recovery} presents pooled sampling-weighted statistics across scenarios and radial regions. Matched-atmosphere recovery approximately reproduces nominal credible-interval coverage, while cross-atmosphere recovery introduces asymmetric mass offsets. The empirical comparison in Section~\ref{sec:substellar_mass_migration} establishes the limitations of these synthetic uncertainty estimates.

\begin{deluxetable*}{llccc}
\tablecaption{
Global synthetic mass-recovery diagnostics
\label{tab:forward_global_recovery}
}
\tablehead{
\colhead{Input atmosphere} &
\colhead{Recovery atmosphere} &
\colhead{68\% coverage} &
\colhead{Mean residual} &
\colhead{RMS residual}
}
\startdata
AGSS2009 & AGSS2009 & 71.4\% & 0.064 & 0.158 \\
AGSS2009 & CIFIST & 44.6\% & 0.170 & 0.230 \\
CIFIST & AGSS2009 & 73.3\% & -0.022 & 0.135 \\
CIFIST & CIFIST & 69.2\% & 0.056 & 0.147 \\
\enddata
\tablecomments{
The logarithmic residual is
$\log_{10}(M_{50}/M_{\rm true})$, in dex.
Coverage denotes the fraction for which the true mass
lies within the nominal central 68\% posterior interval.
The statistics are weighted by the original stratified
sampling weights and precede the additional Gaia
recovery weighting.
}
\end{deluxetable*}

\subsubsection{Observational recovery and selection}

The empirical photometric selection model is evaluated using synthetic $G$ and $G-G_{\rm RP}$ photometry. Projected coordinates are assigned by randomly drawing, with replacement, observed positions from the corresponding radial population, independently of synthetic input mass. The $S_1$ probability is assigned from the radial and $G$-magnitude lookup table, and $S_2$ from the logistic selection model described in Appendix~D. All synthetic recovery observations satisfy the minimum requirements $S_1\geq0.2$ and $S_2\geq0.2$.

The Roman-to-Gaia recovery model uses southern Roman reference sources with valid F062 photometry, finite F158 magnitudes and F062$-$F158 colors. The recovery probability is the fraction having good Gaia astrometry, estimated in radial, magnitude, and color cells using the Jeffreys posterior mean,

\begin{equation}
Q_b=\frac{N_{{\rm good},b}+1/2}{N_b+1}.
\end{equation}

The F158 magnitude boundaries are 13, 14, 15, 16, 17, 18, and 19, with additional intervals below 13 and above or equal to 19. The color boundaries are 2.5, 3.5, and 4.5. For unoccupied cells, we pool over color within the same radial and magnitude interval, or over the entire radial region if necessary. Fallback probabilities are assigned to approximately 6.9\% and 5.5\% of the sampling-weighted inner and outer populations, respectively.

The Gaia recovery probabilities are held fixed. The simulations do not explicitly model the complete astrometric and kinematic selection or the correlations between population membership and synthetic photometry. The combined $Q$ and $S_2$ prescription is therefore an approximate observational inclusion model, not a complete selection function for intrinsic ONC members.

\subsubsection{Expected abundances and mass gradients}

For an expected selection-corrected population count, photometric retention with probability $S_{2,i}$ and subsequent weighting by its inverse cancel in expectation. The resulting base weight is

\begin{equation}
w_i^{(0)}=
w_{{\rm samp},i}Q_i I_{{\rm support},i},
\end{equation}

where $I_{{\rm support},i}$ indicates satisfaction of the minimum $S_1$ and $S_2$ requirements. This indicator is distinct from membership in the empirical common color--magnitude support.

Table~\ref{tab:forward_selection_decomposition} separates the effects of the magnitude restrictions, Gaia recovery, and posterior mass migration for intrinsically invariant mass distributions. The magnitude-only results are computed with the true masses. The posterior-based results replace the true classifications with the integrated mass probabilities.

\begin{deluxetable*}{lcccccccc}
\tablecaption{
Decomposition of selection-induced BD/VLM enhancements
for matched-atmosphere experiments
\label{tab:forward_selection_decomposition}
}
\tablehead{
& \multicolumn{4}{c}{AGSS2009}
& \multicolumn{4}{c}{CIFIST} \\
\cline{2-5}\cline{6-9}
\colhead{Scenario} &
\colhead{Mag.} &
\colhead{Mag.+$Q$} &
\colhead{Post.} &
\colhead{Post.+$Q$} &
\colhead{Mag.} &
\colhead{Mag.+$Q$} &
\colhead{Post.} &
\colhead{Post.+$Q$}
}
\startdata
Control & 1.000 & 1.022 & 0.954 & 0.991 & 1.000 & 1.002 & 1.087 & 1.130 \\
Extinction & 1.245 & 1.356 & 1.073 & 1.121 & 1.207 & 1.329 & 1.006 & 1.025 \\
Age30 & 0.936 & 0.897 & 1.009 & 0.985 & 0.952 & 0.871 & 1.039 & 0.993 \\
Age50 & 0.914 & 0.857 & 1.068 & 1.077 & 0.929 & 0.883 & 1.012 & 0.973 \\
Combined30 & 1.165 & 1.209 & 1.086 & 1.103 & 1.148 & 1.222 & 1.043 & 1.071 \\
Combined50 & 1.138 & 1.141 & 0.963 & 0.951 & 1.121 & 1.130 & 1.125 & 1.134 \\
\enddata
\tablecomments{
The intrinsic enhancement is unity in every experiment.
All columns include the adopted optical magnitude requirements.
Mag.\ uses true masses in the optically selected parent; Mag.+$Q$ uses true masses in the stratified recovery sample with sampling and Gaia recovery weights.
Post.\ and Post.+$Q$ use posterior mass probabilities.
The columns containing $Q$ additionally include the
empirical Roman-to-Gaia recovery probabilities.
}
\end{deluxetable*}

The mass-segregation experiments use the input outer-population weights of Equation~\ref{eq:intrinsic_mass_gradient}. The expected counts in mass interval $k$ are

\begin{align}
N_{{\rm in},k}
&=\sum_{i\in{\rm in}}w_i^{(0)}P_{ik},\\
N_{{\rm out},k}
&=\sum_{i\in{\rm out}}w_i^{(0)}
w_{\rm out}(M_i^{\rm true})P_{ik}.
\end{align}

For the Reference calculation, $P_{ik}$ is obtained by integrating the unrestricted marginalized mass posterior. For Domain A, the age and extinction restrictions are applied using fractional cell overlap before integrating over each mass interval. The restricted posterior is not renormalized.

We use the four mass intervals spanning $0.05$--$0.12\,M_\odot$ and the same logarithmic slope estimator as in the observational analysis. The separate stellar and substellar exponents are obtained from their respective two-bin slopes.

The expected-response grid includes H0, H1, H2, and configurations with unequal positive stellar and substellar exponents, giving 31 intrinsic mass-dependence prescriptions and 1,488 expected-gradient configurations across both posterior domains. The finite-sample comparisons are restricted to H0, H1, and H2.

\subsubsection{Finite-sample interpretation}

The finite-sample experiments reproduce the observed southern population sizes of 93 inner and 124 outer sources, together with the empirical membership-weight distributions. Unlike expected-count calculations, these realizations explicitly include photometric retention and inverse selection weighting.

We generate 4,000 realizations per configuration for the 264 mass-gradient configurations and 10,000 for each abundance-normalization configuration. The central simulation intervals characterize finite-sample fluctuations conditional on the specified models, rather than uncertainties in their expected responses. Exceedance fractions are conditional one-sided frequencies, not hypothesis probabilities or likelihood ratios, and cannot be used to rank competing segregation hypotheses.

\subsection{Forward simulations varying substellar normalization}
These forward experiments change only the relative outer BD normalization, adopting intrinsic enhancements of 1, 1.5, 2, 3, and 4, with 10,000 realizations per configuration. Table~\ref{tab:substellar_forward_null} gives matched-atmosphere null results. Across matched and crossed atmospheres, the maximum primary exceedance fractions are 0.21\% and 1.31\% for AGSS2009 and CIFIST recovery, respectively. For the observed common-support attenuation,

\begin{equation}
\eta_{\rm CM} =
\frac{{\cal E}_{\rm CM}}{{\cal E}_{\rm primary}}
\simeq 0.68.
\label{eq:observed_common_support_attenuation}
\end{equation}

the maximum joint exceedance fractions (primary enhancement at least as large and attenuation at least as strong) are 0.04\% and 0.19\% under the null. This exploratory statistic was motivated by the data and is not a prespecified hypothesis test.

\begin{deluxetable*}{lcccccc}
\tablecaption{
Forward simulations with spatially invariant intrinsic
mass distributions
\label{tab:substellar_forward_null}
}
\tablehead{
& \multicolumn{3}{c}{AGSS2009} &
\multicolumn{3}{c}{CIFIST} \\
\cline{2-4}\cline{5-7}
\colhead{Scenario} &
\colhead{${\cal E}_{\rm rec}$} &
\colhead{$f_{\rm primary}$} &
\colhead{$f_{\rm joint}$} &
\colhead{${\cal E}_{\rm rec}$} &
\colhead{$f_{\rm primary}$} &
\colhead{$f_{\rm joint}$}
}
\startdata
Common age and extinction & 0.991 & $0/10^4$ & $0/10^4$ & 1.130 & 0.96\% & 0.06\% \\
Differential extinction & 1.121 & 0.08\% & 0.01\% & 1.025 & 0.46\% & 0.07\% \\
Outer age +30\% & 0.985 & $0/10^4$ & $0/10^4$ & 0.993 & 0.12\% & 0.03\% \\
Outer age +50\% & 1.077 & 0.03\% & $0/10^4$ & 0.973 & 0.13\% & 0.04\% \\
Extinction and age +30\% & 1.103 & 0.04\% & $0/10^4$ & 1.071 & 0.73\% & 0.13\% \\
Extinction and age +50\% & 0.951 & $0/10^4$ & $0/10^4$ & 1.134 & 1.15\% & 0.19\% \\
\enddata
\tablecomments{
Matched-atmosphere experiments with intrinsic enhancement
equal to unity.
${\cal E}_{\rm rec}$ is the expected recovered primary
enhancement.
$f_{\rm primary}$ is the fraction of finite-sample
realizations with a primary enhancement at least as large
as observed.
$f_{\rm joint}$ additionally requires attenuation under
common color--magnitude selection at least as strong as
observed.
Entries of $0/10^4$ indicate no qualifying realization
among 10,000 trials, rather than a probability of zero.
The frequencies are conditional on the adopted simulation
models and are not model-independent significance levels.
}
\end{deluxetable*}

\begin{figure*}[t]
\centering
\includegraphics[width=\textwidth]
{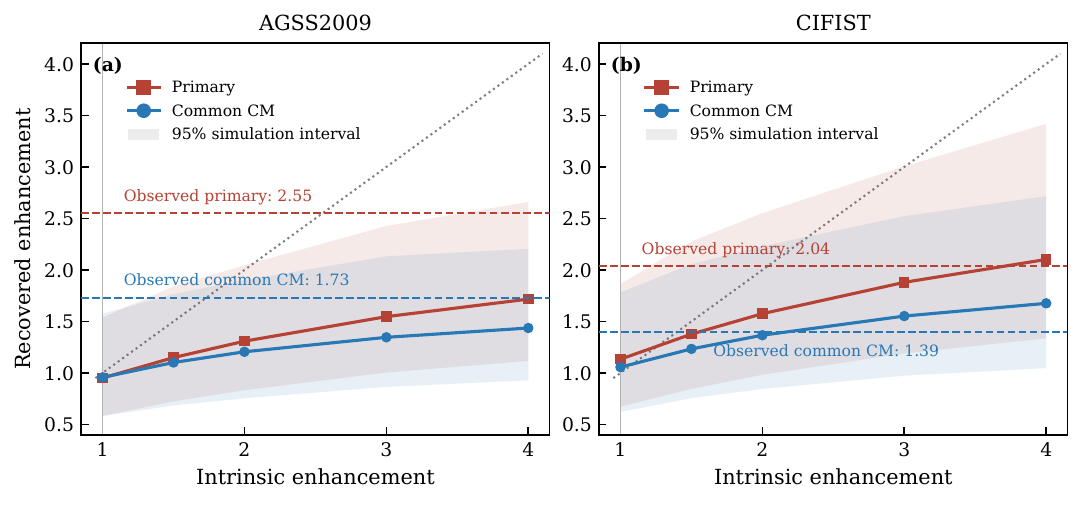}
\caption{
Recovered substellar abundance enhancement as a function
of the intrinsic enhancement for synthetic populations
with differential extinction and nominal age-distribution
centers of 2 and 3 Myr in the inner and outer regions,
respectively.
Red and blue curves show the primary and common
color--magnitude (CM) selection results.
The solid curves represent the expected posterior-weighted
enhancements, including the approximate empirical
selection functions.
Shaded regions denote central 95\% finite-sample
simulation intervals, rather than uncertainties on the
expected response curves.
Horizontal dashed lines indicate the observed enhancements of the master sample for the two selections.
The dotted diagonal represents perfect recovery of the
intrinsic enhancement.
}
\label{fig:forward_substellar_response}
\end{figure*}

In the representative combined scenario, an intrinsic enhancement of 4 gives expected primary enhancements of 1.72 and 2.10, and common-support enhancements of 1.44 and 1.68 (Figure~\ref{fig:forward_substellar_response}). Thus the inference and support restriction can compress genuine differences. The observed enhancement is not necessarily a lower bound: stellar segregation can also create apparent substellar gradients. The normalization experiments do not test all forms of intrinsic mass dependence and do not establish that intrinsic BD segregation is required.

\subsection{Expected differential mass-dependence exponents}
Table~\ref{tab:forward_mass_dependence} reports the expected Domain A slopes in the representative combined scenario; these are slopes from expected counts, not median finite-sample slopes.

\begin{deluxetable*}{lccc}
\tablecaption{
Expected Recovered Mass Dependence in the
Representative Combined Scenario
\label{tab:forward_mass_dependence}
}
\tablehead{
\colhead{Intrinsic hypothesis} &
\colhead{Nonzero intrinsic exponent} &
\colhead{AGSS2009} &
\colhead{CIFIST}
}
\startdata
H0 & 0.0 & -0.252 & -0.170 \\
\hline
H1 & 0.5 & -0.004 & 0.065 \\
H1 & 1.0 & 0.211 & 0.276 \\
H1 & 1.5 & 0.394 & 0.464 \\
H1 & 2.0 & 0.550 & 0.631 \\
H1 & 3.0 & 0.796 & 0.911 \\
\hline
H2 & 0.5 & 0.195 & 0.287 \\
H2 & 1.0 & 0.637 & 0.748 \\
H2 & 1.5 & 1.071 & 1.211 \\
H2 & 2.0 & 1.497 & 1.670 \\
H2 & 3.0 & 2.316 & 2.548 \\
\hline
Observed & \nodata & 1.654 & 1.500 \\
\enddata
\tablecomments{
The scenario adopts differential extinction
and nominal inner and outer age centers
of 2 and 3 Myr.
The tabulated simulation results are
descriptive exponents calculated from
expected recovered effective population
counts in Domain A, rather than median
exponents from the finite-sample realizations.
The atmosphere families used for generation
and recovery are identical.
For H1, the substellar intrinsic exponent
is zero.
For H2, both intrinsic exponents have the
tabulated value.
}
\end{deluxetable*}

\subsection{Additional quantitative results of the forward experiments}
\label{app:section7_forward_results}

The common input population has an intrinsic BD/VLM number ratio
of 0.6173. Under the spatially invariant mass-distribution
hypothesis, differential inner extinction alone produces optical
magnitude selection enhancements of 1.25 and 1.21 for AGSS2009
and CIFIST input populations, respectively, whereas increasing
the nominal outer age by 50\% produces values of 0.91 and 0.93.
The Combined50 scenario yields enhancements of 1.14 and 1.12
after the optical magnitude selection, and 0.95 and 1.13
after Gaia recovery and posterior integration with matched
atmospheres. Across all 24 scenario, input-atmosphere and
recovery-atmosphere combinations, the expected recovered
enhancements are 0.95--1.22 for AGSS2009 recovery and
0.90--1.13 for CIFIST recovery.

The H0, H1, and H2 prescriptions are defined in Equation~\ref{eq:intrinsic_mass_gradient}. To compare these hypotheses over a range of imposed spatial mass dependences, we explore nonzero input exponents of 0.5, 1, 1.5, 2 and 3. These exponents describe the imposed mass dependence of the synthetic populations and should not be confused with those recovered from their inferred posterior mass distributions.

Figure~\ref{fig:intrinsic_segregation_hypotheses} and Table~\ref{tab:forward_mass_dependence} illustrate the recovered spatial mass dependence for the representative Combined50 scenario with matched generating and recovery atmospheres. For a spatially invariant input mass distribution (H0), the expected recovered exponents across Domain A are $-0.25$ and $-0.17$ for AGSS2009 and CIFIST, respectively.

Under H1, the recovered gradient within the substellar interval increases systematically with the intrinsic stellar exponent. For a stellar exponent of 3, the expected recovered substellar exponents reach 0.51 and 1.31, despite the absence of intrinsic mass dependence below the hydrogen-burning limit.

Under H2, the recovered substellar gradients respond more strongly to the imposed mass dependence. With a common intrinsic exponent of 2, the expected recovered gradients across the combined mass interval are 1.50 and 1.67, while those within the substellar interval are 1.69 and 2.82.

Continuous segregation can therefore produce recovered trends resembling those observed. Stellar-only segregation can also produce a positive inferred substellar gradient through posterior mass migration.

The available number of sources limits our ability to distinguish these physical interpretations. In the observed southern sample, the slopes measured separately within the BD interval are 1.61 [$-1.06$, 4.27] and 1.73 [$-1.08$, 4.54] for AGSS2009 and CIFIST, while those within the stellar interval are 1.88 [$-0.34$, 4.10] and 1.14 [$-1.22$, 3.38]. Each individual component is consistent with zero slope even though the spatial mass dependence across the combined interval is better constrained.

To assess our ability to discriminate between the hypotheses with the available sample size, we generate 4,000 finite-sample realizations for each of 264 configurations, retaining the observed numbers of 93 inner and 124 outer sources. We examine how frequently the recovered gradients are at least as large as their observed central estimates.

Across the H0 configurations, the largest fractions reaching the observed combined gradient are 3.0\% and 7.4\% for AGSS2009 and CIFIST recovery. Requiring both the combined and substellar gradients to reach their observed values reduces these maxima to 2.6\% and 5.1\%. In the representative Combined50 experiment with matched atmospheres, the corresponding joint fractions are approximately 0.2\% and 0.9\%. These results disfavor spatially invariant intrinsic mass distributions under several of the investigated assumptions, but do not exclude every H0 configuration. The substellar gradient alone is substantially less discriminating: some H0 experiments reach the observed slopes in approximately 32\% and 40\% of the realizations.

Across the stellar-only H1 configurations, the maximum joint exceedance fractions are 36.4\% and 25.6\%. For example, a Combined30 experiment with CIFIST input photometry, AGSS2009 recovery, and an intrinsic stellar exponent of 3 produces median recovered combined and substellar gradients of 1.61 and 1.81. For comparison, the representative matched-atmosphere continuous-segregation experiment (H2) with a common intrinsic exponent of 2 gives joint fractions of 31.5\% and 56.7\%.

Both hypotheses can therefore produce apparent substellar gradients comparable to the measurements, although the substellar mass dependence is intrinsic only in H2.

These fractions quantify how frequently the specified statistics exceed the observed values under particular assumed population models. They are not probabilities of the hypotheses, and their maxima cannot be used to rank stellar-only and continuous segregation. In particular, stronger intrinsic segregation can increase the exceedance fraction while producing gradients substantially larger than those observed.

\subsection{Additional null experiment with mass-dependent radial ages}
\label{app:mass_dependent_age_null}

To explore radial age variations motivated by
Section~\ref{subsec:population_ages}, we generate a further H0
population with a spatially invariant input mass distribution
and mass-dependent outer ages. The realized outer-to-inner
median age ratios are 1.228 for brown dwarfs and 1.852 for
VLM stars, with inner medians of 2.035 Myr. The synthetic
parent contains 80,000 entries across both atmosphere families
and radial regions; 43,971 satisfy the optical magnitude
requirements. The stratified recovery sample contains 1,993
sources, each recovered with both atmosphere families. We use
the same photometric selection and empirical Gaia recovery
prescription as in the preceding simulations.

We retain differential extinction: the inner and outer populations
use their respective atmosphere-dependent asymmetric lognormal
extinction distributions described in
Appendix~\ref{app:forward_simulation_methodology}.
The nominal inner age center is 2 Myr; the outer center increases
smoothly from 2.45 to 4.20 Myr between 0.06 and $0.10\,M_\odot$,
with the same logarithmic age dispersion of 0.35 dex as in the
other experiments.

The expected recovered standard enhancements are 0.999 and
1.033 in the matched-atmosphere experiments, and 0.783 and
1.243 in the cross-atmosphere experiments. Across these four
configurations, 0.02--0.42\% of 10,000 finite-sample realizations
reach the corresponding observed standard enhancement.
The expected Domain A enhancements range from 1.297 to 1.351,
with exceedance fractions of 7.65--16.92\%. The expected
Domain A mass-dependence exponents span 0.414--0.712; their
exceedance fractions range from 4.24 to 11.97\%.
These probabilities are conditional on the simulated
populations and selection model. In particular, the inferred
age contrasts motivating the experiment are not independent
measurements of the intrinsic age distributions.

\section{Photometric Selection Probability Model}
\label{app:photometric_selection}

As discussed in Section~\ref{subsec:photometric_selection}, we adopt two alternative estimates of the probability of obtaining a six-band mass posterior for a source in the K95 optical parent sample.

\subsection{Empirical Selection Probabilities}

The empirical estimator $S_1$ defined in Equation~\ref{eq:selection_s1} assigns the same probability to all sources in a given radial and magnitude cell.

For a cell containing $N_b$ parent sources and $n_b$ successful six-band inferences, we adopt a binomial likelihood with selection probability $s_b$ and a Jeffreys prior, $\operatorname{Beta}(1/2,1/2)$. The resulting posterior is

\begin{equation}
p(s_b\mid n_b,N_b)=
\operatorname{Beta}
\left(s_b;n_b+\frac{1}{2},N_b-n_b+\frac{1}{2}\right).
\end{equation}

The posterior mean of this distribution is

\begin{equation}
\mathbb{E}[s_b\mid n_b,N_b]
=\frac{n_b+1/2}{N_b+1},
\end{equation}

This is the estimator adopted in Equation~\ref{eq:selection_s1}. It avoids assigning probabilities of exactly zero or unity on the basis of finite cell counts. The estimates in the 12 cells range from 0.6685 to 0.8944.

\subsection{Logistic Selection Probability Model}

To incorporate color and azimuthal position, we fit a continuous selection probability $S_{2,i}$ to the 993 sources of the K95 optical parent sample. The binary response $z_i$ equals one for the 813 sources with six-band mass posteriors and zero for the remaining 180. We adopt the logistic function

\begin{equation}
S_{2,i}=\left[1+\exp(-\boldsymbol{x}_i^{\rm T}
\boldsymbol{\beta})\right]^{-1},
\label{eq:selection_s2}
\end{equation}

where $\boldsymbol{x}_i$ contains the observable predictors and $\boldsymbol{\beta}$ the fitted coefficients. Their scalar product represents the log odds of six-band inference availability. The adopted predictor vector is

\begin{equation}
\boldsymbol{x}_i=(1,g,g^2,c,c^2,gc,x,y,r,gr)^{\rm T},
\end{equation}

where $g=G_{\rm AB}-18.5$, $c=(G-G_{\rm RP})_{\rm AB}-1.1$, and $(x,y,r)=(X,Y,R)/(5\,{\rm pc})$. Centering and scaling reduce the numerical range of the predictors. Quadratic terms account for nonlinear magnitude and color dependence; the interaction terms $gc$ and $gr$ allow the magnitude dependence to vary with color and projected radius. The spatial terms describe both radial and directional variations.

The ten coefficients are fitted by regularized logistic regression. The Bernoulli log likelihood is

\begin{equation}
\ln\mathcal{L}(\boldsymbol{\beta})=
\sum_{i=1}^{993}\left[z_i\ln S_{2,i}+
(1-z_i)\ln(1-S_{2,i})\right].
\end{equation}

To discourage unnecessarily large coefficients, we minimize the negative log likelihood with a quadratic penalty excluding the intercept:

\begin{equation}
\mathcal{J}(\boldsymbol{\beta})=
-\ln\mathcal{L}(\boldsymbol{\beta})
+\frac{\lambda}{2}\sum_{j=1}^{9}\beta_j^2,
\label{eq:selection_regularized_likelihood}
\end{equation}

where $\beta_0$ denotes the intercept and is excluded from the penalty.

Defining $\eta_i=\boldsymbol{x}_i^{\rm T}\boldsymbol{\beta}$, we can equivalently express the objective function as

\begin{equation}
\mathcal{J}(\boldsymbol{\beta})=
\sum_{i=1}^{993}
\left[\ln(1+\exp\eta_i)-z_i\eta_i\right]
+\frac{\lambda}{2}\sum_{j=1}^{9}\beta_j^2.
\end{equation}

We adopt $\lambda=1$, applied to the summed rather than averaged negative log likelihood. This is a fixed modeling choice, not a parameter inferred from the data. The analytical gradient is

\begin{equation}
\nabla_{\boldsymbol{\beta}}\mathcal{J}
=
\sum_{i=1}^{993}
(S_{2,i}-z_i)\boldsymbol{x}_i
+\lambda\boldsymbol{P}\boldsymbol{\beta},
\end{equation}

where $\boldsymbol{P}=\operatorname{diag}(0,1,\ldots,1)$.

We minimize the objective using the SciPy Broyden--Fletcher--Goldfarb--Shanno (BFGS) algorithm, initializing all coefficients to zero and adopting the default convergence settings. The logarithmic term is evaluated using a numerically stable log-sum-exp formulation.

The resulting probabilities describe six-band photometric availability as a continuous function of the observable predictors, rather than the underlying stellar density or mass distribution.

\subsection{Application and Interpretation of the Selection Weights}

As described in Section~\ref{subsec:photometric_selection}, $S_1$ and $S_2$ are alternative estimates of the same conditional selection probability and must not be multiplied together. The inverse probability weight is

\begin{equation}
w_{{\rm sel},i}=\frac{1}{S_i}.
\end{equation}

We require $S_{1,i}\geq0.2$ and $S_{2,i}\geq0.2$, limiting either inverse probability weight to five. Two sources fail the latter requirement, leaving the 811 sources of the master sample. The reference analysis uses $S_2$, with sensitivity comparisons using $S_1$ and unit selection weights.

The correction assumes that the adopted predictors adequately characterize photometric recovery within the K95 optical parent sample. Residual dependencies on unmodeled quantities may affect the population estimates. The weights cannot recover objects excluded by the initial magnitude or astrometric restrictions and do not provide a complete census of the underlying population.

\subsection{Model-Based Observational Accessibility}
\label{app:model_accessibility}

Unlike the preceding empirical selection probabilities, model-based accessibility addresses whether an object of specified mass, age, extinction, and distance satisfies the observational magnitude boundaries.

Using BHAC15 evolutionary models, we interpolate effective temperature, logarithmic surface gravity, and logarithmic stellar radius in logarithmic mass at the specified age. Synthetic surface magnitudes are obtained by interpolation in temperature, logarithmic gravity, and visual extinction for AGSS2009 and CIFIST, adopting $R_V=3.1$. The apparent magnitude in passband $b$ is

\begin{equation}
\begin{aligned}
m_b(M,t,A_V,d)
&=m_{b,\rm surf}(T_{\rm eff},\log g,A_V)\\
&\quad-5\log_{10}\left(\frac{R_\star}{d}\right),
\end{aligned}
\label{eq:accessibility_magnitude}
\end{equation}

where the stellar radius and distance are expressed in the same physical units.

We do not extrapolate beyond the supported evolutionary or synthetic atmosphere grids.

For the optical magnitude accessibility calculation discussed in Section~\ref{subsec:mass_accessibility}, we identify the masses satisfying

\begin{equation}
17<G_{\rm AB}\leq21.
\end{equation}

The resulting intervals are conditional on the adopted physical parameters and atmosphere family. They are not detection completeness estimates and do not incorporate Gaia astrometric or six-band photometric recovery probabilities.

For the optical-accessibility calculation, we evaluate both atmosphere families at ages of 0.5, 1, 2, 3, 5, and 10 Myr, visual extinctions of 0, 1, 2, 3, 5, and 10 mag, and distances of 380, 400, and 420 pc, giving 216 configurations. The diagnostic mass grid comprises 3001 logarithmically spaced points between $0.03$ and $1.0\,M_\odot$, supplemented by the boundaries 0.05, 0.08, 0.12, 0.20, and $0.50\,M_\odot$.

Only grid points with finite synthetic $G$ and F158 magnitudes are retained. Accessible mass intervals are identified from contiguous groups of grid points satisfying the adopted optical magnitude requirements. We assume no monotonic mass--magnitude relation and do not interpolate between accepted and rejected grid points to refine the boundaries.

Table~\ref{tab:optical_mass_accessibility} reports examples of the accessible mass intervals at an age of 2 Myr and a distance of 400 pc.

\subsubsection{Construction of Common Accessibility Domains}

To investigate the spatial dependence of the mass distribution while limiting the effects of magnitude selection, we identify physical parameter domains within which the adopted optical magnitude requirements,

\begin{equation}
17<G_{\rm AB}\leq21,
\end{equation}

are satisfied throughout, or nearly throughout, the sampled combinations of mass, age, extinction, and distance. These domains are applied to the posterior probability distributions of individual sources and do not define additional observational samples.

The diagnostic grid contains 401 logarithmically spaced masses between $0.03$ and $0.50\,M_\odot$, supplemented by the comparison mass boundaries. Ages span 0.5--5 Myr with spacing 0.05 Myr, and extinction spans 0--5 mag with spacing 0.05 mag.

Common accessibility requires simultaneous satisfaction of the optical magnitude requirements for both atmosphere families at distances of 380, 400, and 420 pc.

For each rectangular mass--age--extinction domain, the accessibility fraction is calculated by counting the fraction of sampled physical grid points satisfying these conditions. No weighting by observed posteriors or by an assumed intrinsic population is applied.

Domain A, spanning masses of $0.05$--$0.12\,M_\odot$, ages of 1--3 Myr, and extinctions of 0--2 mag, is accessible over more than 99\% of the sampled grid. Extending its lower mass boundary to $0.03\,M_\odot$ reduces the accessibility fraction to approximately 98.4\%. These domains allow us to investigate the mass dependence across the hydrogen-burning limit while reducing, though not eliminating, the influence of the optical magnitude boundaries.

Full accessibility means that every sampled grid point satisfies the model magnitude conditions. This is conditional on the adopted models, distances, and grid resolution, and does not establish absolute observational completeness.

\subsubsection{Integration of Restricted Posterior Distributions}
\label{app:restricted_accessibility_posteriors}

The restricted population analysis uses the original normalized joint mass--age--extinction posteriors, marginalized over distance. For a grid cell with boundaries $(x_j,x_{j+1})$ and integration interval $(a,b)$, the fractional overlap is

\begin{equation}
f_j(a,b)=
\frac{
\max[0,\min(x_{j+1},b)-\max(x_j,a)]
}{
x_{j+1}-x_j
}.
\end{equation}

The coordinates are logarithmic for mass and age, and linear for extinction. Each three-dimensional cell contributes its original probability multiplied by the product of the three fractional overlaps. Summing these contributions yields the restricted probabilities in Equation~\ref{eq:restricted_population}.

The restricted distributions are not renormalized. The unrestricted calculation retains the original priors without applying a second fractional prior mask. All comparisons use the same 811-source master sample.

Model-grid accessibility fractions, individual restricted posterior probabilities, and population-weighted contributions are distinct quantities and must not be interpreted as interchangeable measures of completeness.

\section{Astrometric Selection and Population Modeling}
\label{app:kinematic_selection}

This appendix describes the astrometric compatibility criterion of Section~\ref{subsec:astrometric_compatibility} and the regional population decomposition of Section~\ref{sec:populations}. The former defines the initial kinematic selection, while the latter estimates the probabilities of association with the overlapping Orion populations.

\subsection{Estimation of the Reference Distribution}

The reference population consists of 335 sources classified as stars in the HST reference catalog and satisfying the adopted Gaia association and astrometric quality requirements.

For each source, the astrometric vector is

\begin{equation}
\boldsymbol{a}_i =
(\varpi_i,\mu_{\alpha*,i},\mu_{\delta,i})^{\rm T}.
\end{equation}

The initial reference location is the component-wise median, and each coordinate scale is estimated as 1.4826 times its median absolute deviation. We reject initial outliers using the sum of squared coordinate residuals divided by the corresponding reference scale squared plus individual measurement variance, retaining the 326 sources with statistic below 16.

At each subsequent iteration, the location is estimated from the component-wise median and the observed covariance from the sample covariance of the retained vectors. The intrinsic covariance is estimated by subtracting the mean measurement covariance:

\begin{equation}
\boldsymbol{\Sigma}_0 =
\boldsymbol{\Sigma}_{\rm obs}
-\frac{1}{N}\sum_{i=1}^{N}\boldsymbol{D}_i,
\end{equation}

where $\boldsymbol{D}_i$ is the diagonal matrix of individual Gaia measurement variances in the reference implementation. The intrinsic covariance is regularized by imposing a minimum eigenvalue of $0.05^2$ in the adopted numerical astrometric coordinates.

We update the retained reference population by requiring a squared Mahalanobis distance below 16, accounting for both intrinsic and measurement covariance. The procedure runs for five iterations; the sample contains 328 sources after the first iteration and remains unchanged thereafter.

The resulting reference location is

\begin{equation}
\boldsymbol{\mu}_0 =
(2.45165,1.40013,0.25025)^{\rm T},
\end{equation}

and the reference covariance matrix is

\begin{equation}
\boldsymbol{\Sigma}_0 =
\begin{pmatrix}
0.008819 & -0.005053 & -0.002793\\
-0.005053 & 0.618475 & 0.057375\\
-0.002793 & 0.057375 & 1.280873
\end{pmatrix}.
\end{equation}

Parallax is expressed in mas and proper motion in mas\,yr$^{-1}$, with corresponding covariance units. The diagonal elements imply intrinsic dispersions of approximately 0.094 mas in parallax and 0.786 and 1.132 mas\,yr$^{-1}$ in the two proper-motion components. These parameters describe the intrinsic reference distribution used in the compatibility criterion, not the measurement covariance of an individual Gaia source.

\subsection{Sensitivity to the Gaia Measurement Covariance}

The reference K95 calculation neglects correlations among individual Gaia measurement errors. To assess their influence, we first introduce the full measurement covariance matrices while retaining the original Gaussian reference parameters. The selected sample increases from 2,556 to 2,559 sources, with no previously selected source rejected.

Repeating the entire reference estimation with full measurement covariance matrices again retains 328 reference sources, with unchanged reference location and diagonal covariance elements. The consistently recomputed K95 selection contains 2,557 sources: one original source is rejected and two additional sources are accepted.

All three changes occur within 1.5 pc of the Trapezium. The K95 classification is therefore unchanged throughout the spatial domain of the master sample. We retain the original diagonal-measurement-covariance implementation for reproducibility.

\subsection{Regional Astrometric Mixture Model}
\label{app:regional_mixture_details}

We provide here the statistical formulation of the regional astrometric mixture model introduced in Section~\ref{sec:populations}.

\subsubsection{Spatial Dependence of the Reference Templates}

The spatial extent of the outer ONC reference sample motivates a comparison between a constant mean astrometric vector and one varying linearly with projected position:

\begin{equation}
\boldsymbol{\mu}_k(X,Y)=\boldsymbol{\mu}_{k,0}+
\mathbf{G}_k
\begin{pmatrix}X-X_{k,0}\\Y-Y_{k,0}\end{pmatrix},
\end{equation}

where $\boldsymbol{\mu}_{k,0}$ is the mean astrometric vector at the reference position $(X_{k,0},Y_{k,0})$ and $\mathbf{G}_k$ contains six spatial derivatives. The constant-mean model corresponds to $\mathbf{G}_k=\mathbf{0}$. Both fits account for the measurement covariances and the broad contaminant component described in Section~\ref{sec:populations}.

We fit both models to the original outer ONC reference sample of 902 sources and repeat the comparison after excluding the 270 sources also identified as NGC 1980 candidates in the literature. This leaves 632 sources. For the latter gradient fit, the derivatives of the mean parallax and the two mean proper-motion components along the eastward ($X$) and northward ($Y$) coordinates are, respectively,

\begin{equation}
\begin{pmatrix}
\partial_X\bar\varpi & \partial_Y\bar\varpi\\
\partial_X\bar\mu_{\alpha*} & \partial_Y\bar\mu_{\alpha*}\\
\partial_X\bar\mu_\delta & \partial_Y\bar\mu_\delta
\end{pmatrix}
=\begin{pmatrix}
 0.00035 & -0.00270\\
 0.09188 & -0.00267\\
 0.02135 &  0.01742
\end{pmatrix},
\end{equation}

The first row is in mas\,pc$^{-1}$ and the remaining rows are in mas\,yr$^{-1}$\,pc$^{-1}$. These derivatives describe a fitted local linear model, not independently established detections of each gradient. The dominant eastward proper-motion gradient corresponds to approximately 0.17 km\,s$^{-1}$\,pc$^{-1}$ at a fixed distance of 398 pc. Perspective effects and residual population superposition may contribute to the fitted gradients, which do not by themselves establish physical expansion.

We assess the improvement obtained with six additional parameters using the Bayesian information criterion (BIC; \citealt{Schwarz1978}), $\mathrm{BIC}=-2\ln\widehat{\mathcal L}+q\ln N$, where $\widehat{\mathcal L}$ is the maximized likelihood, $q$ the parameter count, and $N$ the number of sources. We define $\Delta\mathrm{BIC}$ as the gradient-model BIC minus the constant-model BIC. Values below $-10$ conventionally indicate very strong evidence favoring the more complex model \citep{KassRaftery1995}, although this is not a formal rejection threshold.

\paragraph{Astrometric likelihood.}

For Gaussian component $k$, the astrometric likelihood entering Equation~\ref{eq:membership} is

\begin{equation}
\mathcal{L}_{ik} =
\mathcal{N}
\left[
\boldsymbol{a}_i\mid
\boldsymbol{\mu}_k(X_i,Y_i),
\mathbf{S}_k+\mathbf{C}_i
\right],
\label{eq:astrometric_likelihood}
\end{equation}

Here $\mathcal N$ denotes the multivariate normal probability density, $\boldsymbol\mu_k(X_i,Y_i)$ is the position-dependent component mean, $\mathbf S_k$ is its intrinsic covariance, and $\mathbf C_i$ is the full Gaia measurement covariance. The sum of the two covariance matrices accounts for intrinsic dispersion and source-specific measurement uncertainties.

\paragraph{Spatial population fractions.}

The spatial prior $\pi_{ik}$ in Equation~\ref{eq:membership} describes the relative occurrence of component $k$ at the position of source $i$, before considering its individual astrometry. These fractions refer to the observed Gaia population rather than intrinsic cluster surface densities.

We use a multinomial logistic model \citep{Agresti2013} with quadratic spatial log odds. With $x=X/(8\,{\rm pc})$ and $y=Y/(8\,{\rm pc})$, the predictor vector is

\begin{equation}
\boldsymbol d_i=(1,x_i,y_i,x_i^2,x_iy_i,y_i^2)
\end{equation}

contains the spatial terms. The coefficient vector $\boldsymbol\beta_k$ defines the polynomial $f_k(x_i,y_i)=\boldsymbol d_i^\mathsf{T}\boldsymbol\beta_k$. The spatial fraction of component $k$ is

\begin{equation}
\pi_{ik} =
\frac{\exp(\boldsymbol{d}_i^\mathsf{T}
\boldsymbol{\beta}_k)}
{\sum_j \exp(\boldsymbol{d}_i^\mathsf{T}
\boldsymbol{\beta}_j)}.
\label{eq:spatial_prior}
\end{equation}

The fractions are positive and sum to unity. The log odds between components are $\ln(\pi_{ik}/\pi_{ij})=f_k-f_j$. Quadratic terms allow spatial curvature without imposing specific cluster surface-density profiles.

\paragraph{Mixture optimization.}

The six Orion astrometric templates retain their reference-derived means, intrinsic covariances, and adopted spatial gradients. We fit the means and covariances of the eight Galactic field components together with the spatial coefficients of all fourteen components using the 42,699 Gaia sources. The mixture log likelihood is

\begin{equation}
\ln\mathcal L=\sum_{i=1}^{42699}\ln\left(\sum_{k=1}^{14}
\pi_{ik}\mathcal L_{ik}\right).
\end{equation}

To discourage unnecessarily strong variations in the spatial fractions, we maximize the penalized objective

\begin{equation}
Q=\ln\mathcal L-\lambda\mathcal R(\boldsymbol\beta),
\end{equation}

where $\mathcal R$ is a nonnegative quadratic penalty on the nonconstant spatial coefficients, with intercepts excluded. We adopt $\lambda=10$ as a fixed numerical regularization parameter, not a measured physical quantity.

The expectation--maximization procedure \citep{Dempster1977} alternates between calculating membership probabilities using Equation~\ref{eq:membership} and updating the field distributions and spatial coefficients using these probabilities as fractional assignments. The six Orion templates and individual Gaia measurement covariances remain fixed throughout the optimization.

\paragraph{Numerical stopping criterion.}

The adopted optimization reached its 200-iteration limit without satisfying the formal stopping criterion, $|Q^{(r)}-Q^{(r-1)}|/N<10^{-6}$, where $r$ denotes the iteration and $N=42699$. Between iterations 181 and 200, the penalized objective increased from $-155141.96$ to $-155134.20$, while the effective number of Orion members increased from 3533.54 to 3534.33, a relative change of approximately 0.022\%. Although the aggregate population estimates were evolving slowly, this does not establish convergence of the individual membership probabilities or attainment of a global optimum. For consistency throughout the scientific analysis, we retain the saved solution at the end of the original 200-iteration run.

The continuation of this optimization to iteration 521 satisfies
the adopted convergence criteria. The resulting membership
changes have negligible effects on the principal abundance
measurements (Appendix~\ref{app:mixture_convergence_sensitivity});
we retain the original reference solution throughout the
analysis for consistency.

\paragraph{Conditional sampling uncertainties.}

The subsequent source-bootstrap calculations retain each source's membership and mass probabilities and selection weight. We do not refit the regional Gaia mixture during resampling. The resulting intervals describe finite-source sampling variability conditional on the fitted membership model, rather than the full uncertainty in the population decomposition. Sensitivity to alternative membership weights is examined in Section~\ref{sec:distribution}.

\subsection{Astrometric Information Relative to the Spatial Population Fractions}
\label{app:membership_information}

To quantify the influence of individual Gaia astrometry on the membership inference, we compare the combined ONC posterior probability $P_{i,\mathrm{ONC}}$ with the corresponding fitted spatial probability $\pi_{i,\mathrm{ONC}}$. We use the binary Kullback--Leibler divergence \citep{KullbackLeibler1951}:

\begin{align}
I_{i,\mathrm{ONC}} ={}&
P_{i,\mathrm{ONC}}
\ln\left(
\frac{P_{i,\mathrm{ONC}}}
{\pi_{i,\mathrm{ONC}}}
\right)
\nonumber\\
&+
(1-P_{i,\mathrm{ONC}})
\ln\left(
\frac{1-P_{i,\mathrm{ONC}}}
{1-\pi_{i,\mathrm{ONC}}}
\right).
\label{eq:onc_information}
\end{align}

The divergence is nonnegative, is expressed in natural-logarithm units, and vanishes when the posterior and spatial probabilities coincide. It measures the change introduced by the astrometric likelihood relative to the fitted spatial probabilities, rather than independent membership classification accuracy.

For the master sample, the median divergence is 0.812, while the median spatial and posterior ONC probabilities are 0.232 and 0.828, respectively. These statistics are conditional on the adopted mixture model and observational selection.

\clearpage
\bibliographystyle{aasjournalv7}
\bibliography{references}

\end{document}